\documentclass[12pt,
aps,
floatfix,
letterpaper,
prx,
longbibliography,
singlecolumn,
reprint,
superscriptaddress]{revtex4-2}
\usepackage[up,bf,raggedright]{titlesec}

\usepackage[sectionbib]{bibunits}
\usepackage{siunitx}

\usepackage{newtxtext,newtxmath}

\usepackage[colorlinks=true, linkcolor=blue]{hyperref}

\usepackage{lipsum}
\usepackage{amsfonts}
\usepackage{amsmath}
\usepackage{braket}
\usepackage{gensymb}
\usepackage{hyperref}
\usepackage{dsfont}
\usepackage[capitalize]{cleveref}
\usepackage[section]{placeins}
\usepackage{booktabs}

\usepackage{mathtools}
\usepackage{setspace}
\usepackage{float, array,multirow,graphicx}
\usepackage{siunitx}

\usepackage[utf8]{inputenc}

\begin{document}

\title[High-fidelity single qubit gates enabled by high-coherence transmons in the charge sensitive regime]{High-fidelity single qubit gates enabled by high-coherence transmons in the charge sensitive regime}
\author{Faranak Bahrami}
\altaffiliation{These authors contributed equally to this work.}
\affiliation{Princeton University, Department of Electrical and Computer Engineering, Princeton, NJ 08544, USA}
\author{Atharv Joshi}
\altaffiliation{These authors contributed equally to this work.}
\affiliation{Princeton University, Department of Electrical and Computer Engineering, Princeton, NJ 08544, USA}
\author{Jocelyn Liu}
\affiliation{Princeton University, Department of Electrical and Computer Engineering, Princeton, NJ 08544, USA}
\author{Paal H. Prestegaard}
\affiliation{Princeton University, Department of Electrical and Computer Engineering, Princeton, NJ 08544, USA}
\author{Matthew P. Bland}
\affiliation{Princeton University, Department of Electrical and Computer Engineering, Princeton, NJ 08544, USA}
\author{Zhengyi Lu}
\affiliation{Princeton University, Department of Electrical and Computer Engineering, Princeton, NJ 08544, USA}
\author{Jui-Lin Niu}
\affiliation{Princeton University, Department of Electrical and Computer Engineering, Princeton, NJ 08544, USA}
\author{Elizabeth Hedrick}
\affiliation{Princeton University, Department of Electrical and Computer Engineering, Princeton, NJ 08544, USA}
\author{Ambrose Yang}
\affiliation{Princeton University, Department of Electrical and Computer Engineering, Princeton, NJ 08544, USA}
\author{Alexander M. Young}
\affiliation{Princeton Quantum Initiative, Princeton University, Princeton, New Jersey 08540, USA}
\author{Q. Rumman Rahman}
\affiliation{Princeton Quantum Initiative, Princeton University, Princeton, New Jersey 08540, USA}
\author{Apoorv Jindal}
\affiliation{Princeton University, Department of Electrical and Computer Engineering, Princeton, NJ 08544, USA}
\author{Thomas Verrill}
\affiliation{Princeton University, Department of Electrical and Computer Engineering, Princeton, NJ 08544, USA}
\author{Guangming Cheng}
\affiliation{Princeton University, Princeton Materials Institute, Princeton, NJ 08544, USA}
\author{Nan Yao}
\affiliation{Princeton University, Princeton Materials Institute, Princeton, NJ 08544, USA}
\author{Robert J. Cava}
\affiliation{Princeton University, Department of Chemistry, Princeton, NJ 08544, USA}
\author{Andrew A. Houck}\email{aahouck@princeton.edu}
\affiliation{Princeton University, Department of Electrical and Computer Engineering, Princeton, NJ 08544, USA}
\author{Nathalie P. de Leon}\email{npdeleon@princeton.edu}
\affiliation{Princeton University, Department of Electrical and Computer Engineering, Princeton, NJ 08544, USA}

\maketitle
\onecolumngrid

\textbf{It is widely accepted that in order to achieve long coherence times, transmons must be designed to be deep in the charge-insensitive regime, where the Josephson energy is much larger than the capacitive energy. At the same time, qubits with very low capacitive energy suffer from increased leakage error, radiative loss, and crosstalk. Here we show that mitigating dielectric loss in state-of-the-art tantalum qubits also leads to a dramatic reduction in low-frequency noise, and we exploit the reduced noise to design transmon qubits with low operating frequencies and moderate capacitive energy that are consequently more sensitive to offset charge, in order to extend lifetime (T$_{1}$) without any penalty to the coherence time (T$_{2}$). Combining this design principle with advanced surface processing to achieve further reduction in dielectric loss, we demonstrate planar transmons with an average quality factor of Q$_{\textrm{avg}} = 1.6\times 10^{7}$ and a peak quality factor of Q$_{\textrm{max}} = 3.9\times 10^{7}$. We characterize the remaining noise in these qubits in detail over eight decades of frequency, and we find that the added low-frequency noise for charge-sensitive, low-frequency qubits is slow enough to be efficiently refocused. At low frequencies (1.3~GHz), we achieve lifetimes (T$_1$) up to 4.58~ms and Hahn echo coherence times (T$_{2E}$) up to 4.60~ms, enabling single-qubit gate error rates down to $1.24 \times 10^{-5}$, the lowest reported across all superconducting qubit platforms.}


Superconducting qubits are a leading platform for scalable quantum processors, and they have been deployed in quantum error correction~\cite {Acharya2025, krinner2022realizing, Gong2021Experimental, sivak2023realtime, ofek2016extending, eickbusch_resolving_2026}, quantum simulation~\cite{barends2015digital, kandala2017hardware, marcos2013superconducting}, and quantum many-body physics applications ~\cite{zhang2022synthesizing, mi2022time, kollar2019hyperbolic, andersen2024thermalization}. Recent demonstrations of quantum error correction with mid-scale processors show that the dominant sources of logical error are gate and measurement errors related to single qubit lifetimes and coherence times~\cite{Acharya2025}. Therefore, enhancing the coherence time of qubits through materials and fabrication improvements remains a powerful strategy for reducing the overhead associated with quantum error correction. Recent progress in superconducting qubit performance has been driven by understanding and eliminating materials-related sources of loss and decoherence. Notably, tantalum-on-silicon transmon qubits have been demonstrated with millisecond-scale coherence times, enabling high-fidelity single qubit gates~\cite{Bland2025, acharya2026ultra, Olszewski2026}. 

Here we show that the remaining loss in tantalum-on-silicon (Ta-on-Si) qubits is dominated by two-level systems (TLSs) in the surface oxide of tantalum in the capacitor. This TLS loss is extensive in the oxide thickness, indicating that reducing the oxide should lead to a commensurate improvement in device lifetime (T$_{1}$). We reduce the surface oxide by a factor of two while preserving other low-loss material properties of the device, which directly translates to a $\sim$2.7$\times$ improvement in Ta-on-Si resonators~\cite{Bland2025} and an increase in the time-averaged quality factor (Q$_{\mathrm{avg}}$) of transmons to $1.6 \times 10^{7}$ across 14 qubits. Remarkably, the mitigation of dielectric loss also leads to a marked reduction in low-frequency noise, yielding long dephasing times and opening the door to revisiting the design principles for high-coherence superconducting qubits. Because the quality factor is frequency-independent, the qubit lifetime can be extended by reducing the operating frequency. We fabricate low-frequency qubits that exhibit a maximum lifetime (T$_{\mathrm{1}}^{\mathrm{max}}$) of $(4.58 \pm 0.22)$~ms (corresponding to a quality factor of $3.8 \times 10^{7}$). These higher-charge-sensitivity qubits incur no penalty to coherence at low frequency, with exceptionally long Ramsey (T$_{\mathrm{2R}}$) and Hahn-echo (T$_{\mathrm{2E}}$) coherence times reaching maximum values of ($1.16 \pm 0.03$)~ms and ($4.60 \pm 0.44$)~ms, respectively. We leverage the long T$_{\mathrm{1}}$ and corresponding low background noise power ($\sim$200~Hz$^{-1}$) to measure the noise power spectral density over eight frequency decades (0.06~Hz to 30~MHz), allowing us to understand the remaining sources of dephasing. Additionally, we use these long-lived qubits to achieve the lowest-reported single-qubit gate error rates in superconducting qubits of ($1.24 \pm 0.29) \times 10^{-5}$.

\begin{figure}[h]
   \centering
  \includegraphics[width=1\textwidth]{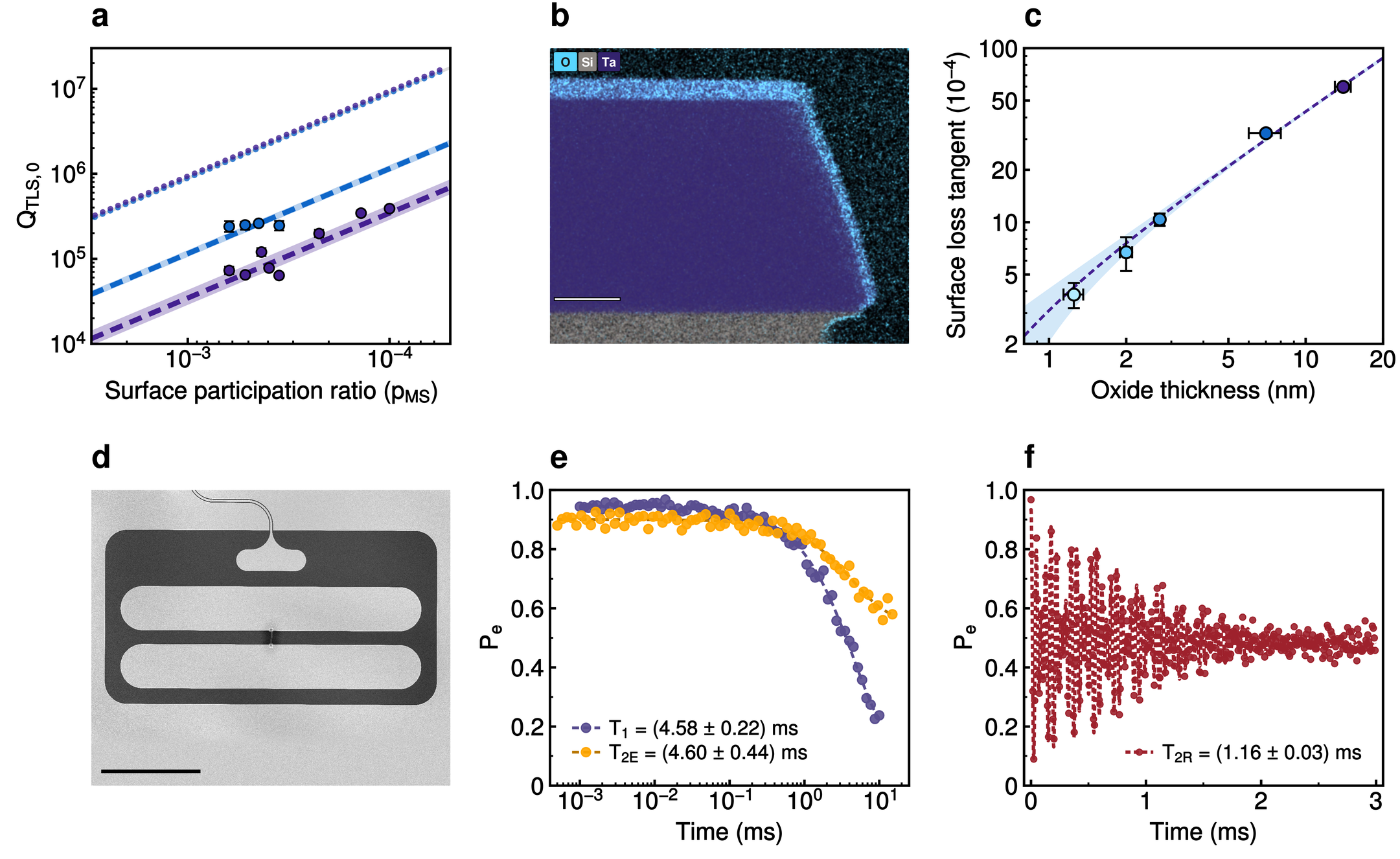}
  \caption{\textbf{Tantalum Oxide as the Primary Surface Loss Mechanism}:
  (a) Inverse TLS linear absorption ($Q_{\mathrm{TLS},0}$) as a function of surface participation ratio for resonators with $7$~nm (blue) and $14$~nm (purple) of evaporated Ta$_{2}$O$_{5}$ on the substrate-air and metal-air interfaces, with fitted surface loss tangents (dashed lines). The loss tangents for both the 7~nm ($\tan\delta^{\mathrm{7~nm}}_{\mathrm{Ta_{2}O_{5}}} = (3.2 \pm 0.1) \times 10^{-3}$) and 14~nm ($\tan\delta^{\mathrm{14~nm}}_{\mathrm{Ta_{2}O_{5}}} = (5.9 \pm 0.1) \times 10^{-3}$) resonators, rescaled to the native oxide thickness of $\sim2.5$ nm (dotted lines), agree closely with the reported surface loss of Ta-on-Si devices $\tan\delta_{\mathrm{Ta-on-Si}} = (11.3 \pm 0.5) \times 10^{-4}$ (gray line from Ref.~\cite{Bland2025} behind dotted lines). The reported uncertainty in the surface loss represents the s.d. of the fit.
  (b) Cross-sectional scanning transmission electron microscopy (STEM) image of Ta film deposited on Si substrate with 14 nm of evaporated Ta$_{2}$O$_{5}$. A false-coloured energy-dispersive X-ray spectroscopy (EDS) elemental mapping image shows the presence of Si (gray), Ta (purple) and oxygen (cyan). The top surface and sidewalls are covered with 15 nm and 10 nm of Ta$_{2}$O$_{5}$, respectively. The white scale bar is 50 nm. 
  (c) The surface loss tangent increases linearly with tantalum oxide thickness, with a slope of $(4.5 \pm 0.2) \times 10^{-4}$ nm$^{-1}$. The uncertainty represents the s.d. of the fit.
  (d) Scanning electron microscopy (SEM) image of a transmon qubit with $E_{\mathrm{C}}/h = 90$~MHz. The scale bar is 500 $\mu$m.
  (e) Excited-state population as a function of time delay showing T$^{\mathrm{max}}_{1}$ of ($4.58 \pm 0.22$)~ms and T$^{\mathrm{max}}_{2E}$ of ($4.60 \pm 0.44$)~ms traces for a reduced-oxide device (Q$_{1}$ in Table~\ref{table:T1s_T2s_Q}), with corresponding quality factor $(3.8 \pm 0.2) \times 10^{7}$. The uncertainty in T$^{\mathrm{max}}_{1}$ and T$^{\mathrm{max}}_{2E}$ represents the s.d. of the fit.
  (f) Excited-state population as a function of time delay in a Ramsey sequence. Maximum T$^{\mathrm{max}}_{2R}$ of ($1.16 \pm 0.03$)~ms achieved for Q$_{2}$ with $\frac{\mathrm{E_{\mathrm{J}}}}{\mathrm{E_{\mathrm{C}}}} = 49$ (Table~\ref{table:T1s_T2s_Q}). The uncertainty in T$^{\mathrm{max}}_{2R}$ represents the s.d. of the fit.
  }

   \label{fig1:T1}
\end{figure}

First, we investigate the contribution of surface oxide to loss in state-of-the-art Ta-on-Si qubits by measuring Ta-on-Si resonators with varying thicknesses of Ta$_{2}$O$_{5}$. To probe resonators with oxide layers thicker than the self-limiting native surface oxide, we evaporate Ta$_{2}$O$_{5}$ onto the surfaces of the fabricated devices (Supplementary Information).  We verify the Ta$_{2}$O$_{5}$ purity and oxidation state with X-ray photoelectron spectroscopy (XPS) (Supplementary Information). The surface participation ratio of the substrate-air interface is an order of magnitude higher than that of the metal-air interface~\cite{wang2015spr,crowley2023disentagling}; therefore, the resonators are much more sensitive to the deposited dielectric than to their surface oxide. We evaporate Ta$_{2}$O$_{5}$ in an ultrahigh vacuum (UHV) chamber at thicknesses of 7~nm and 14~nm across three different chips, for a total of 12 resonators. The extracted surface loss tangents for Ta$_{2}$O$_{5}$ are $\tan \delta^{\mathrm{7~nm}}_{\mathrm{Ta_{2}O_{5}}} = (3.2 \pm 0.1) \times 10^{-3}$ and $\tan \delta^{\mathrm{14~nm}}_{\mathrm{Ta_{2}O_{5}}} = (5.9 \pm 0.1) \times 10^{-3}$ (Fig.~\ref{fig1:T1}a). Transmission electron microscopy (TEM) scans of the resonators confirm the entire Ta film is covered with evaporated Ta$_{2}$O$_{5}$ (Fig.~\ref{fig1:T1}b). Evaluating these loss tangents with respect to the corresponding oxide thickness, combined with the measured surface loss tangents in resonators with only the native surface oxide (Supplementary Information), reveals a linear dependence between the loss tangent and the oxide thickness with a y-intercept consistent with no additional sources of loss (Fig.~\ref{fig1:T1}c). This observation indicates that the losses in the device are dominated by Ta$_{2}$O$_{5}$, and that the TLS losses in the Ta$_{2}$O$_{5}$ are distributed throughout the oxide volume, rather than at the metal-oxide interface or oxide surface.

To further confirm this hypothesis, we reduce the thickness of the surface oxide from $\sim$2.5~nm to 1.3~nm and investigate the impact on the resonator quality factor. Notably, 1.3~nm is the thickness we observe using XPS for freshly deposited tantalum films after minutes of ambient exposure (Supplementary Information). To achieve this minimum thickness, we first remove fabrication hydrocarbon residue and saturate the oxide thickness by dipping the device chip in piranha (2:1 H$_2$SO$_4$:H$_2$O$_2$) solution. We then process the chip in $4.9\%$ hydrofluoric acid (HF) for three minutes to remove the Ta$_{2}$O$_{5}$ layer. However, the HF etch introduces two problems for device performance that must be mitigated. First, HF etches some of the underlying metal, which increases the surface participation by a factor of $\sim$3.5$\times$ (Supplementary Information). To avoid this effect, we use potassium hydroxide (KOH) to increase the undercut before HF processing. Second, HF treatment leads to hydrogen diffusion into the tantalum metal, which degrades the superconducting phase and increases losses~\cite{Lozano2025} (Supplementary Information). We observe a commensurate decrease in the superconducting transition temperature in DC transport, as well as a shift in the binding energy of Ta4f oxide peaks in XPS (Supplementary Information). We remove the hydrogen by annealing the devices at $250~^{\circ}\textrm{C}$ for 16 hours in a UHV chamber (Methods and Supplementary Information). The choice of temperature is crucial; at higher temperatures ($>$250~$^{\circ}$C), we observe increased surface loss ($\tan \delta \sim 1.84 \times 10^{-4}$) in resonators (Supplementary Information). Finally, we limit the exposure of the devices to ambient conditions to under two hours between the chemical post-processing treatments and installation in vacuum in the dilution refrigerator to avoid oxide regrowth. The resulting resonators exhibit a surface loss tangent of $\tan \delta_{\mathrm{reduced~oxide}} = (4.2 \pm 0.4) \times 10^{-4}$ (Supplementary Information), a factor of $\sim$2.7 lower than in Ta-on-Si devices without HF treatment, consistent with the expected loss tangent based on the observed thickness scaling (Fig.~\ref{fig1:T1}c).

We employ this surface processing on transmon qubits to translate the reduced losses into improved qubit lifetime, coherence time, and ultimately, improved gate fidelities. Translation to qubits requires an additional fabrication step to define the Josephson junction after the KOH, dilute HF, and annealing steps; we limit the devices' exposure to ambient conditions during this additional fabrication step and subsequent wiring and packaging to roughly ten hours. We note the importance of low background pressure during junction evaporation (Supplementary Information) and the elimination of fabrication residue (Supplementary Information) during these steps.  We interrogate qubit performance over a large frequency range, from 1.3 to 3.6~GHz, by varying the qubit Josephson energy while setting the charging energy $E_{\mathrm{C}}/h$ to designed values of $90$ (Fig.~\ref{fig1:T1}d) and $175$~MHz (design in Ref.~\cite{Bland2025}) by varying the capacitor pad area. Surface participation simulations for the transmon qubits used in this study, along with the full device parameters, are provided in the Supplementary Information.

We fabricate a transmon with transition frequency $f_{01}$ = 1.33~GHz and $E_{\mathrm{J}}/ E_{\mathrm{C}} = 31$ and observe a maximum $T_1$ of ($4.58 \pm 0.22$)~ms, corresponding to a quality factor of $(3.8 \pm 0.2) \times 10^{7}$ (Fig.~\ref{fig1:T1}e). This qubit also maintains exceptionally long coherence times with a maximum Hahn-echo coherence time T$^{\mathrm{max}}_{2E}$ of ($4.60 \pm 0.44$)~ms, and a maximum Ramsey coherence time T$^{\mathrm{max}}_{2R}$ of ($0.63 \pm 0.04$)~ms (Fig.~\ref{fig1:T1}e and Q$_{1}$ in Table~\ref{table:T1s_T2s_Q}). In a second transmon with transition frequency $f_{01}$ = 1.68~GHz and $E_{\mathrm{J}}/ E_{\mathrm{C}} = 49$, we observe a T$^{\mathrm{max}}_{2R}$ of ($1.16 \pm 0.03$)~ms (Fig.~\ref{fig1:T1}f and Q$_{2}$ in Table~\ref{table:T1s_T2s_Q}). This qubit achieves a T$^{\mathrm{max}}_{1}$ of ($2.99 \pm 0.10$)~ms, corresponding to a quality factor of $(3.2 \pm 0.1) \times 10^{7}$, and a T$^{\mathrm{max}}_{2E}$ of ($3.42 \pm 0.36$)~ms.

\begin{figure}[h]
   \centering
  \includegraphics[width=1\textwidth]{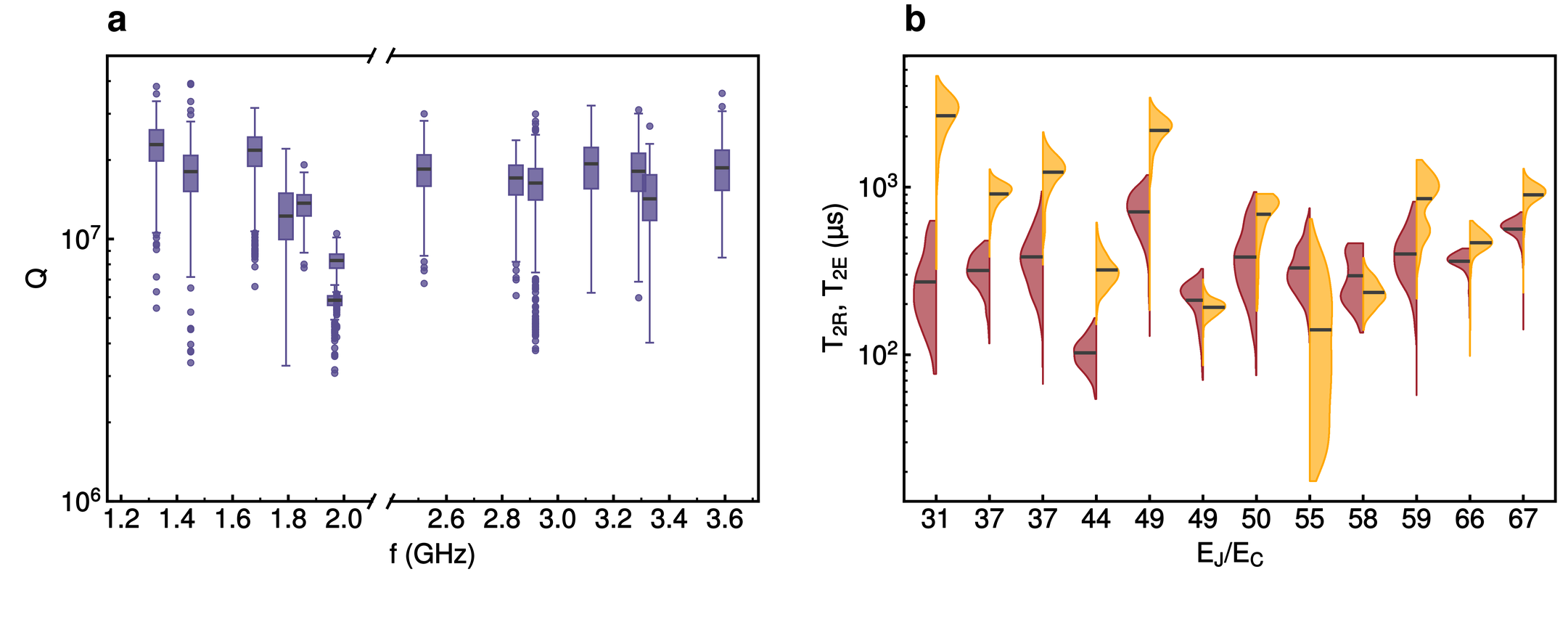}
  \caption{\textbf{Reduced Oxide Transmon Coherence Statistics}:
  (a) Box-and-whisker plots of repeated measurements of transmon quality factors ($Q$) across 14 qubits. Black line indicates the median, the bottom and top of the box indicate the first and third quartiles,  the whiskers indicate the extrema within 1.5$\times$ interquartile range, and dots are outliers. The qubits are plotted by frequency; their parameters are listed in Extended Data Table~\ref{table:T1s_T2s_Q}. 
    (b) Distributions of $T_{\textrm{2R}}$ (red) and $T_{\textrm{2E}}$ (orange) for 12 qubits, indexed by $E_J$/$E_C$. The split violin plot shows the distribution of $T_{\textrm{2R}}$ and $T_{\textrm{2E}}$ with mean values indicated on the distributions by solid black lines. Across all devices, the mean $T_{\textrm{2R}}$ and $T_{\textrm{2E}}$ is 0.36 ms and 0.90 ms, respectively. Both $T_{\textrm{2R}}$ and $T_{\textrm{2E}}$ are independent of $E_J/E_C$. Qubits with $E_J/E_C = 55$ (Q$_{6}$) and $58$ (Q$_{12}$) had more $T_{\textrm{2E}}$ traces removed due to poor fitting than the other qubits. Qubits 13 and 14 in Extended Data Table~\ref{table:T1s_T2s_Q} were used to test the process and the coherence times of these qubits were not measured. 
}
   \label{fig2:statistics}
\end{figure}

To demonstrate the reproducibility of the process, we fabricated and measured 14 qubits across 5 chips (Fig.~\ref{fig2:statistics} and Extended Data Table~\ref{table:T1s_T2s_Q}). Each qubit's T$_1$, $T_{\textrm{2R}}$, and $T_{\textrm{2E}}$ was measured continuously for at least 23 hours. Across the 14 qubits, the average $T_{1}$ over their full interrogation time is $1.15 \pm 0.63$~ms, corresponding to a Q$^{\mathrm{avg}}=1.6 \times 10^{7}$, representing a factor of $1.7$ improvement over Ta-on-Si qubits without the advanced surface processing techniques described here (Table~\ref{table:T1s_T2s_Q})~\cite{Bland2025}. Across the qubit frequency range that we probe, 1.3 to 3.6 GHz, the quality factor is frequency-independent (Fig.~\ref{fig2:statistics}a). Additionally, we observe that the average dephasing time measured using a Ramsey interferometry experiment is T$^{\mathrm{avg}}_{2R} \sim 0.36 $~ms and using a Hahn echo experiment is T$^{\mathrm{avg}}_{2E} \sim 0.90$~ms across the 12 qubits where both coherence times were measured. Remarkably, $T_{\textrm{2R}}$ and $T_{\textrm{2E}}$ are also independent of  qubit frequency and the ratio $E_J/E_C$, which ranges from 31 to 67 across all measured devices (Fig.~\ref{fig2:statistics}b). These long Ramsey coherence times imply that the low-frequency noise is reduced. Therefore, reducing the qubit's operating frequency enables longer lifetimes without penalty to coherence. 

\begin{figure}[h]
   \centering
  \includegraphics[width=0.8\textwidth]{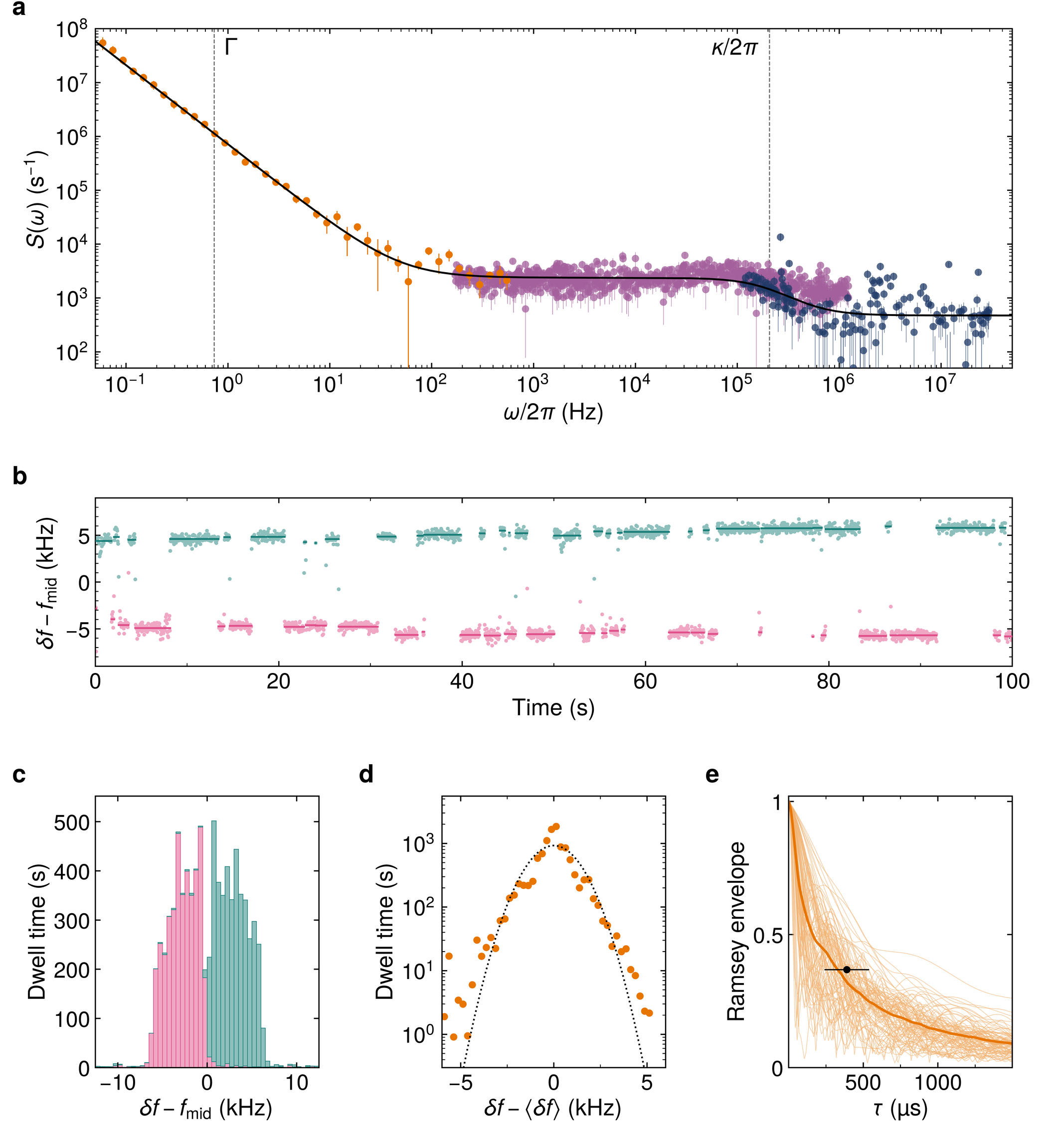}
  \caption{\textbf{Qubit Frequency Noise Characterization.} (a) Single-sided frequency noise power spectral density $S(\omega)$ extracted from repeated Ramsey (orange), CPMG (purple), and spin locking (blue) measurements across $0.06~\mathrm{Hz}-29.5~\mathrm{MHz}$, with the joint fit (black) to Eq.~\eqref{eq:S_omega-model}. Dashed lines indicate the parity switching rate $\Gamma = 0.74~\mathrm{s^{-1}}$ (Supplementary Information) and the readout resonator linewidth $\kappa/2\pi$. For $\omega/2\pi > \Gamma$, the power law in $S(\omega)$ describes Gaussian drift within a qubit frequency level. For $\omega/2\pi < \Gamma$, the power law describes the slow drift of the levels between parity switches. The CPMG plateau rolls off at $\kappa/2\pi = 207~\mathrm{kHz}$, identifying it as photon shot noise from residual thermal photons in the readout resonator. (b)–(e) Time-domain analysis of the qubit frequency trajectory $\delta f(t)$ extracted from repeated Ramsey measurements (Supplementary Information). (b) A 100 s time slice of $\delta f(t)$ relative to $f_\mathrm{mid}$, the midpoint of the two charge parity branches (teal and pink). Each point represents a $42~\mathrm{ms}$ average, and the lines represent the detected levels. The qubit switches between the two branches, and the splitting between the two branches changes over time. (c) Distribution of level frequencies over $3.6~\mathrm{h}$ of continuous measurement, weighted by dwell time and colored by branch as in (b). The distribution is bimodal, and the modes are broadened because the level splitting changes over time. Less than $2\%$ of the dwell time of each branch falls on the opposite side of $f_\mathrm{mid}$ which we attribute to incorrect branch assignment. (d) Offset of each level from $\langle\delta f\rangle$, the mean of the closely spaced levels in the same branch, weighted by dwell time over the same $3.6~\mathrm{h}$ run. The distribution is heavy-tailed with a kurtosis of 7.6, against 3 for a Gaussian with the same root-mean-square width (black dotted line). As both distributions in (c) and (d) are non-Gaussian, level jumps are excluded from $S(\omega)$, and $T_{2R}$ is computed directly from $\delta f(t)$. (e) Ramsey envelopes predicted from the measured trajectory for 93 windows across seven measurement runs (light orange), and their mean (orange). The predicted $T_{2R} = (379 \pm 151)~\mathrm{\mu s}$ is the mean and standard deviation of $T_2$ from fits of $\exp[-(\tau/T_2)^\beta]$ to each envelope, and agrees with the measured $T_{2R}^{\mathrm{avg}} = (380 \pm 150)~\mathrm{\mu s}$ (black marker with error bars).}
   \label{fig3:noise}
\end{figure}

To understand the impact of increased charge sensitivity on qubit performance, we reconstruct the single-sided frequency noise power spectral density $S(\omega)$ for Q$_{5}$ from $0.06~\mathrm{Hz}$ to $29.5~\mathrm{MHz}$ (Fig.~\ref{fig3:noise}a) using three complementary pulse sequences: repeated Ramsey~\cite{sank2012flux, yan2012spectroscopy} ($0.06-560~\mathrm{Hz}$), Carr--Purcell--Meiboom--Gill (CPMG)~\cite{Bylander2011Noise} ($0.17~\mathrm{kHz}-1.2~\mathrm{MHz}$), and spin locking~\cite{yan2013rotating, abdurakhimov2020driven} ($0.11-29.5~\mathrm{MHz}$). We compare the spectra of Gaussian noise extracted from the three measurements, find that their absolute levels agree in the frequency ranges where they overlap, and fit them jointly to a model comprising a power law, a Lorentzian, and a white noise floor (Supplementary Information):

\begin{equation}
\label{eq:S_omega-model}
S(\omega) = A\left(\frac{\omega}{\omega_0}\right)^{-\alpha} + \frac{S_{L}}{1+(\omega/\gamma)^{2}} + S_{\infty}.
\end{equation}

First, we identify the noise sources that limit Hahn-echo coherence times. Above approximately $1~\mathrm{MHz}$, the spectrum levels off at a white noise floor $S_{\infty} = (473 \pm 31)~\mathrm{s^{-1}}$, which may arise either from excess high-frequency noise or from relaxation or leakage during the spin locking sequence at a magnitude that is comparable to $1/T_1^{\mathrm{avg}}$~\cite{yan2013rotating, abdurakhimov2020driven}. Between $0.2-100~\mathrm{kHz}$, the spectrum has a plateau that rolls off as a Lorentzian, with a zero-frequency level $S_\mathrm{L} = (1900\pm93)~\mathrm{s^{-1}}$ and a correlation rate $\gamma/2\pi = (213 \pm 18)~\mathrm{kHz}$. The correlation rate agrees with the readout resonator linewidth, $\kappa/2\pi = (207 \pm 6)$~kHz, and $S_\mathrm{L}$ corresponds to an effective temperature of about $50~\mathrm{mK}$ for the $6.71~\mathrm{GHz}$ resonator, suggesting that the plateau arises from photon shot noise due to residual thermal photons in the readout resonator~\cite{Yan2016flux, Bland2025}. Photon shot noise and energy relaxation together predict $T_{2E} =(1.37\pm0.13)~\mathrm{ms}$, and including $S_{\infty}$ as dephasing lowers the prediction to $(1.18 \pm 0.10)~\mathrm{ms}$. Both values are consistent with the measured $T_{2E}^{\mathrm{avg}} = (1.22 \pm 0.31)~\mathrm{ms}$ (Table~\ref{table:T1s_T2s_Q}).

Next, we identify the additional noise sources that limit Ramsey coherence times. Below approximately $50~\mathrm{Hz}$, $S(\omega)$ follows a power law with exponent $\alpha=1.47\pm0.03$ and amplitude $A = (7.1 \pm 0.3)\times10^5~\mathrm{s^{-1}}$ at the reference frequency $\omega_0/2\pi=1~\mathrm{Hz}$, but this does not capture all of the low-frequency noise. The frequency trajectory $\delta f(t)$ extracted from repeated Ramsey measurements also contains jumps between discrete frequency levels (Fig.~\ref{fig3:noise}b), which we identify with a step detection algorithm (Supplementary Information). The jumps are of two kinds: (1) telegraph switching between two charge parity branches~\cite{riste2013millisecond} at a rate $\Gamma=0.74~\mathrm{s^{-1}}$ and (2) smaller jumps within a branch, which change the splitting and/or the midpoint of the two branches over time (Supplementary Information). These jumps result in a non-Gaussian distribution of $\delta f(t)$, which is bimodal across the two branches (Fig.~\ref{fig3:noise}c) with a heavy-tailed spread between closely spaced levels within a branch (Fig.~\ref{fig3:noise}d), so we exclude the jumps from $S(\omega)$. As both kinds of jumps occur on timescales of a second or longer, much slower than a Ramsey shot, the Ramsey envelope is set by the distribution of frequencies sampled over the acquisition: well-separated levels produce beating, while the spread among closely spaced levels causes decay (Supplementary Information). We therefore compute the Ramsey envelope directly from $\delta f(t)$, which contains both the jumps and the slow Gaussian noise described by the power law in $S(\omega)$.

We model the Ramsey envelope as $\ln E(\tau) = -\tau/(2T_1^\mathrm{avg}) - S_L \tau/4 + \ln C(\tau)$. Here, $C(\tau)$ is the qubit's coherence under the trajectory $\delta f(t)$ measured over the duration of one Ramsey acquisition. Instead of assuming a functional form for $C(\tau)$, we calculate it as the dwell-time-weighted average of phasors $e^{2\pi i f\tau}$ over the frequency levels $f$ visited during the acquisition, with each phasor damped by the Gaussian drift within its level (Supplementary Information). The model predicts $T_{2R}=(379 \pm 151)~\mu$s, which agrees with the independently measured $T_{2R}^\mathrm{avg} = (380 \pm 150)~\mu$s (Fig.~\ref{fig3:noise}e and Table~\ref{table:T1s_T2s_Q}). For qubit 2, whose charge dispersion is about eight times smaller, the same procedure predicts $T_{2R} = (637 \pm 209)~\mu$s, which agrees with the measured $T_{2R}^{\mathrm{avg}} = (690 \pm 190)~\mu$s (Supplementary Information and Table~\ref{table:T1s_T2s_Q}).

Using the predicted Ramsey envelopes, we compare the contributions of four kinds of noise: (1) white noise from energy relaxation and photon shot noise, (2) differential jumps of the frequency levels, which change the splitting between the branches, (3) common-mode jumps, which change the midpoint of the two branches, and (4) Gaussian drift within a level. For each process $k$, we define its noise strength as the Ramsey decay rate $1/T_{2, k}$ obtained with that process acting alone (Supplementary Information and Table~\ref{tab:budget}). We use Q$_{5}$ and Q$_{2}$ as representatives of higher and lower charge sensitivity, with measured charge dispersions for the $0-1$ transition, $\epsilon_{01}$, of $52~\mathrm{kHz}$ and $6.8~\mathrm{kHz}$, respectively. The strength of the white noise is comparable for the two qubits and is dominated by photon shot noise, consistent with their shared microwave measurement chain, which sets the residual photon population in the readout resonators. Differential jumps are about $2.5$ times stronger in Q$_{5}$, consistent with offset charge fluctuations, which shift the two parity branches in opposite directions by an amount set by $\epsilon_{01}$~\cite{riste2013millisecond}. Common-mode jumps are about twice as strong in Q$_{5}$ and can arise from discrete fluctuators, such as TLSs dispersively coupled to the qubit~\cite{schlor2019correlating} or traps in the junction barrier~\cite{van2004decoherence}, whose quantity and coupling strength vary from device to device. Gaussian drift has a comparable root-mean-square amplitude in both qubits, $\sigma \approx 0.3~\mathrm{kHz}$, consistent with a bath of weakly coupled TLSs common to their shared materials and fabrication. Although differential and common-mode noise are stronger in Q$_{5}$, its Hahn-echo coherence time is $T_{2E}^\mathrm{avg} = (1.22\pm0.31)~\mathrm{ms}$, with $T_{2E}^\mathrm{max} = (2.1 \pm 0.1)~\mathrm{ms}$ (Table~\ref{table:T1s_T2s_Q}), illustrating that lowering the qubit frequency to achieve longer $T_1$ at fixed $Q$, at the expense of increased charge sensitivity, still supports millisecond-scale $T_{2E}$ because the added charge noise is slow enough to be refocused by a single Hahn-echo $\pi$-pulse.


Next, we characterize the impact of improved qubit performance on single qubit gate fidelity for two different frequency regimes with similar quality factors. The first qubit (Q$_{5}$) has a frequency $f_{01} = 1.45~\mathrm{GHz}$, capacitive energy $E_C/h=92~\mathrm{MHz}$, and $E_J/E_C = 36$. The second qubit (Q$_{12}$) has a frequency $f_{01} = 3.59~\mathrm{GHz}$, capacitive energy $E_C/h=175~\mathrm{MHz}$, and $E_J/E_C = 58$. The $1.45$~GHz qubit has a longer lifetime, and therefore a lower coherence limit, which in principle enables higher-fidelity gates for all pulse lengths. At the same time, a lower capacitive energy leads to higher leakage errors from the reduced qubit anharmonicity. We use a raised-cosine-envelope microwave pulse modified by a first-order derivative-removal-by-adiabatic-gate (DRAG) scheme to suppress leakage. In order to perform gate characterization on both devices as a function of pulse length, we utilize an automated calibration protocol that runs a sequence of pulse parameter tuning experiments to optimize the gate for each length~\cite{Eric2024reducing, gao2024establishing}. The pulse amplitude $X_{\pi/2}$ is calibrated using an amplitude amplification error experiment~\cite{Sheldon2016}, and the pulse frequency is calibrated using an all-XY protocol, which are repeated in tandem to converge on optimal pulse parameters~\cite{reed2013entanglement}. A standard Clifford-based randomized benchmarking (RB) experiment characterizes the average gate fidelity \cite{Knill2008}. In the following experiments, all Cliffords are composed from the set of primitives $\{I, \pm X_{\pi/2}, \pm Y_{\pi/2}\}$. 

\begin{figure}[h]
    \centering
    \includegraphics[width=0.55\textwidth]{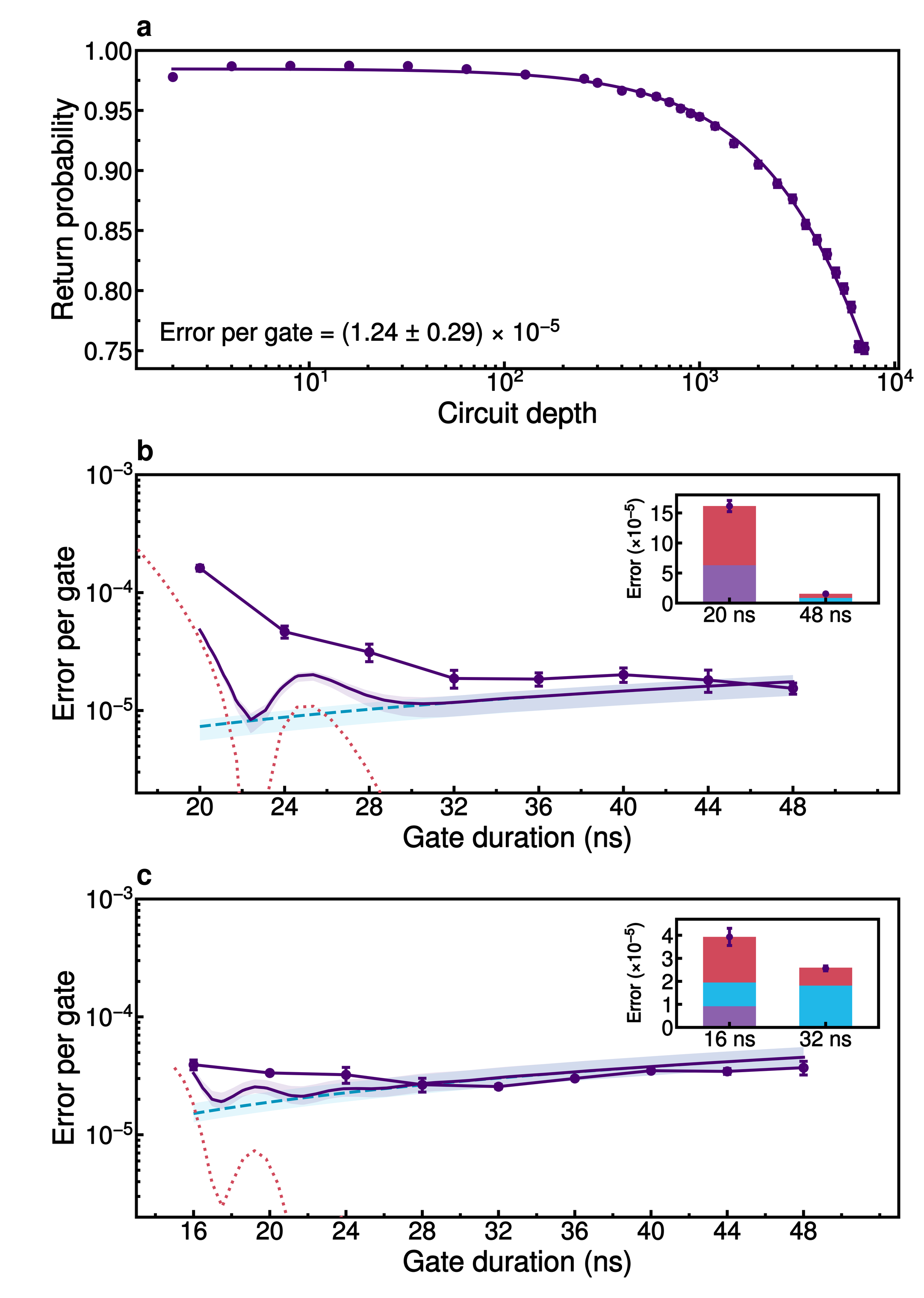}
   
    \caption{\textbf{Single-Qubit Gate Fidelity.}
    (a) RB return probability as a function of the number of Clifford gates for an $X_{\pi/2}$ pulse length of 48~ns, measured on Q5. From the return-probability decay parameter, we calculate an error per gate of $(1.24 \pm 0.29) \times 10^{-5}$. The reported uncertainty in the error per gate is the s.d. of the fit.
    (b) Average gate infidelity as a function of $X_{\pi/2}$ pulse length, measured on Q$_{5}$. The solid purple line is a theoretical prediction of the gate infidelity, composed by summing the errors from leakage outside of the computational subspace (red dotted line) and decoherence (blue dashed line). Shaded regions represent time-varying infidelity limits, given by the 25th and 75th percentile of the qubit coherence time statistics. The plotted infidelities are averaged over $3 - 6$ RB experiments, with error bars representing the standard deviation of the individual RB infidelities. The minimum infidelity is observed at 48~ns. At short pulse lengths, leakage errors begin to dominate and the experimental data deviates from theory. \emph{Inset:} Error budget at 20~ns and 48~ns using purity RB (PRB) and leakage RB (LRB) experiments: incoherent error (blue), leakage error (red), and coherent error (purple). At 20~ns the averaged infidelity is $(1.62 \pm 0.93) \times 10^{-4}$, with 61\% of the error attributed to leakage and 39\% attributed to coherent errors. At 48~ns the averaged infidelity is $(1.54 \pm 0.17) \times 10^{-5}$, with 44.3\% of the error attributed to leakage and 16.3\% attributed to coherent errors.
    (c) Average gate error as a function of $X_{\pi/2}$ pulse length, measured on Q$_{12}$. The theory lines are the same as in (b), except the leakage line is simulated without DRAG leakage suppression (Supplementary Information). The minimum infidelity is observed at 32~ns. \emph{Inset:} Error budget at 16~ns and 32~ns using PRB and LRB experiments. At 16~ns the averaged infidelity is $(3.93 \pm 0.38) \times 10^{-5}$, with 50.3\% of the error attributed to leakage and 23.4\% attributed to coherent errors. At 32~ns the averaged infidelity is $(2.56 \pm 0.11) \times 10^{-5}$, with 30\% of the error attributed to leakage and the remaining fraction to decoherence.}
    \label{fig3:singlequbitgate}
\end{figure}

We obtain a best single qubit gate error of $(1.24 \pm 0.29) \times 10^{-5}$ on the $1.45~\mathrm{GHz}$ qubit (Q$_{5}$) at a pulse length of 48~ns (Fig.~\ref{fig3:singlequbitgate}a), and an average gate infidelity over time of $(1.54 \pm 0.17) \times 10^{-5}$. This error is 4.8 times lower than the previous best-reported transmon gate error~\cite{Li2023Error}, and is the lowest demonstrated across all superconducting qubit platforms~\cite{Rower2024}. At the same pulse length, the $3.59~\mathrm{GHz}$ qubit (Q$_{12}$) yields an average coherence-limited single qubit gate error of $(3.71 \pm 0.50) \times 10^{-5}$. Unlike the low-frequency, low-$E_C$ qubit, the best single qubit gate error on this device was obtained at a shorter pulse length of 32~ns, with an average infidelity of $(2.56 \pm 0.11) \times 10^{-5}$. 

For shorter gate durations, both qubits exhibit increased error rates, likely arising from leakage or control errors. We experimentally decompose the sources of error with a series of randomized benchmarking experiments to extract the leakage contribution (``leakage RB")~\cite{Wood2018} and the coherent contributions (``purity RB")~\cite{Wallman2015} to the total error rate (Fig.~\ref{fig3:singlequbitgate}b and c). We estimate an error budget for two illustrative pulse lengths (Fig.~\ref{fig3:singlequbitgate}b and c, insets). We observe that the leakage error dominates for Q$_{5}$ at short gate times as expected; leakage per gate is set by the drive's spectral weight at the leakage transition $f_{12}$. At a pulse length of 20~ns, we measure a leakage rate of $9.8 \times 10^{-5}$, contributing 61\% of the total gate error, with the remaining contribution attributed to coherent error. At this gate length, the measured leakage rate is 2.4 times higher than the predicted theoretical optimum for first-order DRAG (red dotted line). This discrepancy, along with the observation of an increased coherent error rate, is likely due to control pulse distortions. In contrast, the onset of leakage error for short gate times is more gradual for Q$_{12}$. At 16~ns, we measure a leakage rate of $2.0 \times 10^{-5}$, contributing 50.3\% of the total gate error, and a coherent error rate of $9.2 \times 10^{-6}$, contributing 23.4\% of the total error.

Across both devices, leakage and coherent errors grow as the gate length is shortened, with coherent errors becoming significant at the shortest gate times. Here we have not employed advanced methods in distortion correction ~\cite{Hyyppa2024}, which may further improve single qubit gates and also improve the efficacy of first-order DRAG. We note that the theoretical optimum for this pulse shaping protocol in the low-anharmonicity device (Q$_{5}$) would be $7.3 \times 10^{-6}$ at 22~ns. More sophisticated leakage reduction techniques would further improve leakage errors at shorter gate times ~\cite{Hyyppa2024, Chiaro2025}.

Here we have demonstrated that reducing noise opens new design and architecture opportunities that can be translated to higher-fidelity qubit gate operations. Advanced surface processing and fabrication techniques reduce low-frequency noise, enabling low-frequency qubits with coherence times in the several millisecond regime for the first time. These improvements have been deployed here to achieve single qubit gate error rates at the 10$^{-5}$ level, a major milestone towards achieving scalable quantum error correction. 

The noise model measured here provides a few immediate directions for near-term improvement in device performance. The error budget of high-fidelity gates suggests the need for more comprehensive pulse optimization and leakage cancellation methods as gate times decrease ~\cite{Hyyppa2024, Chiaro2025}. Furthermore, the current demonstration relies on short surface exposure times to ambient conditions to avoid oxide regrowth, which complicates the process for wirebonding and packaging of large-scale devices. Devising methods for encapsulation of the surface oxide, for example with a low-loss dielectric such as silicon dioxide~\cite{Bland2025, newJJ}, would enable stable device performance that is robust to atmospheric exposure. The reduced noise demonstrated here could also be exploited for the design of two-qubit gate couplers and new measurement schemes~\cite{kurilovich2025high}. For example, the increased coherence budget may enable alternative two-qubit gate schemes, such as parametric gates~\cite{mckay2016universal, sete2024error} with intrinsically longer gate times that have previously not been deployed at scale because of the limited coherence budget of existing qubits.

\bibliography{bib}

\textbf{Data availability:}
The data that support the findings of this study are available from the corresponding author upon reasonable request.

\textbf{Code availability:}
The code related to the data analysis of this study is available from the corresponding author upon reasonable request.

\textbf{Correspondence and requests to materials} should be addressed to N. P. de Leon and A. A. Houck.

\begin{acknowledgments}
We gratefully acknowledge helpful conversations with Michel Devoret, Alex Opremcak, John Mark Kreikebaum, Xiao Mi, Ben Chiaro, Jeff Thompson, Artur Lozovoi, and Bert Harrop. This work was primarily supported by the U.S. Department of Energy, Office of Science, National Quantum Information Science Research Centers, Co-design Center for Quantum Advantage (C$^{2}$QA) under Contract No. DESC0012704 and by Google Quantum AI. Interface characterization and fab optimization was supported by the Microelectronics Commons Program, a DoD initiative, under award number N00164-23-9-G061. M. P. B., J. L., E. H., and A. M. Y. were also supported by the National Science Foundation Graduate Research Fellowship Program (NSF GRFP) under grant No. DGE-2444107. The authors acknowledge the use of Princeton’s Imaging and Analysis Center (IAC), which is partially supported by the Princeton Center for Complex Materials (PCCM), a National Science Foundation (NSF) Materials Research Science and Engineering Center (MRSEC; DMR-2614599), as well as the Princeton Micro/Nano Fabrication Laboratory. We also acknowledge MIT Lincoln Labs for supplying a traveling wave parametric amplifier.

Princeton University Professor Nathalie de Leon is a Senior Staff Research Scientist with Google Quantum AI. Due to her income from Google, Princeton University has a management plan in place to mitigate a potential conflict of interest that could affect the design, conduct, and reporting of this research. Her academic group also has a sponsored research contract with Google Quantum AI. 

Princeton University Professor Andrew Houck was also a consultant for Quantum Circuits Incorporated (QCI)/DWave. Due to his income from QCI/DWave, Princeton University has a management plan in place to mitigate a potential conflict of interest that could affect the design, conduct and reporting of this research.

\textbf{Author Contributions}: F.B. and M.P.B. developed the post-fabrication procedure to reset surface tantalum oxide. F.B. fabricated the devices, and conducted device characterizations, microwave measurements, and analysis. A. Joshi performed noise measurements and modeled and analyzed the data. J.L. and P.H.P. conducted the RB single-qubit measurements and modeled and analyzed the data. M.P.B. and T.V. designed the transmon devices. Z.L. optimized design parameters for the single-qubit gate device. M.P.B., J.L.N., and A. Jindal helped with device fabrication. F.B. and E.H. performed materials characterization. F.B., A.M.Y, A.Y, and Q.R.R performed TLS spectroscopy and analyzed the data. G.C. and N.Y. performed TEM measurements. N.P.d.L., A.A.H., and R.J.C. supervised the project. N.P.d.L. and A.A.H. designed the experiments and analyzed data. F.B., A. Joshi, J.L, P.H.P., M.P.B., A.Y., Q.R.R., A.A.H., and N.P.d.L. wrote the manuscript, with input from all authors.

\end{acknowledgments}



\setcounter{figure}{0}
\renewcommand{\thetable}{\textbf{\arabic{table}}}%

\renewcommand{\figurename}{\textbf{Extended Data Fig.}}

\renewcommand{\thefigure}{\textbf{\arabic{figure}}}%
\clearpage

\section{Methods} 
\label{Methods}

We deposit $\alpha$-Ta on 4 inch high-purity Si wafers from Siegert Wafer GmbH similar to what is reported in Ref.~\cite{Bland2025}. We first clean each wafer in a piranha solution (2:1  H$_{2}$SO$_{4}$:H$_{2}$O$_{2}$) for 20~minutes, followed by three rinses in deionized (DI) water. Then we remove the surface silicon oxide with 4.9\% HF for two to three minutes, followed by three consecutive rinses in DI water. The Si wafer is then transferred to the loadlock of a UHV DC-magnetron sputtering system (AJA Orion 8) within 15~minutes of the HF step to avoid oxide regrowth. Similar to Ref.~\cite{Bland2025}, the deposition procedure includes a gettering step at room temperature with 300 W of DC sputtering power and 3 mTorr of argon pressure for 500 - 1000 seconds while the sample shutter is closed. Then the Si wafer is heated to 650\,$^{\circ}$C for 20 minutes to degas the chamber and holder and to remove any residual hydrocarbons from the surface of the wafer. The Ta deposition occurs at 650\,$^{\circ}$C at a rate of  0.3 nm/s for 750 seconds, with 300 W of DC sputtering power and 3~mTorr of argon pressure. We optimize the film thickness to be around 200~nm. 

We then spin photoresist (AZ1518) on the surface of the wafer to protect the film prior to dicing. The photoresist is removed using Remover PG for an hour at 80~$^{\circ}$C on a hot plate, then sonicated in consecutive beakers of acetone and 2-propanol, and then dried with N$_{2}$ gas. The clean Ta-on-Si pieces undergo a hexamethyldisilazane (HMDS) vapor step at 148\,$^{\circ}$C to promote surface adhesion. AZ1518 photoresist is then spun on the wafer at $4000$ rpm for $40$ seconds with a $1000$ rpm/s ramp rate, followed by a soft bake at 95\,$^{\circ}$C for a minute; the photoresist thickness is about 1.8~\unit{\micro\meter}. We use a Heidelberg DWL66+ laser writer with pneumatic focus mode, $25\%$ filter, focus offset of 10, and $70\%$ intensity. A two minute post-exposure bake at 110$^{\circ}$C, and a photoresist development step with AZ300MIF for 90 seconds and followed by a $30$ seconds rinse in DI water are done before the etch step.

 The Ta-on-Si films are etched via a chlorine reactive ion etching (RIE) process using a PlasmaTherm Takachi SLR inductively coupled plasma (ICP) etcher. We perform two preconditioning steps before the etching: first, a process at 20 mTorr, 400~W ICP, 50~W RF bias, 15~sccm and 20~sccm for Cl$_2$ and Ar, respectively, followed by a second preconditioning process similar to the device etch parameters (5.4\,mTorr, 500~W ICP, 50~W RF bias, 5~sccm each of Cl$_2$ and Ar). Photoresist is then stripped using Remover PG for an hour at 80\,$^{\circ}$C on a hot plate, sonicated in consecutive beakers of acetone and 2-propanol, and dried with N$_{2}$ gas. 
 
 The devices are cleaned in 30 mL piranha solution (2:1  H$_{2}$SO$_{4}$:H$_{2}$O$_{2}$) for 20 minutes, followed by three consecutive rinses in beakers of DI water. Then we dip the device in a heated potassium hydroxide ($40\%$ KOH) with 10$\%$ of the volume 2-propanol at 60\,$^{\circ}$C for 15 seconds, followed by three consecutive rinses in beakers of DI water and sonication in 2-propanol for three minutes. We then dip the device in the diluted (4.9$\%$) hydrofluoric (HF) solution for 3 minutes, followed by three consecutive rinses in beakers of DI water and sonication in 2-propanol for three minutes. We then transfer the device to the loadlock of the UHV chamber to anneal the device at 250\,$^{\circ}$C for 16 hours. For qubit fabrication, the exposure is at most ten hours due to the Josephson junction fabrication step.

For Josephson junction fabrication, the chip then undergoes HMDS vapor treatment before spinning a bi-layer electron beam resist stack. First, MMA (MMA (8.5) MAA EL 13) is spun at 5000 RPM for 70 seconds and hard baked for 2 minutes at 175 $^{\circ}$C.  Then, PMMA (AR-P 672.045 PMMA 950K) is spun at 4000 RPM for 68 seconds and hard baked for 5 minutes at 175 $^{\circ}$C. We then spin an  anti-charging layer (Discharge x4 polymer) at 4000 rpm for 40 seconds. The resist is patterned using electron-beam lithography (Raith EBPG 5150+). Before developing, we remove the anti-charge layer with DI-water for 10 seconds.  The resist development is done in a DI Water/IPA 1:3 developer at 6$^{\circ}C$ for 150 seconds followed by 10 seconds in IPA, and dried with N$_{2}$ gas. The device is then mounted in an electron-beam evaporation system (Plassys MEB550S and Plassys UHV) for double-angle deposition with an undercut bilayer resist. Argon ion milling (beam voltage of 200 V, ion current of 5 mA, and accelerating voltage of 80 V for 30 seconds at a 45$^{\circ}$ angle with respect to the normal and in the direction of each junction lead) is used to remove residual hydrocarbons before aluminum deposition to reduce the surface loss due to residual resist layer (Supplemental Information). 

The Josephson junction evaporation step is performed with the following parameters. We first deposit 20~nm of Al at an angle of 50$^{\circ}$, followed by a 15 minute oxidation step at 50 mbar of O$_{2}$ (99.994\%, filtered via SAES Sentrol point-of-use purifiers, Entegris GateKeeper GPUS70NX) in a separate oxidation chamber. The second layer is deposited at a similar deposition angle with 50~nm thickness of Al, followed by a 20 minute oxidation step at 10 mbar of O$_{2}$. The background pressure during Al evaporation is $1\times 10^{-8}$ mbar. After evaporation, liftoff is performed using acetone at room temperature for six hours, then sonicated in consecutive beakers of acetone and 2-propanol, and finally dried with N$_{2}$ gas. The exposure times for resonators and qubit devices are limited to a maximum of two and ten hours, respectively. 

After fabrication, the device is wire bonded to create electrical contacts from the chip to the PCB. Additionally, we use on-chip wire bonds to connect ground planes and avoid packaging modes. The device is enclosed in a commercial sample holder (Quantum Machines QCage.24 Chip Carrier) and mounted in a Bluefors XLD400 or LD400 dilution refrigerator within a custom-made or commercially available (QCan) mu-metal shield. A wiring diagram with the corresponding filtering and attenuation can be seen in the supplementary information.

Resonator measurements are conducted with vector network analyzers from Keysight (PNA-X N5241A or Streamline P5008A). Qubit time domain measurements are conducted with a Quantum Machines Operator X (OPX). 

The authors used large language models (Claude Opus 5.5) to assist with exploratory hypothesis testing and data analysis. The authors independently validated all outputs and accept sole responsibility for the scientific claims in this work.

\section{Extended Data}

\begin{table*}[h]
\centering
\caption{\textbf{Qubit parameters, lifetimes, and coherence times for 14 qubits across five chips.} The reported uncertainties for average values are standard deviations of measurements over time; uncertainties in maximum values are standard deviations of the fits. Q$_{13}$ and Q$_{14}$ were used to test the process and we did not measure coherence times for them.}
\label{table:T1s_T2s_Q}
\begin{ruledtabular}
\begin{tabular}{c|c|c|c|c|c|c|c|c|c|c}
Qubit & Frequency & $E_{\mathrm{C}}/h$
& $T_{1}^{\mathrm{avg}}$ & $T_{1}^{\mathrm{max}}$
& $Q^{\mathrm{avg}}$ & $Q^{\mathrm{max}}$
& $T_{2\mathrm{R}}^{\mathrm{avg}}$ & $T_{2\mathrm{R}}^{\mathrm{max}}$
& $T_{2\mathrm{E}}^{\mathrm{avg}}$ & $T_{2\mathrm{E}}^{\mathrm{max}}$ \\
& (GHz) & (MHz)
& (ms) & (ms)
& ($\times 10^{7}$) & ($\times 10^{7}$)
& (ms) & (ms) & (ms) & (ms) \\
\hline
1 & 1.33 & 90
& $2.72 \pm 0.60$ & $4.58 \pm 0.22$
& $2.3 \pm 0.5$ & $3.8 \pm 0.2$
& $0.27 \pm 0.13$ & $0.63 \pm 0.04$
& $2.66 \pm 0.76$ & $4.60 \pm 0.44$ \\

2 & 1.68 & 90
& $2.01 \pm 0.45$ & $2.99 \pm 0.10$
& $2.1 \pm 0.5$ & $3.2 \pm 0.1$
& $0.69 \pm 0.19$ & $1.16 \pm 0.03$
& $2.18 \pm 0.47$ & $3.42 \pm 0.36$ \\

3 & 1.86 & 90
& $1.16 \pm 0.15$ & $1.64 \pm 0.12$
& $1.4 \pm 0.2$ & $1.9 \pm 0.1$
& $0.40 \pm 0.14$ & $0.82 \pm 0.05$
& $0.85 \pm 0.28$ & $1.45 \pm 0.05$ \\

4 & 1.97 & 89
& $0.65 \pm 0.08$ & $0.85 \pm 0.02$
& $0.8 \pm 0.1$ & $1.1 \pm 0.03$
& $0.56 \pm 0.08$ & $0.71 \pm 0.01$
& $0.89 \pm 0.01$ & $1.29 \pm 0.19$ \\

5 & 1.45 & 90
& $1.96 \pm 0.50$ & $4.30 \pm 0.26$
& $1.8 \pm 0.5$ & $3.9 \pm 0.2$
& $0.38 \pm 0.15$ & $0.94 \pm 0.03$
& $1.22 \pm 0.31$ & $2.1 \pm 0.12$ \\

6 & 1.79 & 90
& $1.09 \pm 0.32$ & $1.96 \pm 0.04$
& $1.2 \pm 0.4$ & $2.2 \pm 0.05$
& $0.33 \pm 0.11$ & $0.75 \pm 0.07$
& $0.14 \pm 0.12$ & $0.64 \pm 0.02$ \\

7 & 1.97 & 90
& $0.47 \pm 0.04$ & $0.54 \pm 0.05$
& $0.6 \pm 0.05$ & $0.7 \pm 0.1$
& $0.36 \pm 0.05$ & $0.43 \pm 0.01$
& $0.47 \pm 0.08$ & $0.63 \pm 0.04$ \\

8 & 2.85 & 175
& $0.93 \pm 0.18$ & $1.33 \pm 0.04$
& $1.7 \pm 0.3$ & $2.4 \pm 0.07$
& $0.32 \pm 0.07$ & $0.48 \pm 0.01$
& $0.91 \pm 0.15$ & $1.28 \pm 0.07$ \\

9 & 3.12 & 175
& $0.96 \pm 0.25$ & $1.64 \pm 0.06$
& $1.9 \pm 0.5$ & $3.2 \pm 0.1$
& $0.10 \pm 0.02$ & $0.17 \pm 0.01$
& $0.32 \pm 0.07$ & $0.61 \pm 0.04$ \\

10 & 3.33 & 175
& $0.69 \pm 0.18$ & $1.29 \pm 0.06$
& $1.4 \pm 0.4$ & $2.7 \pm 0.1$
& $0.38 \pm 0.18$ & $0.93 \pm 0.03$
& $0.69 \pm 0.19$ & $0.91 \pm 0.11$ \\

11 & 3.29 & 175
& $0.88 \pm 0.20$ & $1.50 \pm 0.04$
& $1.8 \pm 0.4$ & $3.1 \pm 0.1$
& $0.21 \pm 0.05$ & $0.32 \pm 0.02$
& $0.19 \pm 0.02$ & $0.28 \pm 0.02$ \\

12 & 3.59 & 175
& $0.84 \pm 0.22$ & $1.59 \pm 0.07$
& $1.9 \pm 0.5$ & $3.6 \pm 0.2$
& $0.30 \pm 0.10$ & $0.46 \pm 0.02$
& $0.24 \pm 0.04$ & $0.38 \pm 0.04$ \\

13 & 2.52 & 175
& $1.15 \pm 0.24$ & $1.90 \pm 0.08$
& $1.8 \pm 0.4$ & $3.0 \pm 0.1$
& -- & -- & -- & -- \\

14 & 2.92 & 175
& $0.87 \pm 0.22$ & $1.63 \pm 0.10$
& $1.6 \pm 0.4$ & $3.0 \pm 0.2$
& -- & -- & -- & -- \\
\end{tabular}
\end{ruledtabular}
\end{table*}

\begin{table*}[h]
\centering
\caption{\textbf{Strength of frequency noise in qubits 5 and 2.}  For each noise process $k$, the Ramsey decay rate $1/T_{2,k}$ is calculated with that process acting alone, where $T_{2, k}$ is the $1/e$ time of the envelope predicted from $\delta f(t)$. We report median values computed over acquisition windows of $247~\mathrm{s}$ for both qubits (207 windows for Q$_5$, 30 for Q$_2$). We provide upper bounds for the Gaussian drift contribution as it does not decay the envelope to $1/e$ within the computed range of $\tau \leq 10~\mathrm{ms}$. The rates do not add up to $1/T_{2R}$ because low-frequency noise causes non-exponential decay (Supplementary Information).}
\label{tab:budget}
\begin{ruledtabular}
\begin{tabular}{c|c|c}
Decay rate $1/T_{2,k}$ (s$^{-1}$) & Q$_5$ & Q$_2$ \\
\hline
White noise (relaxation, photon shot noise) & $650$ & $730$ \\
Differential jumps & $770$ & $300$ \\
Common-mode jumps & $500$ & $250$ \\
Gaussian drift & $<100$ & $<100$ \\

   \end{tabular}
   \end{ruledtabular}
\end{table*}

\section{Supplementary Information}
\section{Estimating the Microwave Loss in Deposited Ta$_{2}$O$_5$}

We fabricate Ta-on-Si co-planar waveguide (CPW) and lumped-element (LE) resonators similar to what is reported in Ref.~\cite{Bland2025}. The resonators undergo a post-fabrication cleaning process including dipping in 30~mL of piranha solution (2:1  H$_{2}$SO$_{4}$:H$_{2}$O$_{2}$) for 20 minutes, followed by three consecutive rinses in beakers of DI water, and then dipping the device in a buffered oxide etch (10:1 BOE) for 20 minutes, followed by three consecutive rinses in beakers of DI water, then sonication in 2-propanol for three minutes. We then evaporate the Ta$_{2}$O$_{5}$ by electron beam evaporation in a UHV chamber (Plassys) on the metal-air and substrate-air interfaces of the Ta-on-Si resonators. The surface participation of the substrate-air interface is an order of magnitude higher than the metal-air interface, which makes the measured resonators sensitive to the microwave loss of evaporated Ta$_{2}$O$_{5}$. The background pressure for the UHV chamber during Ta$_{2}$O$_{5}$ evaporation is $5\times 10^{-8}$ mbar. 

\begin{figure}[!htbp]
   \centering
  \includegraphics[width=0.7\textwidth]{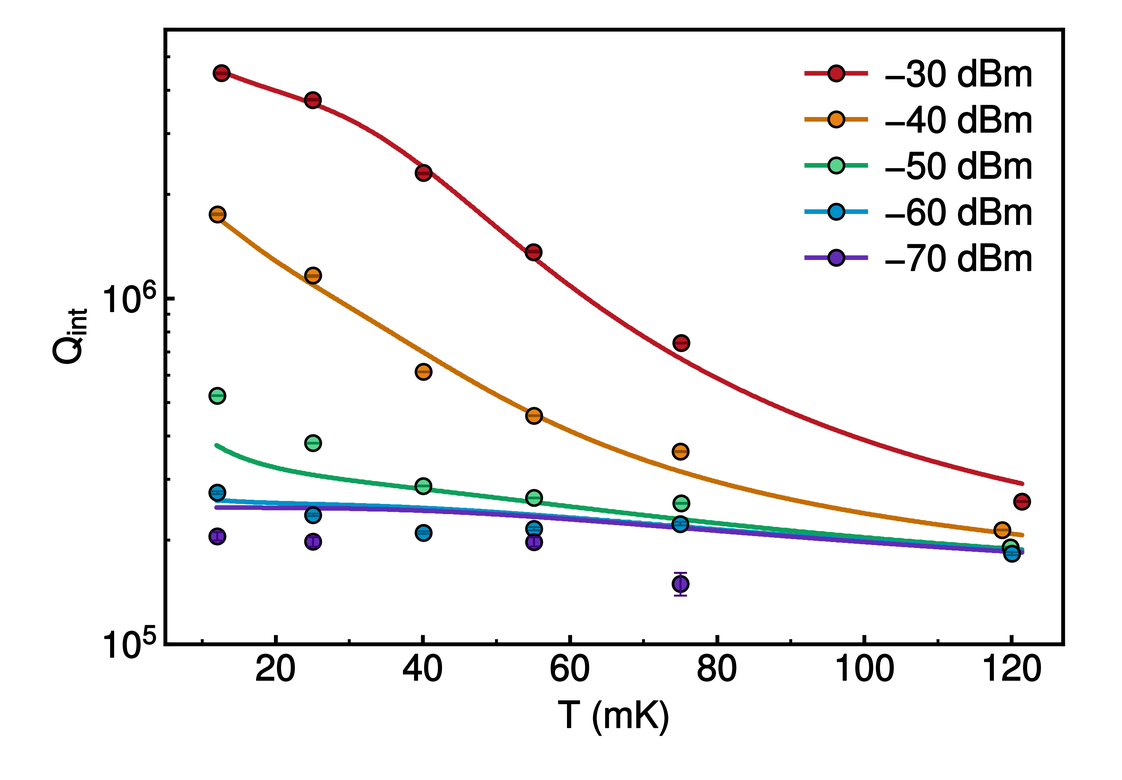}
  \caption{\textbf{Power and Temperature Measurements of Ta-on-Si Resonator with 7 nm Evaporated Ta$_{2}$O$_{5}$}: $Q_\text{int}$ as a function of temperature for a characteristic Ta-on-Si resonator with 7~nm of evaporated Ta$_{2}$O$_{5}$ in a UHV chamber, with varying applied microwave power from $-30$~dBm (red) to $-70$~dBm (purple). Solid lines show the best fit to the dataset following the model in~\cite{crowley2023disentagling}. The data presented are for a quarter-wave guide resonator with a gap size of 10~$\mu$m. Error bars for each data point represent the s.d. of the fit.
  }
   \label{Qint_7nm}
\end{figure}

The internal quality factors ($Q_{\text{int}}$) of the resonators are extracted by fitting the complex transmission coefficient ($S_{\text{21}}$) using the same procedure described in Ref. \cite{Bland2025}. To disentangle the contribution of loss due to TLSs, we measure $Q_{\text{int}}$ as a function of temperature and microwave photon number (Extended Data Fig.~\ref{Qint_7nm}). Replicating the methodology established in Ref. \cite{crowley2023disentagling}, we then fit $Q_{\text{int}}$ to the following model:

\begin{equation}\label{eq:Qint}
    \frac{1}{Q_{\text{int}}} = \frac{1}{Q_{\text{TLS}}(\bar{n}, T)} + \frac{1}{Q_{\text{QP}}(T)} + \frac{1}{Q_{\text{other}}}
\end{equation}

The three terms account for TLS loss ($Q_{\text{TLS}}$), equilibrium quasiparticle loss ($Q_{\text{QP}}$), and power- and temperature-independent loss ($Q_{\text{other}}$), respectively. $Q_{\text{TLS}}$ is given by:

\begin{equation}
    Q_{\text{TLS}}(\bar{n}, T) = Q_{\text{TLS,0}} \frac{\sqrt{1+(\frac{\bar{n}^{\beta_{2}}}{DT^{\beta_{1}}})\tanh(\frac{\hbar\omega}{2k_{B}T})}}{\tanh(\frac{\hbar\omega}{2k_{B}T})}
\end{equation}
where $\omega$, $T$, and $\bar{n}$ are the angular frequency of the resonator, temperature, and photon number, respectively. $D$, $\beta_{1}$, and $\beta_{2}$ are fit parameters that characterize the TLS saturation. We extract $Q_{\text{TLS,0}}$, which represents TLS loss in the low-temperature and low-power limit and tabulate the value for each resonator in Table~\ref{table:QTLS0}. 

\FloatBarrier \begin{table}[!htbp]
\centering
\caption{\label{table:QTLS0} Summary of $p_{\textrm{MS}}$, resonator type, oxide thickness, and $Q_{\textrm{TLS,0}}$ for the resonators presented in Fig.~1a of the main text. Error for each data point represents the s.d. of the fit to the loss model, Eq.~\ref{eq:Qint}.}
\begin{tabular}{ccccc}
    \hline
    \hline
    $p_{\textrm{MS}}$ $(\times 10^{-4})$ &   Resonator Type   & Oxide Thickness    & $Q_{\textrm{TLS,0}}$ \\
    \hline
    1.38 &   LE &   14 nm (evaporated)    &   (0.34 $\pm$ 0.02) $\times 10^{6}$\\
    1.00 &   LE  &   14 nm (evaporated)    &   (0.39 $\pm$ 0.02) $\times 10^{6}$\\
    4.31 &   LE  &   14 nm (evaporated)    &   (0.12 $\pm$ 0.01) $\times 10^{6}$\\
    2.24 &   LE  &   14 nm (evaporated)    &   (0.20 $\pm$ 0.02) $\times 10^{6}$\\

    5.19 &   CPW &   14 nm (evaporated)    &   (0.07 $\pm$ 0.01) $\times 10^{6}$\\
    3.95 &   CPW  &   14 nm (evaporated)    &   (0.08 $\pm$ 0.01) $\times 10^{6}$\\
    3.52 &   CPW  &   14 nm (evaporated)    &   (0.06 $\pm$ 0.01) $\times 10^{6}$\\
    6.23 &   CPW  &   14 nm (evaporated)    &   (0.07 $\pm$ 0.01) $\times 10^{6}$\\
    \hline
    5.19 &   CPW &   7 nm (evaporated)    &   (0.25 $\pm$ 0.02) $\times 10^{6}$\\
    4.47 &   CPW  &   7 nm (evaporated)    &   (0.26 $\pm$ 0.02) $\times 10^{6}$\\
    3.52 &   CPW  &   7 nm (evaporated)    &   (0.25 $\pm$ 0.03) $\times 10^{6}$\\
    6.23 &   CPW  &   7 nm (evaporated)    &   (0.24 $\pm$ 0.04) $\times 10^{6}$\\
    \hline
    \hline
\end{tabular}
\end{table} \FloatBarrier
The extracted $Q_{TLS,0}$ (Table~\ref{table:QTLS0}) are plotted as a function of surface participation ratio ($p_{MS}$) to estimate the surface loss contribution (Fig.~1a of the main text). We extract the total surface loss for 7~nm and 14~nm of Ta$_{2}$O$_{5}$ to be Total Measured Loss (7~nm) $=(8.7 \pm 0.8) \times 10^{-3}$ and Total Measured Loss (14~nm) $=(2.9 \pm 0.6) \times 10^{-2}$, respectively. We then isolate the loss tangent of 7~nm and 14~nm evaporated Ta$_{2}$O$_{5}$ using Eq.~\ref{eq:loss},

\begin{equation}
    \text{Total Measured Loss} = \underbrace{p_\text{MA} \tan \delta_\text{MA} + p_\text{SA} \tan \delta_\text{SA} + p_\text{MS} \tan \delta_\text{MS}}_{\text{Surface Loss Measured for Ta-on-Si Resonators}} + p_\text{Ta$_{2}$O$_{5}$, MA} \tan \delta_\text{Ta$_{2}$O$_{5}$} + p_\text{Ta$_{2}$O$_{5}$, SA} \tan \delta_\text{Ta$_{2}$O$_{5}$}
    \label{eq:loss}
\end{equation}
where the surface loss measured for Ta-on-Si resonators is $(11.3 \pm 0.5) \times 10^{-4}$~\cite{Bland2025}. The extracted loss tangents for Ta$_{2}$O$_{5}$ from 7~nm and 14~nm evaporated Ta$_{2}$O$_{5}$ are found to be $(11.6 \pm 1.2) \times 10^{-4}$ and $(10.7 \pm 1.2) \times 10^{-4}$ per 2.5~nm, respectively. Here we compare to 2.5~nm because it is similar to the oxide thickness for bare Ta-on-Si devices. The extracted loss tangent for evaporated Ta$_{2}$O$_{5}$ per 2.5~nm is comparable with the surface loss measured for Ta-on-Si resonators, indicating Ta$_{2}$O$_{5}$ is the dominant source of loss in Ta-on-Si devices.

We simulate the surface participation ratios at metal-air ($p_\text{Ta$_{2}$O$_{5}$, MA}$) and substrate-air ($p_\text{Ta$_{2}$O$_{5}$, SA}$) interfaces following the procedure described in \cite{crowley2023disentagling, Bland2025}, where the electric field energy in 7~nm and 14~nm interfacial layers with $\epsilon=10$ is computed using a 2D cross section in Ansys Maxwell. The electric field energy is also computed in the Si substrate with $\epsilon_{\text{Si}}=11.7$. The surface participation ratios are adjusted to account for the effect of the trench profile in the Si substrate~\cite{Bland2025}.

\begin{figure}[!htbp]
   \centering
  \includegraphics[width=0.4\textwidth]{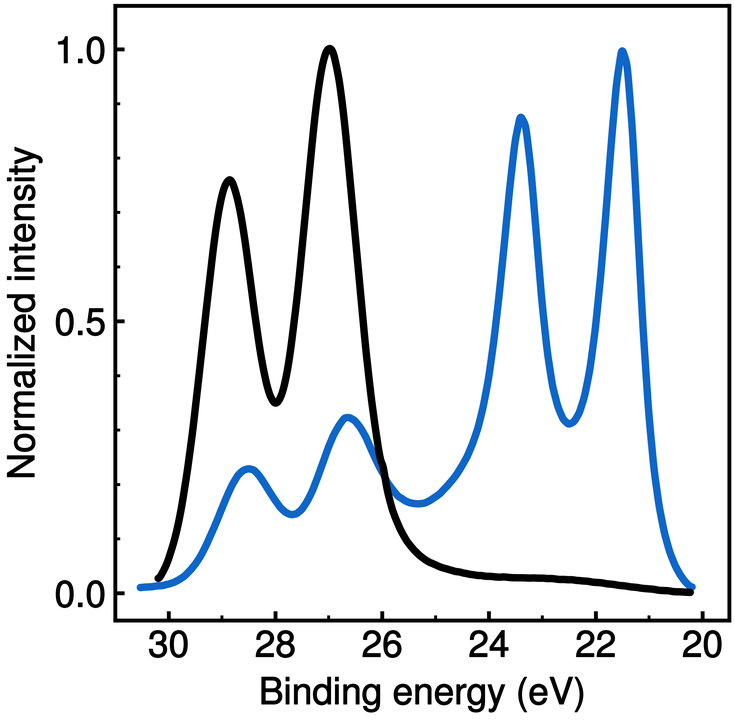}
  \caption{\textbf{Ta4f XPS Spectra for evaporated Ta$_{2}$O$_{5}$}: The Ta4f spectra for evaporated Ta$_{2}$O$_{5}$ (black) plotted against freshly grown Ta film (blue). The Gaussian lineshapes at $\sim$27~eV correspond to the Ta$^{+5}$ oxidation state. 
  }
   \label{XPS:Ta4f}
\end{figure}
We additionally compare the XPS spectra of evaporated Ta$_{2}$O$_{5}$ in a UHV chamber with a freshly grown Ta film. The Ta4f XPS spectrum for the evaporated Ta$_{2}$O$_{5}$ shows Gaussian lineshapes at $\sim$27~eV consistent with what is observed for the native surface oxide of Ta films (Extended Data Fig.~\ref{XPS:Ta4f}). 

\FloatBarrier
\section{Surface Loss of Reduced Surface Tantalum Oxide}

\begin{figure}[!htbp]
   \centering
  \includegraphics[width=0.5\textwidth]{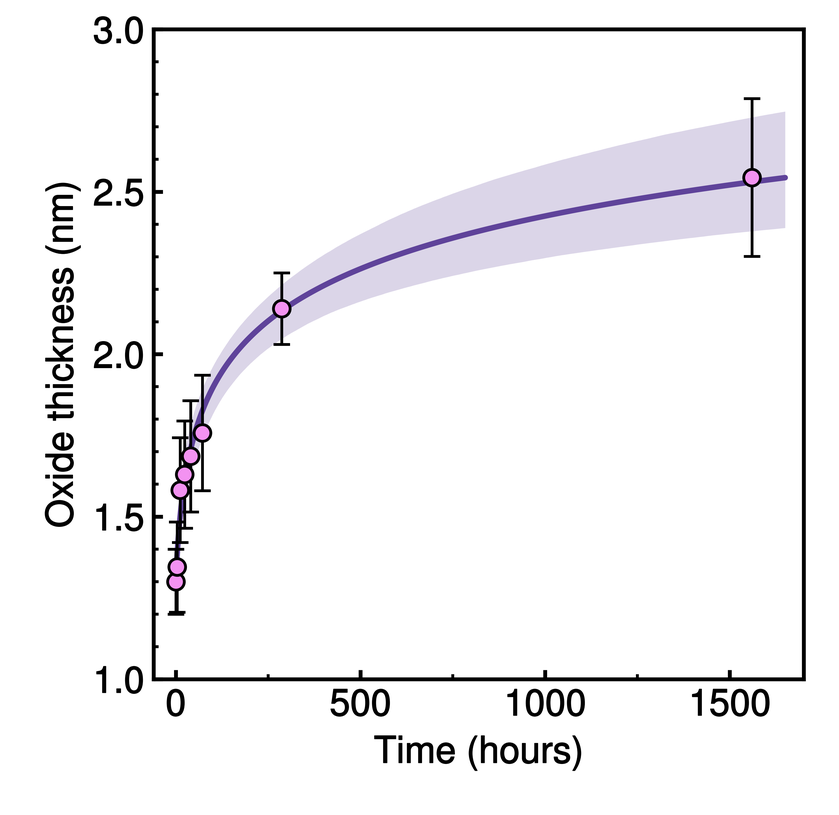}
  \caption{\textbf{Oxide Regrowth Rate for Ta$_{2}$O$_{5}$}: Oxide thicknesses calculated for a native oxide on tantalum film as a function of time. The fitted line (purple) shows rapid oxide growth within the first few hours, followed by a logarithmic dependence under which the growth slows to a thickness of $\sim 2.5$~nm after two months. The shaded band is the 1$\sigma$ confidence interval of the fit, obtained by resampling each data point from a Gaussian distribution with a standard deviation equal to its error bar, refitting 10000 times, and taking the 16th to 84th percentile range of the refitted curves.
    }
  \label{MC-rate}
\end{figure}

\begin{figure}[!htbp]
   \centering
  \includegraphics[width=1\textwidth]{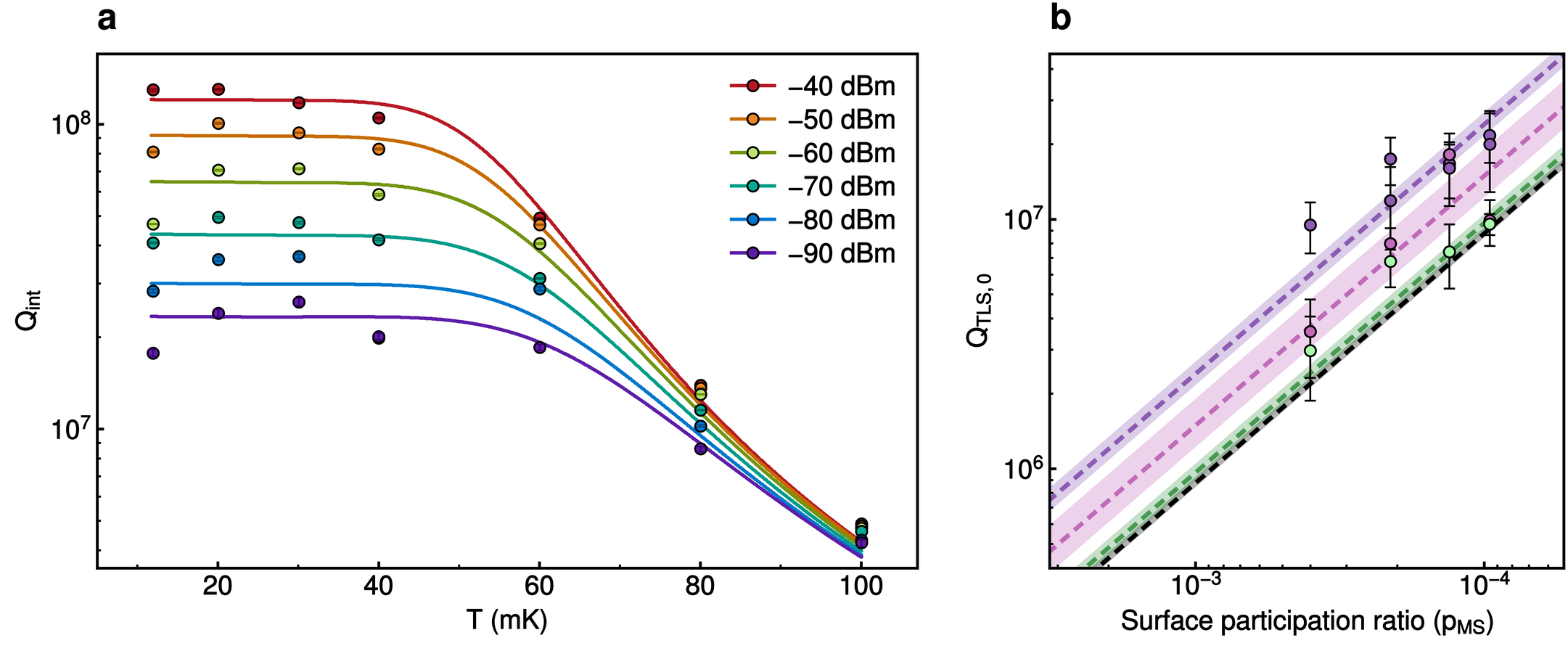}
  \caption{\textbf{Q$_{\text{TLS,0}}$ as a Function of Surface Participation Ratio (SPR) for Reduced Ta$_{2}$O$_{5}$}: (a) $Q_{\text{int}}$ as a function of temperature for a reduced Ta$_{2}$O$_{5}$ LE resonator with varying applied microwave power from $-40$~dBm (red) to $-90$~dBm (purple). Solid lines show the best fit to the dataset following the model in~\cite{crowley2023disentagling}. The data presented are for a LE resonator with a gap size of 65~$\mu$m. Error bars for each data point represent the s.d. of the fit. (b) The extracted $Q_{\text{TLS,0}}$ as a function of surface participation ratio ($p_{MS}$). The surface loss tangent for resonators with surface oxide of $\sim 1.3$ nm is $(4.2 \pm 0.4) \times 10^{-4}$ (purple), the same device after exposure to atmosphere for 12 days and over two months are $(6.7 \pm 1.4) \times 10^{-4}$ (pink) and $(10.4 \pm 0.8) \times 10^{-4}$ (green), respectively. The black dashed line is surface loss tangent of standard Ta-on-Si devices $(11.3 \pm 0.5) \times 10^{-4}$~\cite{Bland2025}. The reported uncertainty in the surface loss represents the s.d. of the fit.
  }
   \label{FigS2:KOH_SurfaceLoss}
\end{figure}

We reduce the surface oxide on state-of-the-art Ta-on-Si resonators to a thickness of ($1.3$~nm) (Fig.~1c), similar to that of a freshly grown Ta film, and limit the resonators' exposure to ambient conditions to at most two hours before cooldown (Extended Data Fig.~\ref{MC-rate}). We remove fabrication hydrocarbon residue by dipping the devices in piranha solution (2:1  H$_{2}$SO$_{4}$:H$_{2}$O$_{2}$) for 20~minutes. The tantalum oxide is minimized by dipping the devices in $4.9\%$ hydrogen fluoride (HF) for three minutes, which can etch the tantalum. However, to accommodate the change in the device profile due to tantalum etching in HF, we first use heated potassium hydroxide ($40\%$ KOH) with 10$\%$ of the volume 2-propanol at 60~$^{\circ}$C for 15 seconds, followed by three consecutive rinses in beakers of DI water and sonication in 2-propanol for three minutes to increase the undercut in Ta-on-Si devices. We then perform the $4.9\%$ HF dip to fully strip the oxide layers from the MA and SA interfaces. Finally, we anneal the devices at $250~^{\circ}\textrm{C}$ for 16 hours to remove any hydrogen contamination introduced during post-fabrication processing~\cite{Lozano2025}. The $Q_{int}$ as a function of temperature and microwave power for a LE resonator with a gap of 65~$\mu m$ is shown in Extended Data Fig.~\ref{FigS2:KOH_SurfaceLoss}a. The measured reduced oxide ($1.3$~nm thickness) resonators exhibit a surface loss tangent of ($\tan \delta_{\mathrm{reduced~oxide}} = (4.2 \pm 0.4) \times 10^{-4}$) (Extended Data Fig.\ref{FigS2:KOH_SurfaceLoss}b), a factor of $\sim 2.7$ lower than in the Ta-on-Si devices in Ref.~\cite{Bland2025}. We then keep the device packaged and remeasure after 12 days of exposure to atmosphere (corresponding to a thickness of $\sim 2$~nm), obtaining a loss tangent of ($\tan^{\mathrm{12~days}}\delta_{\mathrm{reduced~oxide}} = (6.7 \pm 1.4) \times 10^{-4}$) (Extended Data Fig.\ref{FigS2:KOH_SurfaceLoss}b). Lastly, we store the device in ambient conditions for over two months to saturate the surface oxide (corresponding to a thickness of 2.5 nm), after which the loss tangent increases to ($\tan^{\mathrm{two~months}}\delta_{\mathrm{reduced~oxide}} = (10.4 \pm 0.8) \times 10^{-4}$) (Extended Data Fig.\ref{FigS2:KOH_SurfaceLoss}b), within the range measured for standard Ta-on-Si devices ($\tan\delta_{\mathrm{Ta-on-Si}} = (11.3 \pm 0.5) \times 10^{-4}$)~\cite{Bland2025}. 

\FloatBarrier \begin{table}[!htbp]
\centering
\caption{\label{table:QTLS0_reduced} Summary of $p_{\textrm{MS}}$, resonator type, oxide thickness, and $Q_{\textrm{TLS,0}}$ for the reduced Ta$_{2}$O$_{5}$ resonators. Error for each data point represents the s.d. of the fit to the loss model in Eq.~\ref{eq:Qint}.}
\begin{tabular}{ccccc}
    \hline
    \hline
    $p_{\textrm{MS}}$ $(\times 10^{-4})$ &   Resonator Type   & Oxide Thickness    & $Q_{\textrm{TLS,0}}$ \\
    \hline
    1.32 &   LE &   1.3 nm   &   (1.67 $\pm$ 0.54) $\times 10^{7}$\\
    0.96 &   LE  &  1.3 nm    &   (2.17 $\pm$ 0.48) $\times 10^{7}$\\
    4.00 &   LE  &  1.3 nm    &   (0.95 $\pm$ 0.22) $\times 10^{7}$\\
    2.11 &   LE  &  1.3 nm    &   (1.75 $\pm$ 0.38) $\times 10^{7}$\\

    1.32 &   LE &   1.3 nm    &   (1.60 $\pm$ 0.39) $\times 10^{7}$\\
    0.96 &   LE  &  1.3 nm    &   (2.00 $\pm$ 0.71) $\times 10^{7}$\\
    2.11 &   LE  &  1.3 nm    &   (1.19 $\pm$ 0.43) $\times 10^{7}$\\
    \hline
    \hline
\end{tabular}
\end{table} \FloatBarrier
\FloatBarrier
\section{SPR Dependence with Undercut Depth}

\begin{figure}[!htbp]
   \centering
  \includegraphics[width=1\textwidth]{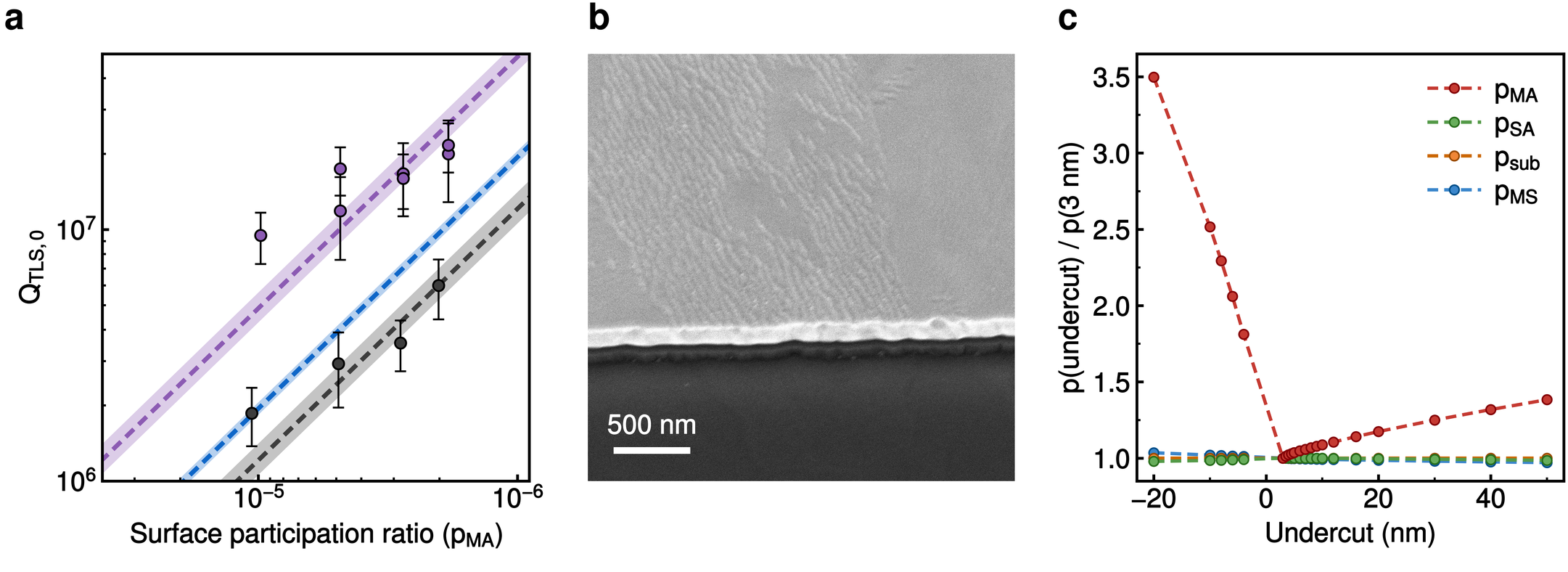}
  \caption{\textbf{Optimizing the Device Surface Participation Ratio ($p_{MA}$)}: (a) The extracted $Q_{\text{TLS,0}}$ as a function of surface participation ratio ($p_{\text{MA}}$). The estimated surface loss tangent for resonators which undergo piranha, KOH, diluted HF (3~min), and 250~$^{\circ}$C annealing steps is $(2.1 \pm 0.3) \times 10^{-2}$ (purple).  The estimated surface loss tangent for resonators which undergo piranha, diluted HF (5~min), and 400~$^{\circ}$C annealing steps is $(8.3 \pm 1.2) \times 10^{-2}$ (black). The blue dashed line is the estimated surface loss tangent of Ta-on-Si resonators, $(5.2 \pm 0.3) \times 10^{-2}$~\cite{Bland2025}. (b) A longer etch in diluted HF results in etching of the Ta metal which creates a step edge $\sim 20$~nm and removal of the undercut profile in Ta-on-Si devices. (c) A comparison between the surface participation ratios for metal-air (red), substrate-air (green), and metal-substrate (blue) interfaces and substrate (orange) shows that creation of a step edge in Si increases $p_{\text{MA}}$ by a factor of 3.5 compared to standard Ta-on-Si devices with 3~nm of undercut profile, while other interfaces do not change.}
  \label{fig:undercut}
\end{figure}

The 4.9\% HF processing of the chips etches some of the underlying metal, creating a step edge where the Si extends past the Ta sidewall by approximately 20 nm. A comparison between devices which undergo a longer HF etch step (5 minutes) with devices that undergo a shorter HF etch step (3 minutes) with additional KOH solution etching shows an increase in surface loss by a factor of four (Extended Data Fig.~\ref{fig:undercut}a). Additional simulations are conducted to characterize the effect of this step edge on SPR (Extended Data Fig.~\ref{fig:undercut}c). These simulations reveal that the $p_\text{MS}$, $p_\text{SA}$, and $p_\text{sub}$ are essentially constant with undercut depth profile; however, $p_\text{MA}$ has a minimum at 3~nm (corresponding to the assumed oxide thickness). $p_\text{MA}$ steadily increases with additional undercutting of the Ta sidewalls, and rapidly increases with increasing step edge width (represented as negative undercut). The $p_\text{MA}$ for a resonator with a 20 nm step edge is $\sim$3.5 times higher than a resonator with 3~nm of undercut; this increased participation is responsible for the increase in surface loss for the devices with no KOH solution processing step (Extended Data Fig.~\ref{fig:undercut}c). 

\FloatBarrier
\section{Optimizing Annealing Conditions}
\begin{figure}[!htbp]
   \centering
  \includegraphics[width=0.8\textwidth]{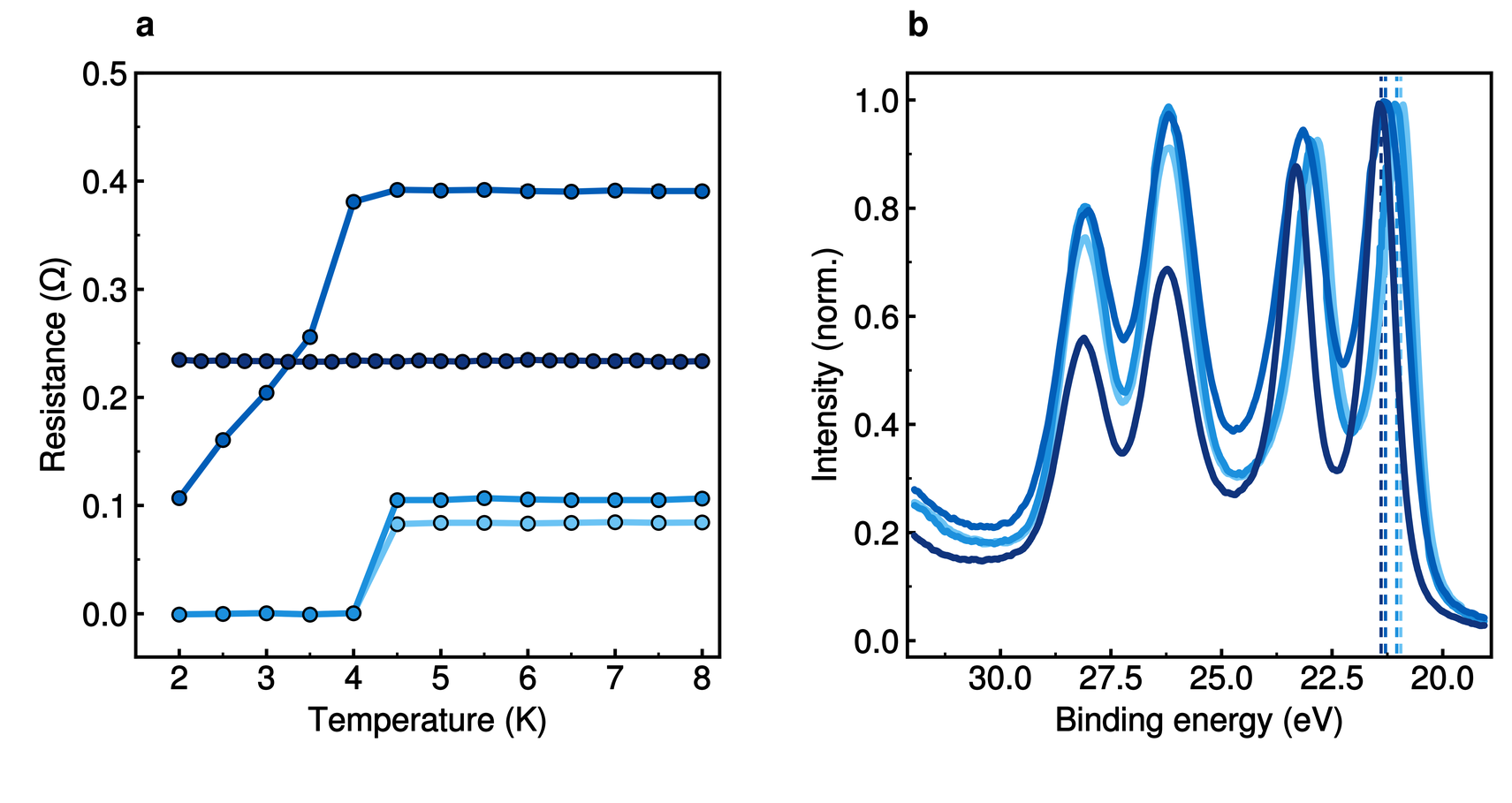}
  \caption{\textbf{Hydrogen Diffusion in Ta Films}: For both plots, light blue to dark blue curves correspond to 1, 3, 5, and 10 minutes of HF treatment, respectively. (a) Resistance as a function of temperature for Ta-on-Si films at zero applied magnetic field. Error bars represent uncertainties arising from instrumental noise. As the diluted HF etch duration increases, the transition temperature observed in Ta films decreases. (b) Ta4f XPS spectrum showing a pair of spin–orbit split peaks around 21~eV corresponding to metallic Ta and a broad feature around 27~eV associated with the tantalum oxide peak. The metallic Ta peak shifts to a higher binding energy as the diluted HF etch duration increases. Similar behavior is reported for Ta films as the etch duration in diluted HF increases~\cite{Lozano2025}.
}
  \label{DC_HF}
\end{figure}

\begin{figure}[!htbp]
   \centering
  \includegraphics[width=1\textwidth]{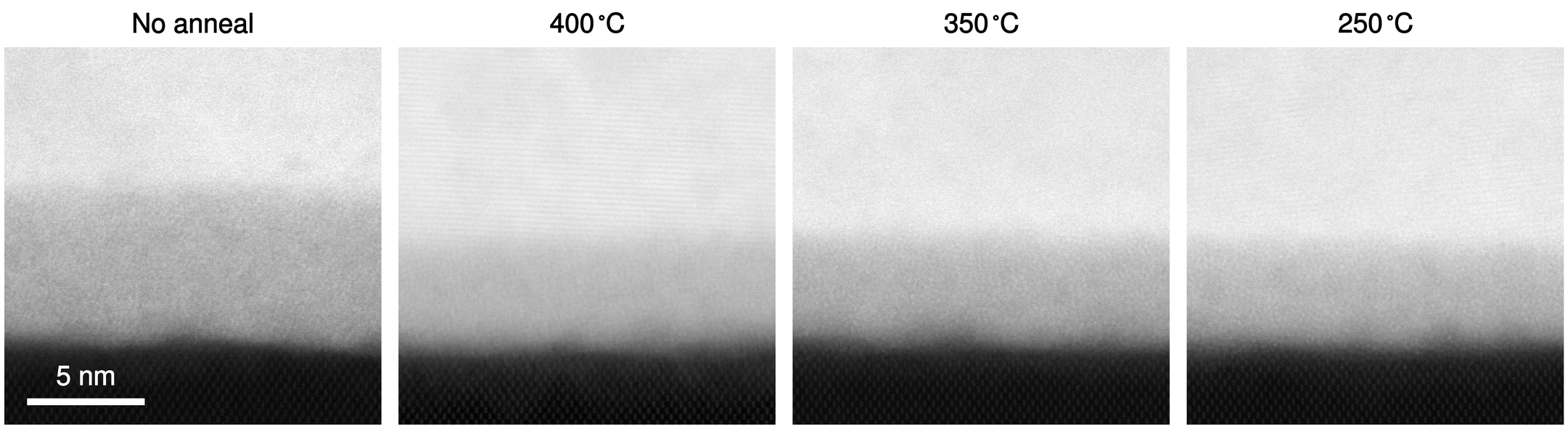}
  \caption{\textbf{Variation of Metal-Substrate Interface as a Function of Temperature}: The cross-sectional STEM images of the Ta–Si interface without annealing and after annealing at 400~$^{\circ}$C, 350~$^{\circ}$C, 250~$^{\circ}$C. The blurry area at the Ta–Si interface is amorphous Ta resulting from the lattice mismatch between Ta and Si. The thickness of this amorphous region is changing compared to samples without annealing.
}
  \label{TEM_anneal}
\end{figure}

\begin{figure}[!htbp]
   \centering
  \includegraphics[width=0.5\textwidth]{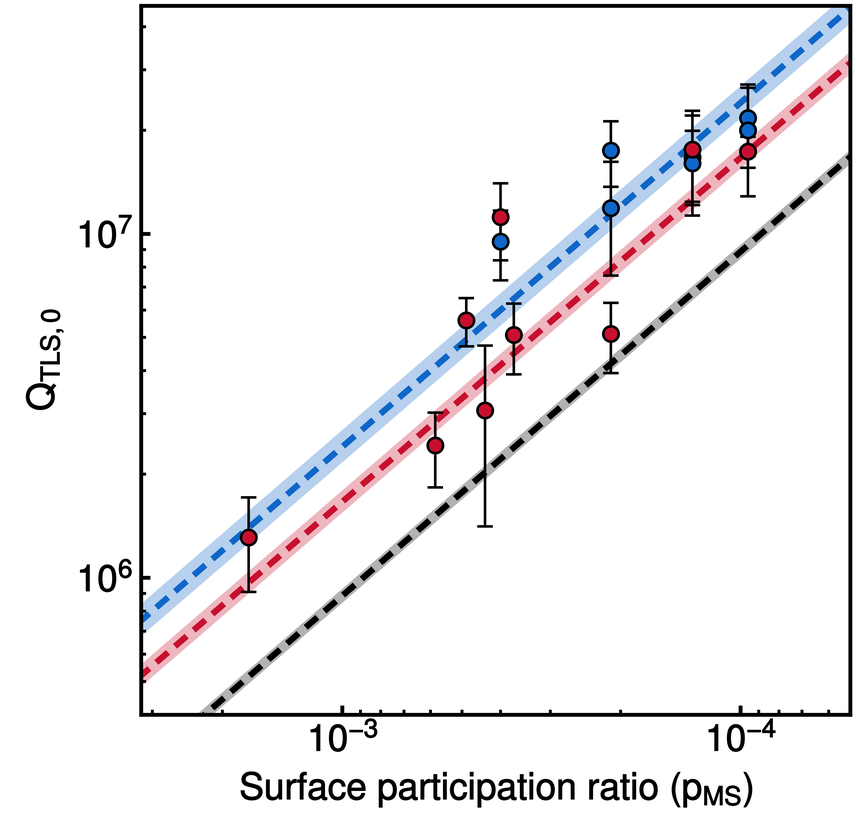}
  \caption{\textbf{$Q_{\text{TLS,0}}$ as a Function of the Metal–Substrate SPR ($p_{MS}$)}: The extracted $Q_{\text{TLS,0}}$ as a function of surface participation ratio ($p_{MS}$) for resonators annealed at 250~$^{\circ}$C (blue) and 350~$^{\circ}$C (red). The surface loss tangent for resonators annealed at 250~$^{\circ}$C is $(4.2 \pm 0.4) \times 10^{-4}$, while the surface loss tangent for resonators annealed at 350~$^{\circ}$C is $(6.1 \pm 0.7) \times 10^{-4}$, indicating the presence of additional surface loss, $(1.9 \pm 0.8) \times 10^{-4}$, in devices annealed at higher temperature. The black dashed line is the surface loss tangent of standard Ta-on-Si devices $(11.3 \pm 0.5) \times 10^{-4}$. The reported uncertainty in the surface loss represents the s.d. of the fit.
}
  \label{Qtls_temps}
\end{figure}

HF treatment leads to hydrogen diffusion into the tantalum metal, which degrades the superconducting phase and increases losses~\cite{Lozano2025}. We observe a commensurate decrease in the superconducting transition temperature in DC transport, as well as a shift in the binding energy of Ta4f oxide peaks in XPS (Extended Data Fig.~\ref{DC_HF}). We optimize the annealing procedure to remove the hydrogen contamination and avoid any structural damage of the Ta-on-Si films. A comparison between the amorphous layer on films without annealing and films heated to 400~$^{\circ}$C, 350~$^{\circ}$C, and 250~$^{\circ}$C indicates a change in the thickness of the amorphous Ta layer at the Ta-Si interface (Extended Data Fig.~\ref{TEM_anneal}). The reduced oxide Ta$_{2}$O$_{5}$ resonators annealed at 350~$^{\circ}$C for 16~hours in a UHV chamber show an additional surface loss $(1.9 \pm 0.8) \times 10^{-4}$ compared to what is estimated for reduced surface Ta$_{2}$O$_{5}$ resonators annealed at $250~^{\circ}$C for 16~hours in a UHV chamber (Extended Data Fig.~\ref{Qtls_temps}). The appearance of this additional surface loss combined with the change at the metal-substrate interface motivates future careful study of this interface.


\FloatBarrier
\section{Resonator and Qubit Designs}

\begin{figure}[!htbp]
   \centering
  \includegraphics[width=0.65\textwidth]{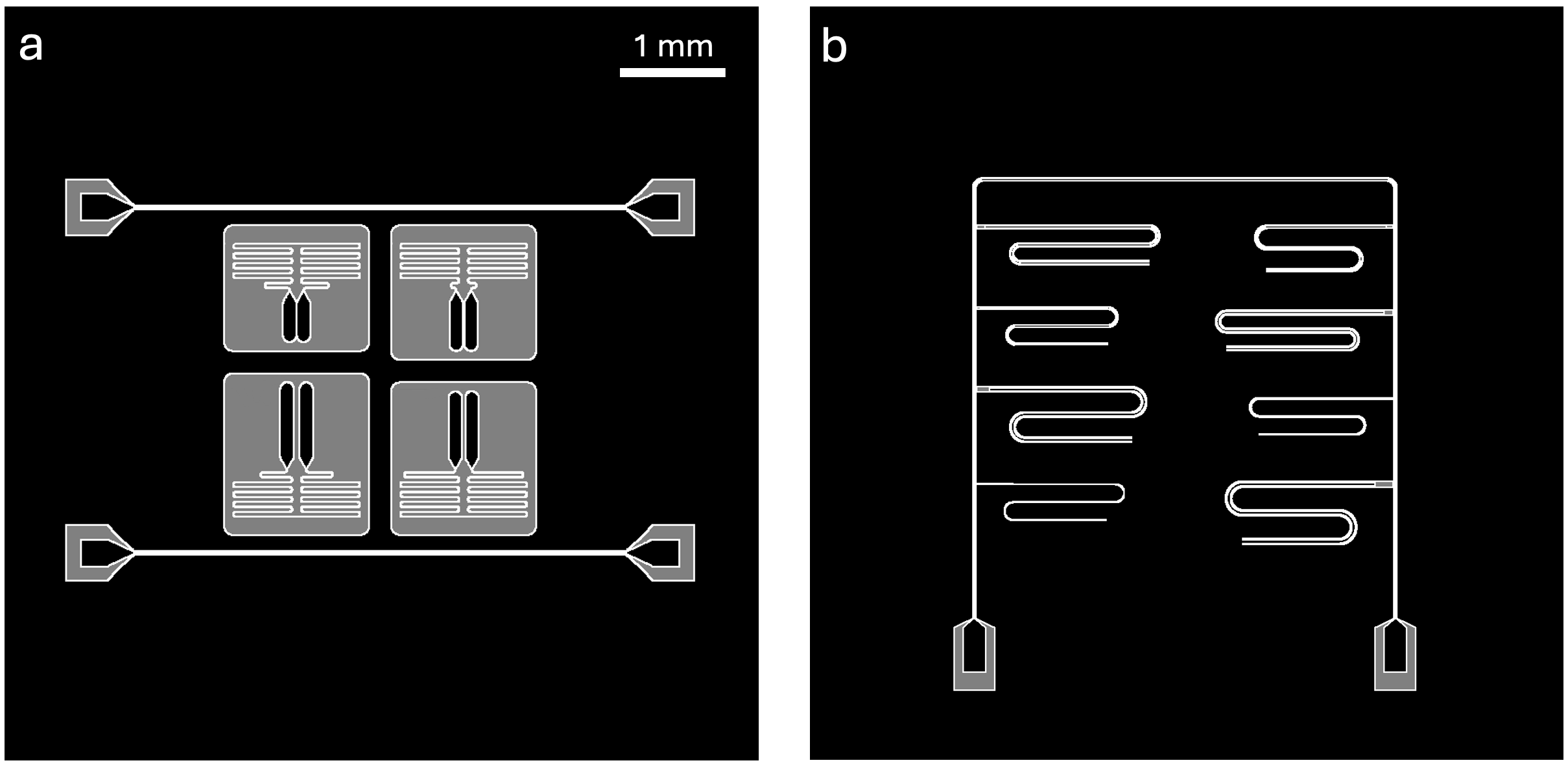}
  \caption{\textbf{Resonator Patterns}: Design pattern of (a) lumped-element with four resonators with 5, 15, 35, and 65~$\mu m$ capacitor pad gap and (b) co-planar waveguide resonators with 2, 4, 6, 8, 10, 12, 14, 16~$\mu m$ centerpin to ground plane distances. Scale bar is 1~mm.}
  \label{fig:res_gds}
\end{figure}

The LE chip design includes four resonators hanger-coupled to a feedline with frequencies between 4 and 5~GHz and capacitor pad gaps from 5 to 65~$\mu$m (Extended Data Fig.~\ref{fig:res_gds}a). The CPW chip design includes eight resonators hanger-coupled to a feedline with frequencies between 5.5 and 8~GHz and centerpin to ground plane distances from 2 to 16~$\mu$m (Extended Data Fig.~\ref{fig:res_gds}b). The designs used in this work are the same as the ones used in \cite{Bland2025}. The coupling of each resonator to the feedline was designed to be approximately the same as the low-power internal quality factor to achieve optimal signal to noise ratio.

\begin{figure}[!htbp]
   \centering
  \includegraphics[width=0.65\textwidth]{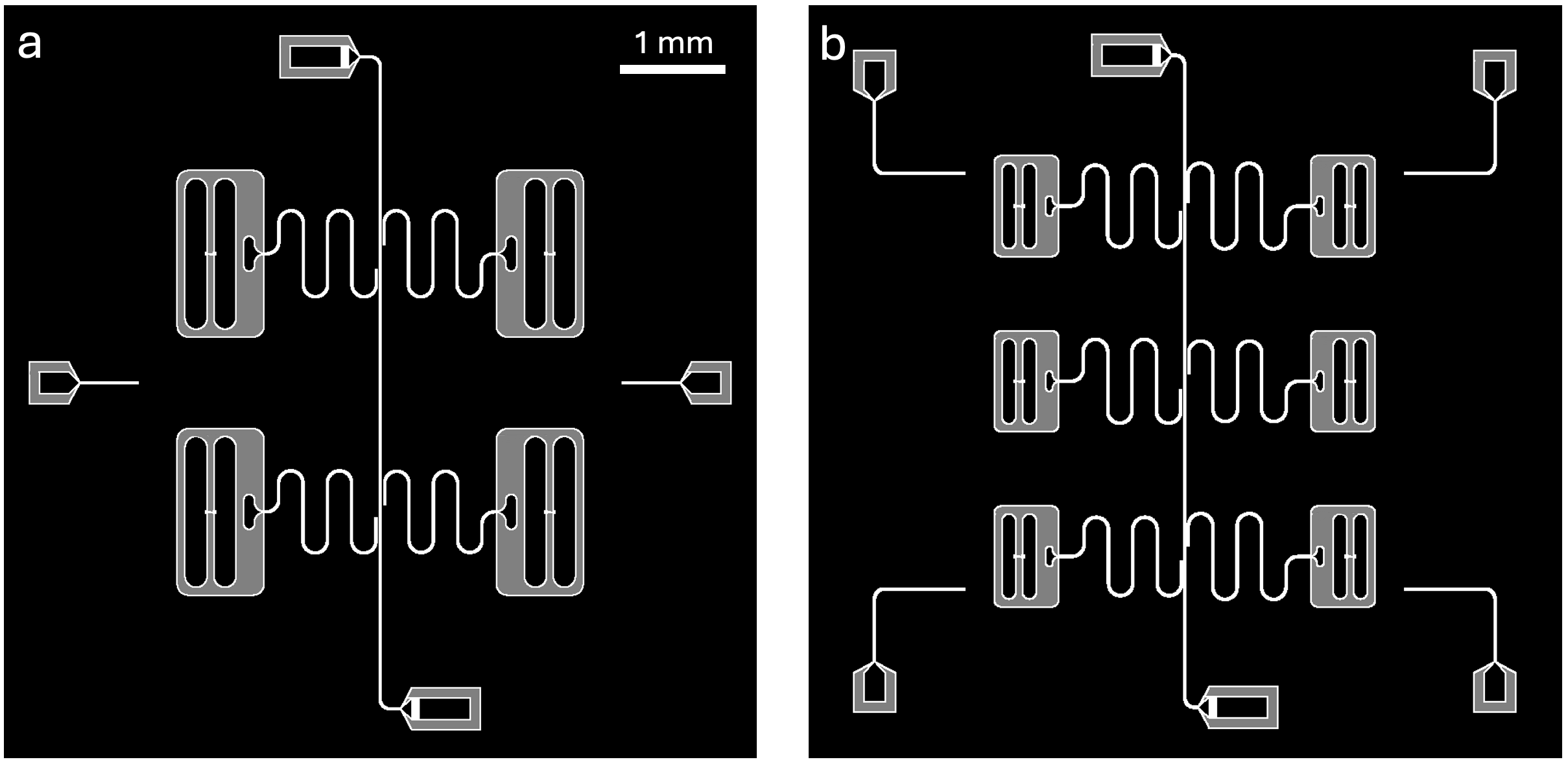}
  \caption{\textbf{Qubit Patterns}: Design pattern of qubits with $E_C/h =$ (a) 90~MHz and (b) 175~MHz. Scale bar is 1~mm.}
  \label{fig:qubit_gds}
\end{figure}

Two qubit designs were fabricated and measured in this work. To reduce the operating qubit frequency, we reduced E$_{C}$ by increasing the size of the capacitor. Extended Data Fig.~\ref{fig:qubit_gds}a shows the design of transmons with $E_C/h = 90$~MHz which are capacitively coupled to readout resonators and inductively coupled to a central Purcell filter that acts as the feedline. We also added two microwave drive lines for increased drivability. Extended Data Fig.~\ref{fig:qubit_gds}b shows the design of transmons with $E_C/h = 175$~MHz, which is the same design used in \cite{Bland2025}. The qubit parameters are shown in Table~\ref{table:devparams}. The capacitor pads in the transmons with $E_C/h = 90$~MHz are three times larger than the transmons with $E_C/h = 175$~MHz.

\FloatBarrier \begin{table}[!htbp]
    \centering
        \caption{\textbf{Device Parameters}: Transmon device parameters for designs with $E_C/h = 90$~MHz and 175~MHz.}
    \begin{tabular}{ccccccc}
        \hline
        \hline
        {$\omega_q/2\pi$~(GHz)} & {$\omega_r/2\pi$~(GHz)} & {$E_{\mathrm C}/h$~(MHz)} & {$\kappa/2\pi$~(MHz)} & {$\chi/2\pi$~(MHz)} & {$T_{1,p}$~(ms)} \\
        \hline
        $2.5--3.6$   & $6.8-7.3$ & $175$  & $0.3$   & $0.3$   & $>10$   \\
        $1.3-2.0$   & $6.8-7.3$ & $90$  & $0.3$   & $0.3$   & $>10$   \\
        \hline
        \hline
    \end{tabular}
    \label{table:devparams}
\end{table} \FloatBarrier
\FloatBarrier
\section{Qubit SPR Simulation}
To quantify the loss tangent of each dielectric interface, we use surface participation ratio (SPR) analysis~\cite{wang2015spr} to extract the loss tangents from the quality factor measurements and the simulation of the energy participation at each interface, including the substrate-air (SA), metal-air (MA), and metal-substrate (MS) interfaces. The analysis consists of a 3D global simulation of the entire qubit geometry, a 2D cross-section simulation, and a simulation of the near-junction region. The global simulation uses the finite-element electromagnetic solver Ansys HFSS to obtain the device eigenfrequencies and the associated field distributions over the system of interest. However, this model has two main limitations: the electric field diverges at the sharp edges of the metal pads, and the junction structure is oversimplified. Each of the two additional simulations addresses one of these issues, which allows us to refine the global simulation and obtain a more complete and accurate description of the SPR.

\begin{figure}[!htbp]
    \centering
    \includegraphics[width=1\textwidth]{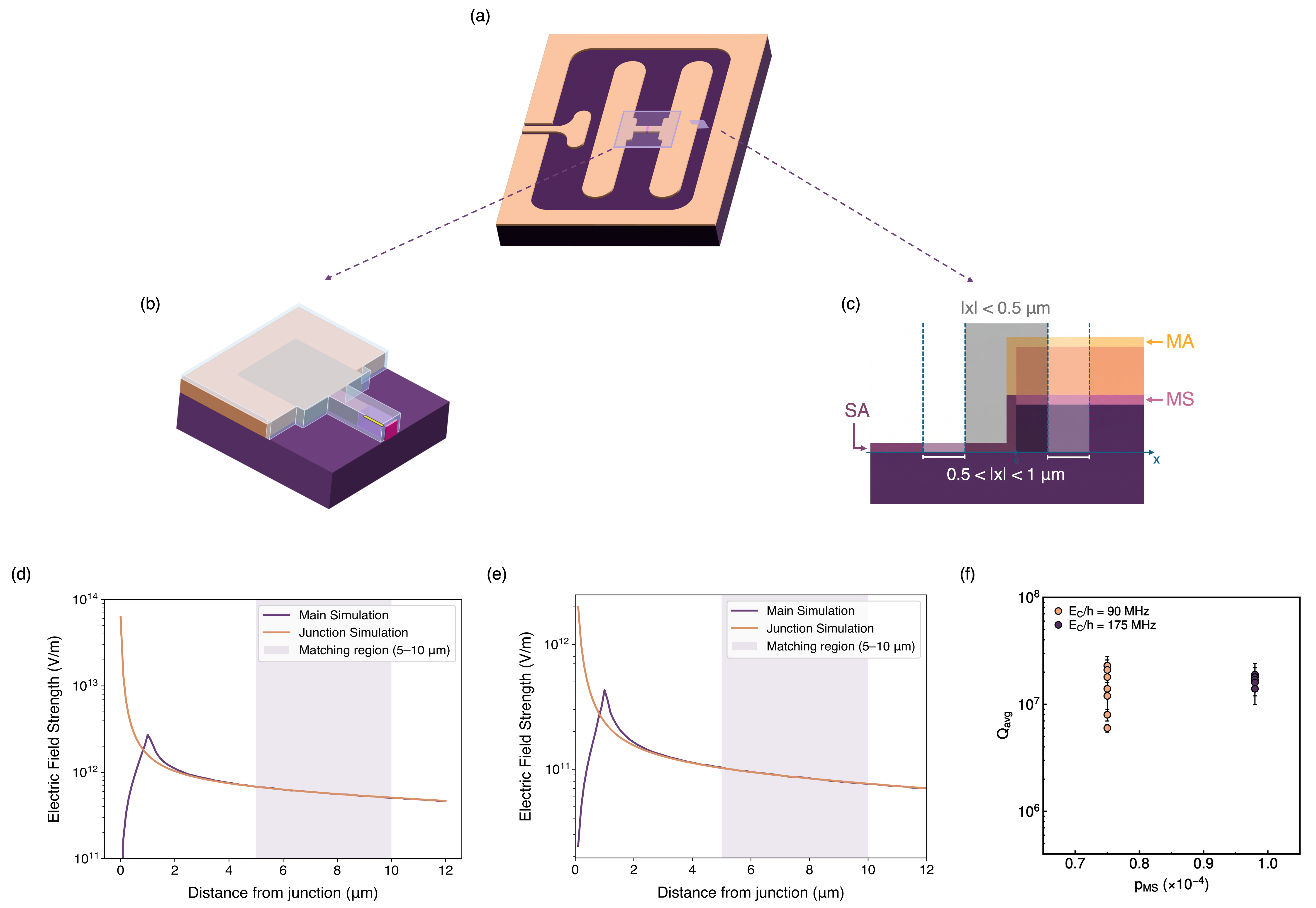}
    \caption{\textbf{Schematics of the Three-Step SPR Simulation.}
    (a) Global eigenmode model. The patterned metal film (orange) includes the transmon pads, the junction leads, and the portions of the readout resonator and ground plane near the qubit. All metal films are modeled as 2D sheets with no thickness sitting on the Si substrate (dark purple), and the  Josephson junction (pink) is represented as a lumped element. (b) The junction model includes the metal thickness and the 3~nm layers at the interfaces. The static excitation on one electrode is set to a fixed voltage, and an antisymmetric boundary condition is applied at the junction. To stitch the junction result back into the global solution, we match the electric fields along the centerline (yellow) of the leads over the section 5--10~$\mu$m from the junction. (c) The 2D cross-section simulation gives the electric field distribution near the edge of the pads. The black and white shaded regions respectively mark the diverging and converging edge layers, which are used to match the 2D and global results. (d, e) Centerline electric-field magnitude for the qubits with $E_C/h=90$~MHz and 175~MHz, respectively. The shaded region is where the rescaling of the junction simulation (orange) results is performed to match the global simulation (purple). (f) Time-averaged quality factor, $Q_{\mathrm{avg}}$, versus simulated metal--substrate participation ratio, $p_{\mathrm{MS}}$, for transmons with charging energies $E_C/h=90$~MHz (peach) and 175~MHz (dark purple). The quality factors are similar between the two designs despite their different SPRs. Each point represents one qubit, with error bars indicating the s.d. from repeated measurements.}
    \label{fig:SPR_Simulation}
\end{figure}

In the global simulation (Extended Data Fig.~\ref{fig:SPR_Simulation}a), we use the HFSS eigenmode solver to calculate the 3D electric field around each qubit. We model the patterned Ta film as 2D sheets with no thickness on top of the Si substrate. The junction region consists of simplified junction leads and a 2~$\mu$m $\times$ 2~$\mu$m lumped-element square sheet with an inductance of 15~nH to represent the linear inductance of the Josephson junction. The energy participation is computed by integrating the energy density at the surface offset by 3~nm from the metal film or substrate surface. We discard the fields in the ``diverging edge layer", defined as the region within 0.5~$\mu$m of the perimeter of the metal sheets. To recover the energy in this layer, we match the 2D cross-section results to the global results in the ``converging edge layer", the region 0.5--1~$\mu$m from the perimeter. In the 2D cross-section simulation (Extended Data Fig.~\ref{fig:SPR_Simulation}c), we use the Ansys Maxwell 2D electrostatic solver to model the region near the edge of an electrode pad. The simulation includes a 400~nm trench profile of the Si substrate and treats the SA, MA, and MS interfaces as layers with a thickness of 3~nm. The edge region is divided into the same interface layers as the global simulation. For each interface, we calculate the ratio of the energy participation in the diverging edge layer to that in the converging edge layer. We then multiply this ratio by the corresponding energy in the converging edge layer from the global simulation to recover the energy in the diverging edge layer. Finally, the junction simulation (Extended Data Fig.~\ref{fig:SPR_Simulation}b) resolves the detailed geometry within roughly 200~$\mu$m of the junction. Using the Ansys Maxwell 3D electrostatic solver, we explicitly model 3~nm-thick layers at all three interfaces in between the metal, substrate, and vacuum. The resulting participation ratios are then stitched back into the global simulation by rescaling the local electric fields to match those along the centerline of the junction leads in the global model (Extended Data Fig.~\ref{fig:SPR_Simulation}d and~\ref{fig:SPR_Simulation}e). The simulated metal--substrate participation ratios are $p_{\mathrm{MS}}=0.75\times10^{-4}$ and $0.98\times10^{-4}$ for the designs with charging energies $E_C/h=90$ and 175~MHz, respectively (Table~\ref{table:msparticipation}). The time-averaged quality factors overlap between the two designs (Extended Data Fig.~\ref{fig:SPR_Simulation}f).

\FloatBarrier \begin{table}[!htbp]
    \centering
        \caption{\textbf{Metal--Substrate Participation Ratios}: Simulated MS participation ratios at different regions for designs with $E_C/h = 90$~MHz and 175~MHz.}
    \begin{tabular}{ccccc}
        \hline
        \hline
        {$E_{\mathrm C}/h$~(MHz)} & {MS Junction Leads} & {MS Pads Interior} & {MS Pads Interface} & {Total} \\
        \hline
        $90$  & $0.08 \times 10^{-4}$ & $0.47 \times 10^{-4}$ & $0.20 \times 10^{-4}$ & $0.75 \times 10^{-4}$ \\
        $175$ & $0.16 \times 10^{-4}$ & $0.56 \times 10^{-4}$ & $0.26 \times 10^{-4}$ & $0.98 \times 10^{-4}$ \\
        \hline
        \hline
    \end{tabular}
    \label{table:msparticipation}
\end{table} \FloatBarrier

\FloatBarrier
\section{TLS Spectroscopy with AC Stark Shift}
We derive the qubit frequency shift due to an AC Stark shift drive, adapted from Ref.~\cite{lukin2016modern}. We begin with the generic system consisting of two energy levels and a drive:
\begin{equation}
H = \hbar \omega |1 \rangle \langle 1 | - (|0 \rangle \langle 1 | \mu_{0 1} + |1 \rangle \langle 0 | \mu_{1 0}) \cdot (\epsilon e^{-i\nu t} + \epsilon^* e^{i \nu t})
\end{equation}
\begin{equation}
|\psi \rangle = c_0(t)|0\rangle + c_1(t) |1 \rangle
\end{equation}
We write them as coupled differential equations, apply the rotating-wave approximation (RWA), and find:
\begin{equation}
    \frac{d}{dt}\begin{bmatrix}
        c_0\\
        \tilde{c}_1
    \end{bmatrix} = iM\begin{bmatrix}
        c_0\\
        \tilde{c}_1
    \end{bmatrix} \qquad \text{where} \; M = \begin{bmatrix}
        0 & \Omega^*\\
        \Omega & \delta
    \end{bmatrix}
\end{equation}
where $c_0$ is the ground state probability amplitude, $\tilde{c}_1$ is the excited state probability amplitude (in the drive frame), $\Omega = \mu_{10}\epsilon/\hbar$ is the coupling rate, and $\delta = \nu - \omega$ is the detuning between the drive and the transition.\\\\
We typically assume $|c_0(t)| \sim 1$ and $|c_1(t)| \ll 1$, but we are using a sufficiently strong drive, so this is not true. Therefore, we must compute the eigenvalues of $M$ directly:
\begin{equation}
    m_\pm = \frac{\delta \pm \sqrt{\delta^2 + 4|\Omega|^2}}{2}
\end{equation}
and $-m_-$ corresponds to the AC Stark shift.
The calibration is fit to a modified version of this equation:
\begin{equation}
    \Delta \omega_q (\Omega_s) = \frac{-\delta + \sqrt{\delta^2 + 4|\kappa\Omega_s|^2}}{2}
\end{equation}
where $\kappa$ is a fit parameter, which converts DAC units to frequency. We can also confirm that we recover the standard AC Stark relationship in the small drive limit $\Omega \ll \delta$:
\begin{align}
    m_- &= \frac{\delta - \sqrt{\delta^2 + 4|\Omega|^2}}{2}\\
    &= \frac{\delta -(\delta \sqrt{1 + 4|\Omega|^2/\delta^2})}{2}\\
    &= \frac{\delta - (\delta + 2\Omega^2/\delta)}{2} \qquad \text{because} \; \sqrt{1 + 4|\Omega^2|/\delta^2} \approx \delta + 2|\Omega|^2/\delta - 2|\Omega|^4/\delta^3\\
    &= \Omega^2 / \delta
\end{align}

\begin{figure}[!htbp]
   \centering
  \includegraphics[width=0.5\textwidth]{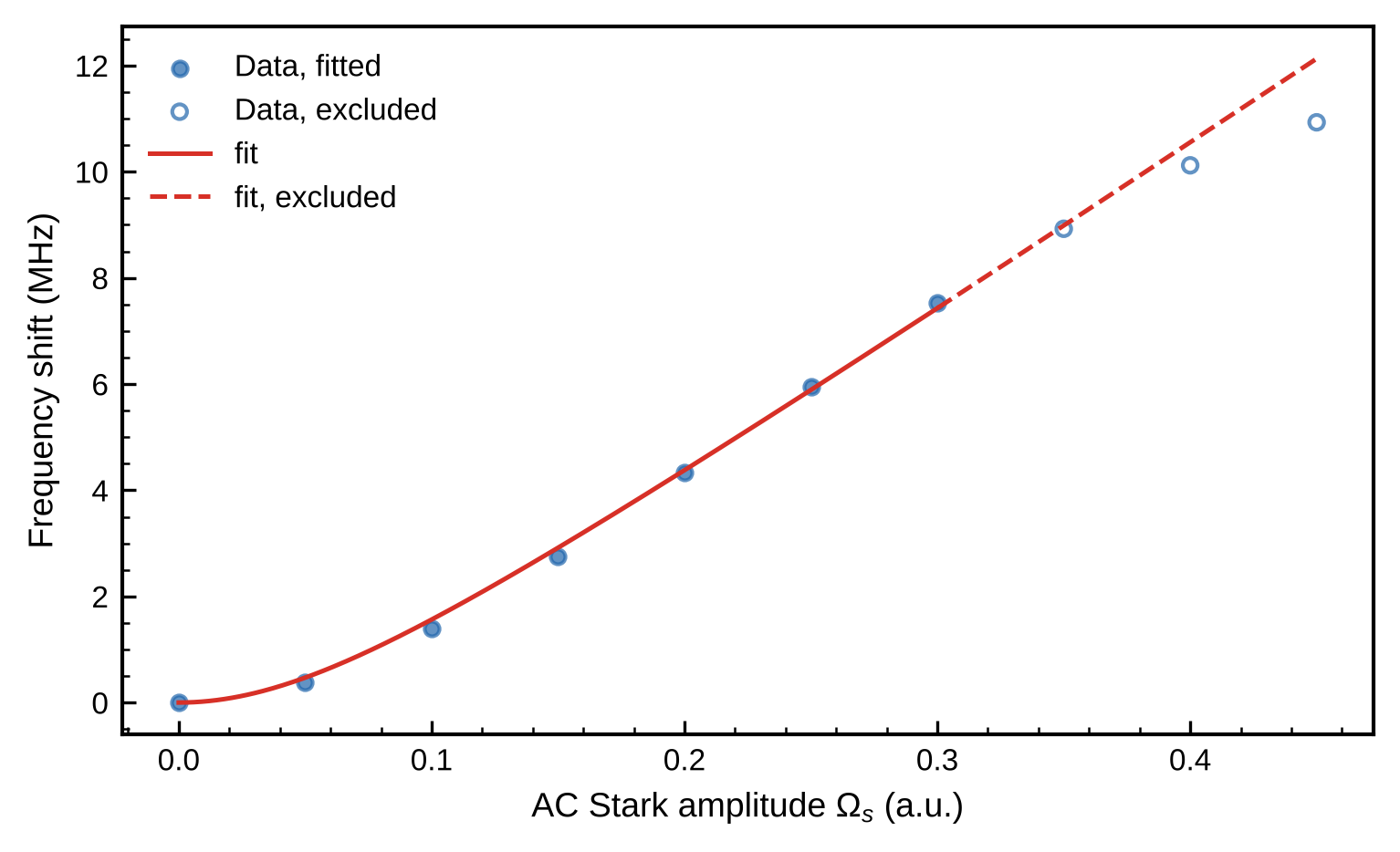}
  \caption{\textbf{AC Stark Calibration}: Frequency change as a function of AC Stark amplitude. The curve (red) is only fit to a subset of the data (solid blue points), and data where $\Omega_s > 0.3$ (open blue points) are excluded. 
}

   \label{gamma:relaxation AC Stark}
\end{figure}

We first calibrate the relationship between the amplitude of the detuned AC Stark pulse $\Omega_s$ and the resulting frequency shift $\Delta \omega_q(\Omega_s)$ using the same method as in \cite{carroll2022dynamics, yang_real-time_2026}. We do this with a modified Ramsey sequence where we play the detuned pulse during the free evolution time and measure the change in the qubit frequency. The data is then fit to 
\begin{equation}
    \Delta \omega_q (\Omega_s) = \frac{\sqrt{\delta^2 + 4|\kappa \Omega_s|^2} - \delta}{2}
\end{equation}
where the Stark shift pulse is detuned from the bare qubit frequency by $\delta$ and $\kappa$ is a fitting parameter to convert from DAC units to frequency, as explained in the previous section. We choose both positive and negative detuning in order to measure both above and below $\omega_q$.

\begin{figure}[!htbp]
   \centering
  \includegraphics[width=0.85\textwidth]{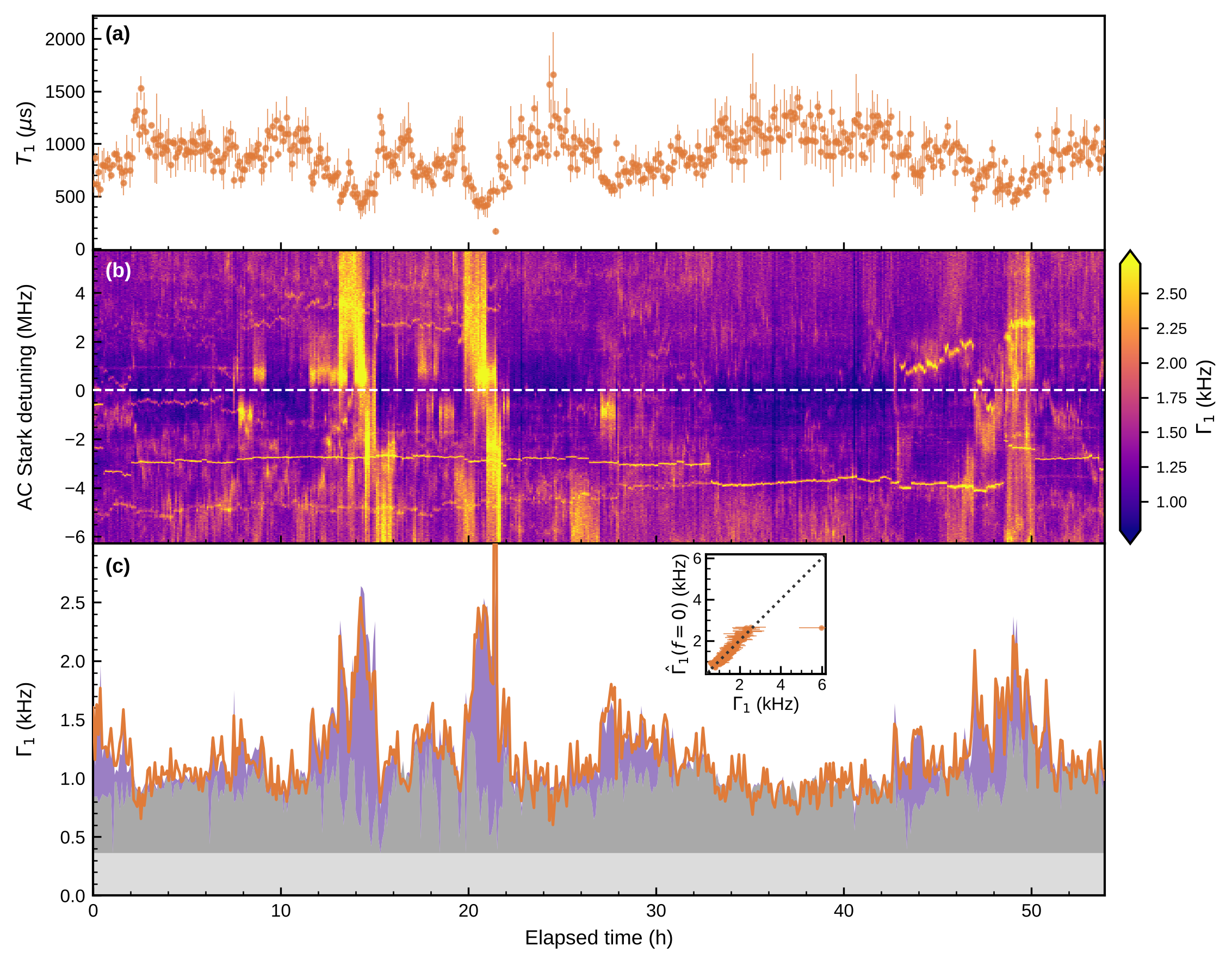}
  \caption{\textbf{TLS Spectroscopy with the AC Stark Shift}: (a) Measurement of $T_{1}$ over 54 hours from interleaved $T_{1}$ and AC Stark pulse sequences for Q$_{11}$ in Table 1 in the main text.
  (b) $\Gamma_{1}$ calculated from excited state population at fixed delay time $\tau$ using $\Gamma_1(f, t) = -\frac{1}{\tau}\ln(P_e(f, t) / P_{\text{init}}(t))$ where $P_{\text{init}}(t)$ comes from the interleaved full $T_1$ measurement. Yellow bands represent increased $\Gamma_1$ due to resonant strongly coupled TLSs. Excursions in (b) around hour 14 and hour 20 coincide with the spectral diffusion of TLSs into the qubit frequency (white dashed line).
  (c) Measured $\Gamma_1(t)$ (orange) and fitted $\hat{\Gamma}_1(f = 0, t)$, which is the sum of three terms: TLS contribution $\sum_i \Gamma_{1, \; \text{TLS}}^{(i)}(f = 0, t)$ (purple), time-dependent broadband fluctuations $\Gamma_{1, \; \text{Broadband}}(t)$ (dark grey), and time-independent background $\Gamma_{1, \; \text{Background}}(f = 0)$ (light grey). $\Gamma_1$ and $\hat{\Gamma}_1$ show good agreement and the time-variation of $\hat{\Gamma}_1$ is dominated by variation in the TLS contribution. Scatterplot (inset) shows good agreement between $\Gamma_1$ and $\hat{\Gamma}_1$, except for a single anomalous data point around hour 22. 
}
   \label{acstarkcolorplot}
\end{figure}

We perform TLS spectroscopy of the strongly coupled TLSs that are near the qubit frequency $\omega_q$. When on resonance with the qubit, strongly-coupled TLSs will decrease the qubit's lifetime $T_1$. Therefore, they can be identified in the neighborhood of $\omega_q$ with a modified $T_1$ pulse sequence, where we play a detuned AC Stark pulse for the duration of the delay time $\tau$. To increase the temporal resolution of the measurement, we utilize measurement-based active reset and measure the excited state population after a fixed delay time $\tau$ as in Ref.~\cite{yang_real-time_2026}. In Extended Data Fig.~\ref{acstarkcolorplot}, $\tau = 400 ~\mu$s, we measure 600 unique frequency points, and there are~10.73 sweeps per hour.

TLS spectroscopy with the AC Stark shift is interleaved with conventional $T_1$ to give a full, time-resolved description of the qubit's performance. We find that excursions in $T_1$ are caused by TLSs spectrally diffusing into resonance with the qubit. We can also fit the data to 
\begin{equation}
    \hat{\Gamma}_{1}(f, t) = \sum_i \Gamma_{1, \; \text{TLS}}^{(i)}(f, t) + \Gamma_{1, \; \text{Broadband}}(t) + \Gamma_{1, \; \text{Background}}(f)
\end{equation}
\begin{equation}
    \Gamma_{1, \; \text{TLS} }^{(i)}(f, t) = \frac{2g_i^2 \Gamma_{d, i}}{\Gamma_{d, i}^2 + 4\pi^2(f-f_{d, i})^2}
\end{equation}
which allows us to discriminate between relaxation due to individually resolvable strongly coupled TLSs and broadband fluctuations \cite{weeden_statistics_2026, yang_real-time_2026}. We show that the time-variation of $\Gamma_1$ is dominated by TLSs by calculating $\text{Corr}(\Gamma_1, \sum_i \Gamma_{1, \; \text{TLS}}^{(i)}(f=0, t)) = 0.797$ and $\text{Corr}(\Gamma_1, \Gamma_{1, \; \text{Broadband}}(t)) = 0.0432$.
Therefore, strongly coupled TLSs which are resolved in TLS spectroscopy and cause excursion events reside near the Josephson junction; optimizing the materials characteristics of the junction are critical for improving the temporal stability of qubits~\cite{newJJ}. 


\FloatBarrier
\section{Junction Evaporation Conditions}

\begin{figure}[!htbp]
   \centering
  \includegraphics[width=0.7\textwidth]{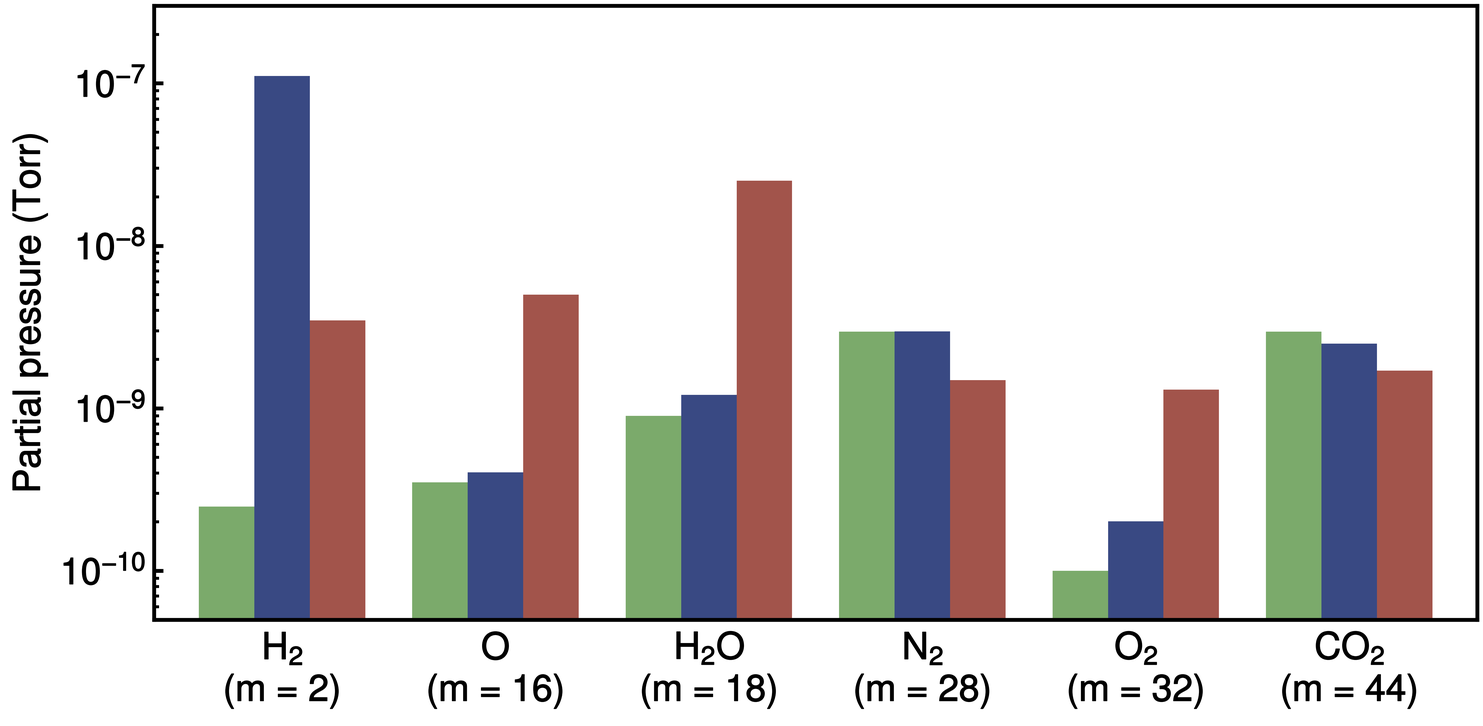}
  \caption{\textbf{Residual Gas Analysis of Background Pressure in a UHV Chamber}: Partial pressures of H$_{2}$ (mass=2), O (mass=16), H$_{2}$O (mass=18), O$_2$ (mass=32), and CO$_2$ (mass=44) are compared for a representative stable condition (green), after baking out the chamber for 48 hours (blue), and after introducing oxygen to the oxidation chamber after the baking out step (red). ``Stable conditions" refers to the case where the chamber is pumped down for about two days with a gettering step. 
  }
   \label{RGA}
\end{figure}

We monitor the background partial pressure of different elements and compounds (e.g., H$_{2}$, O, H$_{2}$O, O$_2$, and CO$_2$) in the oxidation chamber of the UHV system (Plassys). Under stable conditions, the partial pressure for H$_{2}$ is $(2-5) \times 10^{-9}$~Torr; however, the partial pressure for H$_{2}$ increases up to $1 \times 10^{-7}$~Torr after baking the chamber due to outgassing of the UHV chamber sidewall (Extended Data Fig.~\ref{RGA}). We introduce oxygen gas to the oxidation chamber during the oxidation step which reduces the partial pressure of H$_{2}$ and increases the partial pressure of H$_{2}$O by more than an order of magnitude (Extended Data Fig.~\ref{RGA}).

\begin{figure}[!htbp]
   \centering
  \includegraphics[width=0.90\textwidth]{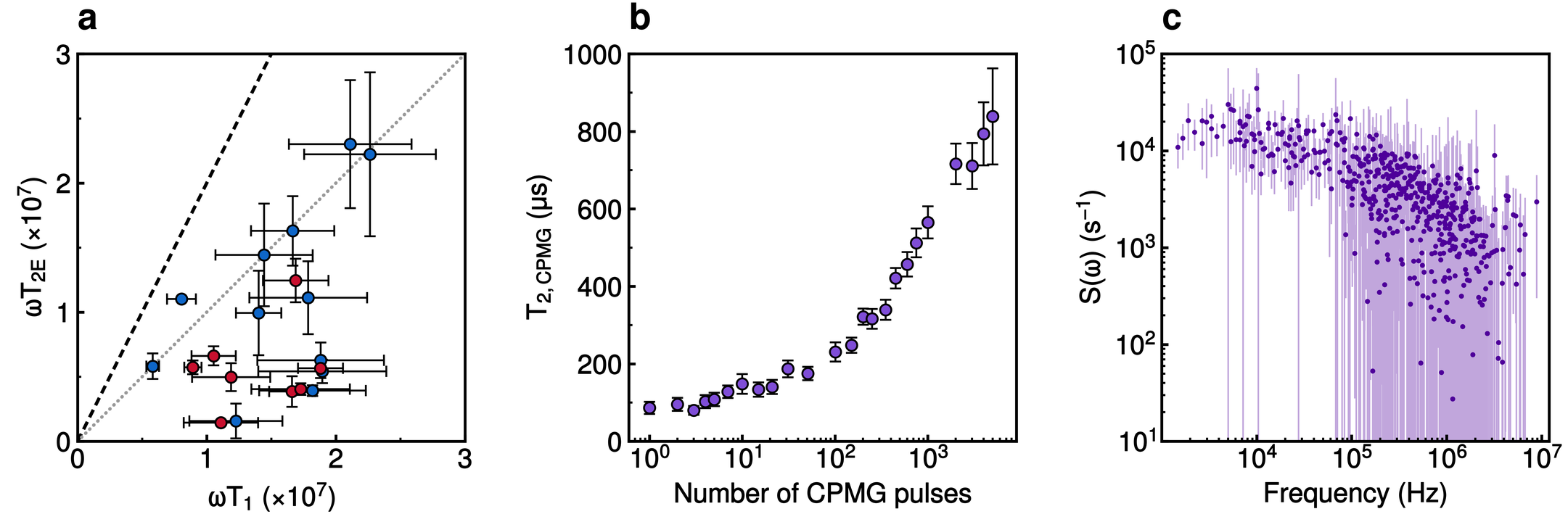}
  \caption{\textbf{Higher Background Pressure Leads to Lower Coherence Times}: (a) Scatter plot of T$_{2E}$ against T$_1$ multiplied by the qubit resonance frequency for qubits with junctions deposited with low (blue) and high (red) background pressure of H$_2$ and H$_{2}$O. The average Ramsey and Hahn echo coherence times for qubits fabricated in conditions similar to the stable condition are 0.4~ms and 0.9~ms, respectively. For qubits whose junctions are deposited at higher background pressure, the average Ramsey and Hahn echo coherence times decreases to  0.2 ms and 0.3 ms, respectively. (b) Coherence time (T$_{\textrm{2, CPMG}}$) plotted as a function of number of CPMG $\pi$-pulses $N$ for Q$_{4}$ in Table~\ref{table:T1s_T2s_Q:lowT2} with T$_{2E}$ of 0.07 ms. T$_{\textrm{2, CPMG}}$ increases as we increase $N$ for $N>10$. Error bars represent the s.d. of the fit. (c) Qubit noise spectral density extracted from CPMG data. The spectral noise density shows a $1/f^{\alpha}$ behavior with $\alpha = 0.5 \pm 0.1$. Error bars are propagated from binomial errors of measured populations in $T_{\textrm{2, CPMG}}$ decay curves.}
   \label{PSD-lowT2}
\end{figure}

The qubits reported in the main text are fabricated under conditions similar to the stable condition (Extended Data Fig.~\ref{RGA}, green bars). Qubits reported in Table~\ref{table:T1s_T2s_Q:lowT2} are fabricated under conditions with higher partial pressures of H$_{2}$ and H$_{2}$O (Extended Data Fig.~\ref{RGA}, blue and red bars). While the average quality factors for these qubits are comparable to those fabricated under stable conditions, $Q = (1.4 \pm 0.4) \times 10^{7}$, the measured coherence times are significantly lower, with average Ramsey and Hahn echo coherence times of 0.2~ms and 0.3~ms, respectively. We plot the qubit frequency ($\omega$) times coherence times (T$_{2E}$) against qubit quality factors for all measured qubits (Extended Data Fig.~\ref{PSD-lowT2}a). All measured qubits with higher background pressure are below the limit $T_{2E} = T_{1}$, while qubits fabricated under stable conditions mostly reach this limit. We measure the CPMG coherence time (T$_{\text{2, CPMG}}$) for qubit 4 in Table~\ref{table:T1s_T2s_Q:lowT2} with T$_{2E}$ of 0.07~ms. T$_{\text{2, CPMG}}$ increases with the number of $\pi$-pulses ($N>10$) and reaches $T_{\text{2, CPMG}} \sim 2T_{1}$ after $4\times 10^{3}$ pulses (Extended Data Fig.~\ref{PSD-lowT2}b). We find that the qubit noise spectral density extracted from the CPMG data shows $1/f^{\alpha}$ behavior with $\alpha = 0.5 \pm 0.1$, consistent with noise typically seen in superconducting qubits arising from a bath of coupled TLSs (Extended Data Fig.~\ref{PSD-lowT2}c).

\begin{figure}[!htbp]
   \centering
  \includegraphics[width=0.90\textwidth]{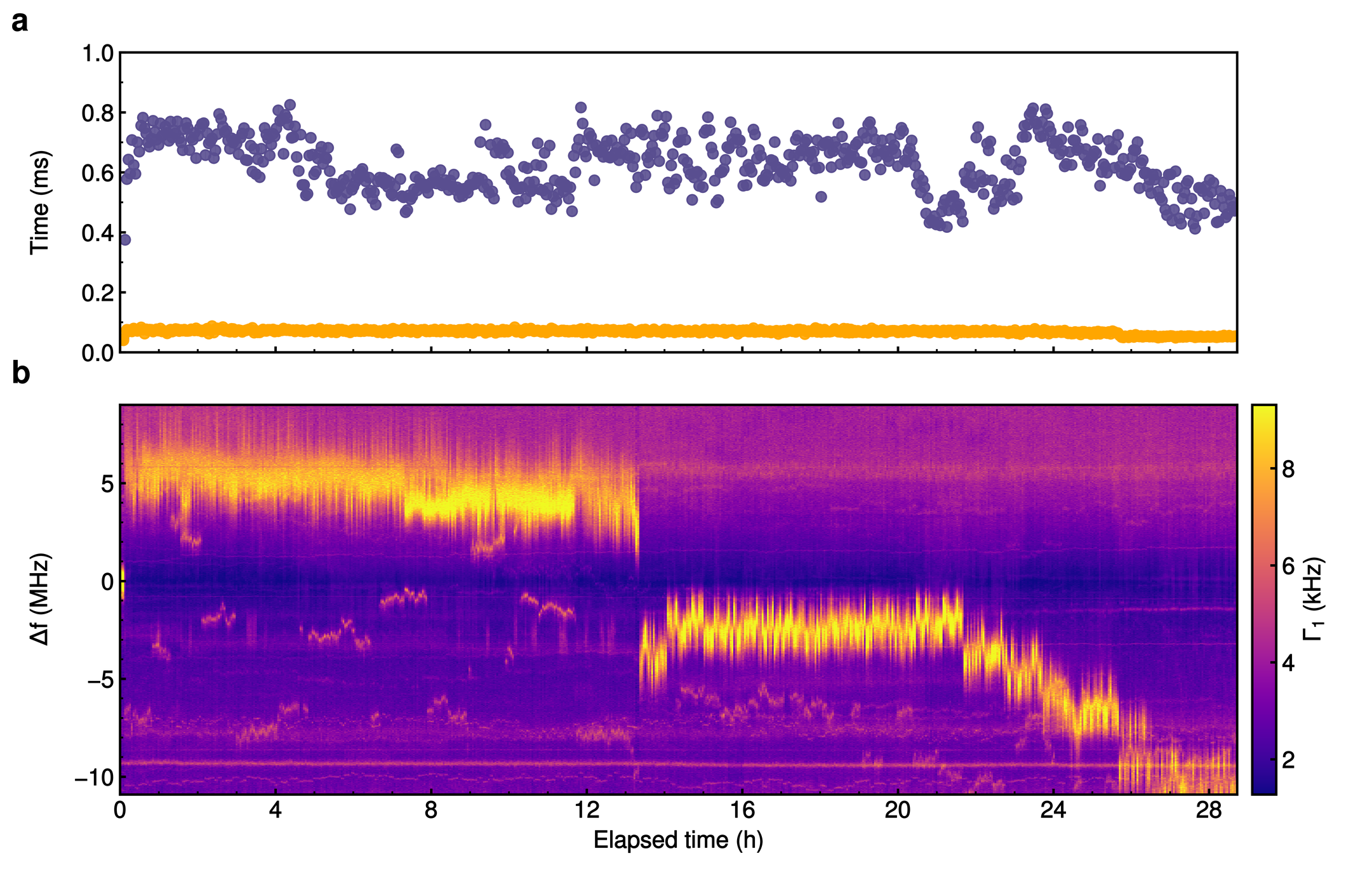}
  \caption{\textbf{TLS Spectroscopy for Low Hahn Echo Coherence Time Qubit}: (a) The interleaved T$_{1}$ (purple),  T$_{2E}$ (orange), and (b) TLS spectroscopy with AC Stark shift for Q$_4$ in Table~\ref{table:T1s_T2s_Q:lowT2}. The average T$_{1}$ and T$_{2E}$ over two days of measurements are 0.63~ms and 0.07~ms, respectively. A broad Lorentzian feature in the TLS spectroscopy of the measured qubit with a clear spectral diffusion behavior. 
  }
   \label{AC-lowT2}
\end{figure}

We additionally interleave T$_{1}$, T$_{2E}$, and TLS spectroscopy with AC Stark shift for qubit 4 in Table~\ref{table:T1s_T2s_Q:lowT2} with T$_{2E}$ of 0.07~ms. The average T$_{1}$ and T$_{2E}$ over two days of measurements are 0.63~ms and 0.07~ms, respectively (Extended Data Fig.~\ref{AC-lowT2}a). We observe a broad Lorentzian feature in the TLS spectroscopy of the measured qubit with clear spectral diffusion (Extended Data Fig.~\ref{AC-lowT2}b).

\FloatBarrier \begin{table}[!htbp]
\centering
\caption{\label{table:T1s_T2s_Q:lowT2} \textbf{Qubit Parameters, Lifetimes, and Coherence Times for Eight Qubits Across Two Chips Deposited at Higher Background Pressure.} The reported uncertainties for average values are s.d. of measured values over time and the uncertainties in maximum values are s.d. of the fit.}
\footnotesize\setlength{\tabcolsep}{4pt}
\begin{tabular}{c|c|c|c|c|c|c|c|c|c|c}
        Qubit   & Frequency &   $E_{C}/h$   &   $T_{1}^\text{avg}$  &   $T_{1}^\text{max}$  &   $Q^\text{avg}$  &   $Q^\text{max}$  &   $T_{2\textrm{R}}^\text{avg}$    &   $T_{2\textrm{R}}^\text{max}$    &   $T_{2\textrm{E}}^\text{avg}$    &   $T_{2\textrm{E}}^\text{max}$    \\
            &   (GHz)   &   (MHz)   &   (ms)   &   (ms)   &   ($\times 10^{7}$)   &   ($\times 10^{7}$)   &   (ms)   &   (ms)   &   (ms)   &   (ms)   \\
       \hline
        \\

        1   &   1.73    &   90  &   1.73 $\pm$ 0.16 &   2.18 $\pm$ 0.04 &   1.9 $\pm$ 0.2 &    2.4 $\pm$ 0.1&   0.09 $\pm$ 0.01&    0.11 $\pm$ 0.04 &   0.36 $\pm$ 0.02&   0.52 $\pm$ 0.02     \\
        2   &   2.12    &   90  &   0.67 $\pm$ 0.05 &   0.80 $\pm$ 0.02 &   0.89 $\pm$ 0.07 &   1.07 $\pm$ 0.03 &   0.39 $\pm$ 0.03 &   0.46 $\pm$ 0.01 &   0.43 $\pm$ 0.04 &   0.52 $\pm$ 0.02 \\
        3   &   2.36    &   90  &   1.12 $\pm$ 0.12 &   1.55 $\pm$ 0.04 &   1.7 $\pm$ 0.2 &   2.3 $\pm$ 0.1 &   0.10 $\pm$ 0.03 &   0.15 $\pm$ 0.01 &   0.26 $\pm$ 0.08 &   0.60 $\pm$ 0.04 \\

        4   &   3.27    &   175  &   0.54 $\pm$ 0.14 &   0.91 $\pm$ 0.02 &   1.1 $\pm$ 0.3 &   1.9 $\pm$ 0.1 &   0.07 $\pm$ 0.01 &   0.09 $\pm$ 0.01 &   0.07 $\pm$ 0.01 &   0.15 $\pm$ 0.01 \\
        5   &   3.36    &   175  &   0.80 $\pm$ 0.12 &   1.05 $\pm$ 0.03 &   1.7 $\pm$ 0.3 &   2.2 $\pm$ 0.06 &   0.30 $\pm$ 0.07 &  0.43 $\pm$ 0.01&   0.59 $\pm$ 0.08 &   0.76 $\pm$ 0.04 \\
        6   &   3.44    &   175  &   0.55 $\pm$ 0.14 &   0.86 $\pm$ 0.02 &   1.2 $\pm$ 0.3 &   1.9 $\pm$ 0.1 &   0.11 $\pm$ 0.03 &   0.16 $\pm$ 0.01 &   0.23 $\pm$ 0.05 &   0.34 $\pm$ 0.01 \\
        7   &   3.57    &   175  &   0.77 $\pm$ 0.17 &   1.15 $\pm$ 0.02 &   1.7 $\pm$ 0.4 &   2.6 $\pm$ 0.1 &    0.10 $\pm$ 0.02 &     0.12 $\pm$ 0.04 &   0.18 $\pm$ 0.02 &   0.24 $\pm$ 0.01 \\
        8   &   3.90    &   175  &   0.43 $\pm$ 0.07 &   0.66 $\pm$ 0.01 &   1.0 $\pm$ 0.2 &   1.6 $\pm$ 0.1 &   0.22 $\pm$ 0.03 &   0.28 $\pm$ 0.01 &   0.27 $\pm$ 0.03 &   0.38 $\pm$ 0.02 \\

   \end{tabular}
\end{table} \FloatBarrier


\FloatBarrier
\section{Investigation of Ion Milling in Resonators and Transmons}

\begin{figure}[!htbp]
   \centering
  \includegraphics[width=1\textwidth]{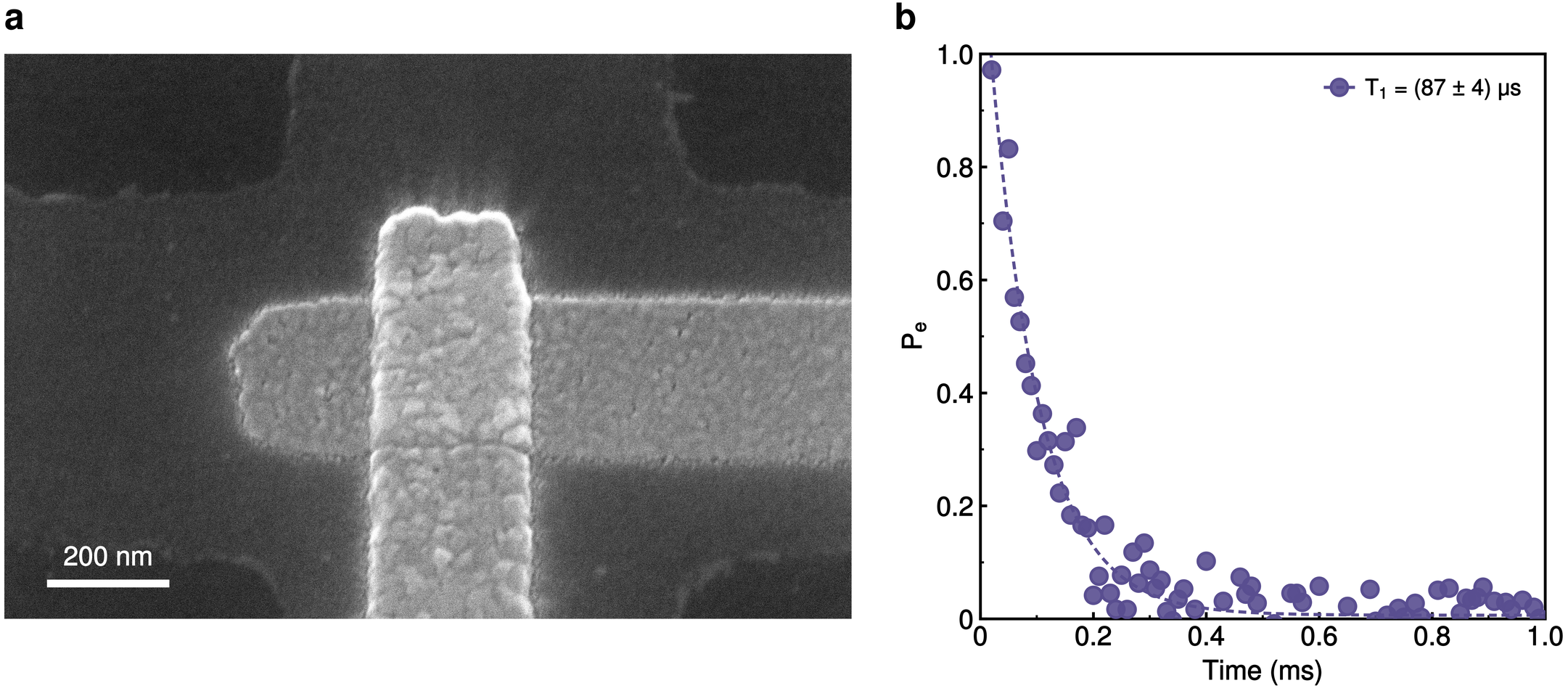}
  \caption{\textbf{No Ion Milling Step Prior to Al Deposition}: (a) SEM images of a Josephson junction with no ion milling step. The residual resist layer is observed below the Al electrodes. (b) The measured lifetime for the reduced tantalum oxide devices is an order of magnitude lower compared to equivalent devices that use an ion milling step.  The measured T$_{1}$ is ($87 \pm 4$)~$\mu$s, corresponding to a quality factor of $(1.6 \pm 0.1) \times 10^{6}$. 
  }
   \label{NoIonMill}
\end{figure}

We fabricate a transmon device without performing the ion milling step prior to junction deposition. An SEM image of the junction electrodes shows the Al electrodes sit upon the residual layer of ebeam resist (Extended Data Fig.~\ref{NoIonMill}a). Skipping the ion milling step reduces the measured lifetime of the qubit by an order of magnitude, indicating the importance of removing the residual resist near the junction (Extended Data Fig.~\ref{NoIonMill}b). 

We additionally investigate the effect of complete removal of the tantalum surface oxide layer. After completely removing the surface oxide by ion milling, we  encapsulate the resonator sidewalls with SiO$_{2}$. The measured Q$_{\text{int}}$ for these resonators are approximately between $4 \times 10^{4}$ to $9 \times 10^{4}$, two to three orders of magnitude lower than what is expected for Ta-on-Si devices. We attribute this additional loss to surface damage on the Ta resonators produced by the complete removal of the oxide during the ion milling step.

\section{Reduced Aluminum Surface Oxide on Junction Electrodes}
A careful loss budget for Ta-on-Si transmons~\cite{Hedrick2026, Bland2025} indicates the relative contribution to qubit relaxation of the capacitor pads, junction leads, and junction barrier are $(73.6 \pm 1.1)\%$, $(19.8 \pm  0.8)\%$, and $(6.6 \pm  0.4)\%$ respectively. In this work, the surface oxide on the Al-electrodes on the junctions have a thinner oxide layer ($1.7-2$~nm thickness since the exposure time to atmosphere is only 4 to 6 hours) which is about $\sim1$~nm thinner than the devices in Ref.~\cite{Bland2025} which have a saturated oxide layer (exposure to ambient for more than 24 hours). We perform the same loss budget analysis for reduced surface Ta$_{2}$O$_{5}$ transmons with thinner surface oxide on the Al-electrodes. With these changes, the relative contributions of the capacitor pads, junction leads, and junction barrier are: $(49.2 \pm 3.3)\%$, $(37.4 \pm  2.5)\%$, and $(13.4 \pm  4.6)\%$. By having reduced the tantalum oxide thickness, the surface oxide on junction leads are now a significant source of relaxation. We can further reduce their impact by modifying the qubit's geometry, by introducing a tapered finger~\cite{martinis2021optimal}, which extends from each capacitor pad towards the junction. Importantly, this finger is defined along with the capacitor pads, so it is made out of tantalum rather than aluminum. Each finger covers an area of 278~$\mu$m$^{2}$. This change reduces the area of aluminum oxide by 10$\times$. 

\begin{figure}[!htbp]
   \centering
  \includegraphics[width=0.85\textwidth]{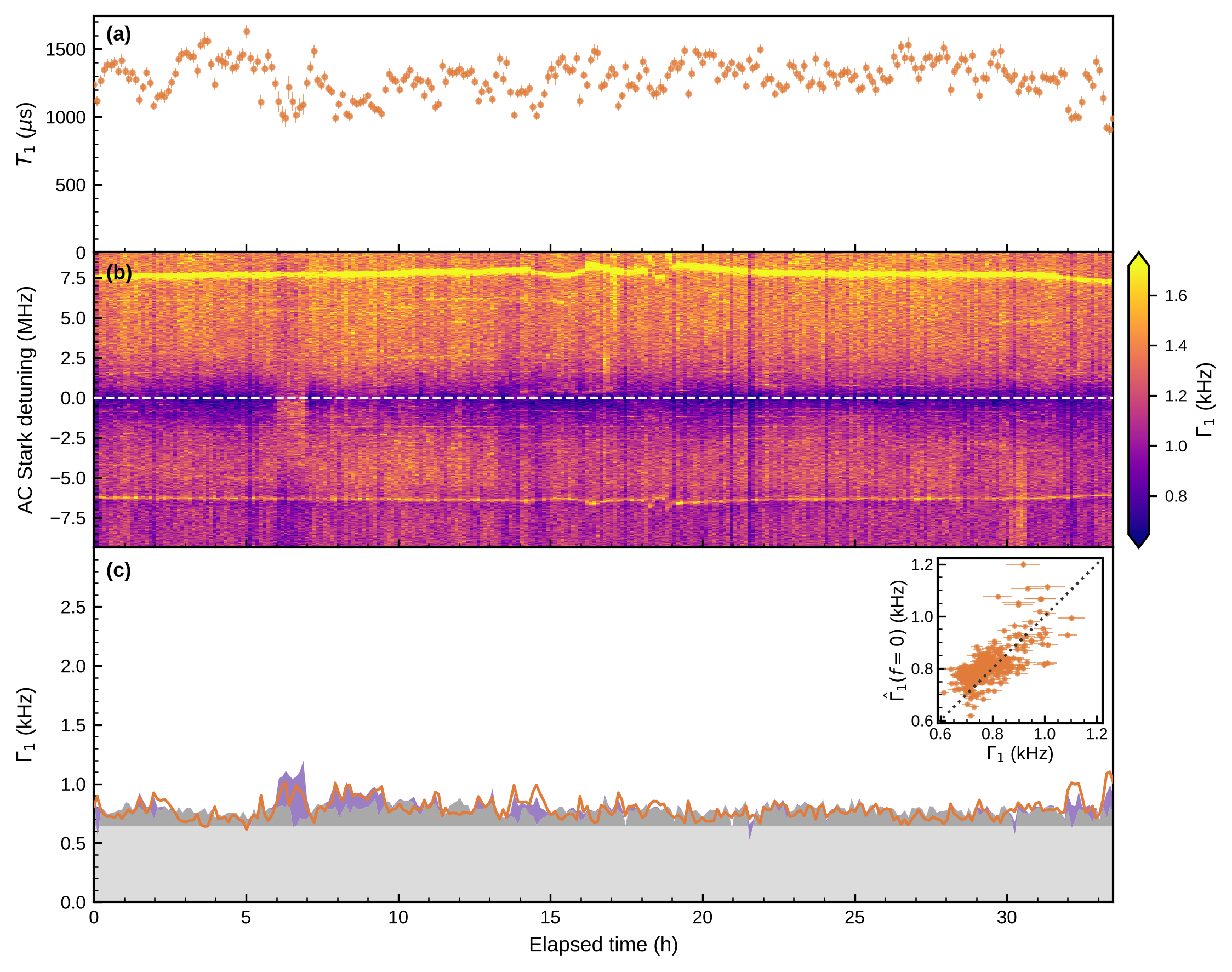}
  \caption{\textbf{TLS Spectroscopy of Qubits with Reduced Aluminum Oxide}: (a) Measurement of $T_{1}$ over 33 hours from interleaved $T_{1}$ and AC Stark pulse sequences. The average lifetime, Ramsey and Hahn echo coherence times for this qubit are $1.26 \pm 0.18$~ms, $0.46 \pm 0.17$~ms, and $1.15 \pm 0.31$~ms, respectively, measured over 48 hours. The qubit's performance is more stable, with $T_1$ never dropping below 900~$\mu$s over 33 hours of measurements.
  (b) $\Gamma_{1}$ calculated from excited state population at a fixed delay time $\tau$ using $\Gamma_1(f, t) = -\frac{1}{\tau}\ln(P_e(f, t) / P_{\text{init}}(t))$ where $P_{\text{init}}(t)$ comes from the interleaved full $T_1$ measurement. Yellow bands represent increased $\Gamma_1$ due to resonant strongly coupled TLSs, and they are less spectrally dense. As such, there is only one excursion around hour 7 where a TLS spectrally diffuses into the qubit frequency (white dashed line).
  (c) Measured $\Gamma_1(t)$ (orange) and fitted $\hat{\Gamma}_1(f = 0, t)$, which is the sum of the TLS contribution (purple), time-dependent broadband fluctuations (dark grey), and time-independent background (light grey), as in Extended Data Fig.~\ref{acstarkcolorplot}. Inset shows agreement between $\Gamma_1$ and $\hat{\Gamma}_1$. 
}
   \label{fig:reducedoxideacstark}
\end{figure}

We fabricate qubits with reduced aluminum surface oxide on the junction electrodes, and find that they are much more temporally stable. The measured qubit has $E_C/h = 90$~MHz and the same 70~$\mu$m gap between the capacitor pads as the other qubits in this work. Over 33 hours, $T_1$ is usually between 1~ms and 1.5~ms and never falls below 0.9~ms (Extended Data Fig.~\ref{fig:reducedoxideacstark}a). The time-variance of $T_1$ in superconducting qubits is due to strongly coupled TLSs spectrally diffusing into resonance with the qubit~\cite{carroll2022dynamics, weeden_statistics_2026, yang_real-time_2026}, and the spectral features of strongly coupled TLSs are sparser (Extended Data Fig.~\ref{fig:reducedoxideacstark}b). Because the spectral density of strongly coupled TLSs is lower, they are less likely to collide with the qubit frequency; over 33 hours this only happens once, around hour 7. We note, however, that this increased stability is enabled by short exposure to atmosphere to minimize the aluminum oxide thickness; it is not clear that such device properties can be translated to scale without passivating the surface to avoid oxide regrowth.

\FloatBarrier
\section{Frequency noise analysis}
\label{sec:noise}

We characterize the frequency noise of two qubits with different $0$--$1$ charge dispersions: qubit 5 with $\epsilon_{01} = 52~\mathrm{kHz}$ and qubit 2 with $\epsilon_{01}=6.8~\mathrm{kHz}$. Here, $\epsilon_{01}$ is the largest splitting between the two charge parity branches observed in Ramsey measurements. For each qubit, we analyze frequency noise in the frequency and time domains. In the frequency domain, we reconstruct the frequency noise power spectral density $S(\omega)$ using repeated Ramsey, Carr--Purcell--Meiboom--Gill (CPMG), and spin locking measurements, and fit the three resulting spectra jointly to one noise model~(Section Frequency-domain analysis). In the time domain, we extract the qubit frequency trajectory $\delta f(t)$ from repeated Ramsey measurements, segment it into discrete frequency levels using a step-detection algorithm, and reconstruct the Ramsey envelopes from these segments~(Section Time-domain analysis). Figure 3 of the main text shows the frequency noise analysis for qubit 5; Extended Data Fig.~\ref{fig:si-qubit2} shows it for qubit 2.

\subsection{Frequency-domain analysis}
\label{sec:noise-freq}

We use three pulse sequences that together span a wide frequency range: repeated Ramsey at low frequencies ($\lesssim 1~\mathrm{kHz}$), CPMG at intermediate frequencies ($\sim 1~\mathrm{kHz}$--$1~\mathrm{MHz}$), and spin locking at high frequencies ($\gtrsim 1~\mathrm{MHz}$). For each qubit, we perform all three sequences within two days, following established protocols~\cite{yan2012spectroscopy, sank2012flux, Bylander2011Noise, yan2013rotating, abdurakhimov2020driven}. $S(\omega)$ describes dephasing when the effect of noise on the qubit is fully determined by the two-point noise correlation function, a condition satisfied by Gaussian noise or by an ensemble of weakly coupled fluctuators~\cite{paladino20141}. Each sequence yields a physically meaningful $S(\omega)$ only if the underlying noise satisfies this condition; however, the low-frequency noise observed in $\delta f(t)$ violates it. $\delta f(t)$ contains resolvable frequency jumps that make its distribution non-Gaussian (Fig.~3b--d of the main text; Extended Data Fig.~\ref{fig:si-qubit2}), indicating a small number of strongly coupled fluctuators, each shifting the qubit frequency by an amount much larger than its switching rate. We therefore remove the jumps before estimating $S(\omega)$ from repeated Ramsey measurements, and analyze the jumps separately in the time domain (Section Time-domain analysis).

\subsubsection{Spin locking}
\label{sec:noise-spinlocking}

We use the SL-3 sequence of Ref.~\cite{yan2013rotating}, in which a spin-locking pulse along $X$ is applied between two $\pi/2$ pulses along $Y$. We interleave two versions of this sequence, with both outer pulses along $+Y$ or both along $-Y$, and fit the relaxation time in the rotating frame, $T_{1\rho} = 1/\Gamma_{1\rho}$, to the mean of the populations measured in the two versions~\cite{abdurakhimov2020driven}. The $\pi/2$ pulses have a Gaussian envelope and a length of $20~\mathrm{ns}$ for qubit 5. At each locking-pulse amplitude, we perform three back-to-back measurements: a time-Rabi oscillation, a $T_1$ decay, and a $T_{1\rho}$ decay, to extract the Rabi frequency $\Omega_R$, the relaxation rate $\Gamma_1$, and $\Gamma_{1\rho}$, respectively. We calculate $S(\Omega_R) = 4\Gamma_{1\rho}-2\Gamma_1$, using the single-sided convention for $S(\omega)$. We keep points with $\Omega_R \geq 3\delta$, where $\delta$ is the residual detuning, so that the locked axis remains transverse. The error on $S$ includes the fit errors together with the spread of $\Gamma_1$ across all measurements, which accounts for $T_1$ fluctuating between the $T_1$ measurement and the $T_{1\rho}$ decay.

\subsubsection{CPMG}
\label{sec:noise-cpmg}

We use the CPMG sequence, in which $N$ equally spaced $\pi$ pulses along $Y$ are applied between two $\pi/2$ pulses along $X$ over a total free-evolution time $\tau$, and follow the analysis of Ref.~\cite{Bylander2011Noise}. Each CPMG trace sweeps $\tau$ at fixed $N$. For qubit 5, the $\pi$ pulses have a Gaussian envelope and a length of $40~\mathrm{ns}$, and each CPMG trace is preceded by a $T_1$ decay measurement to extract $\Gamma_1$. We fit the population decay of each CPMG trace to obtain the coherence $C(\tau)$, and remove the effects of relaxation by calculating $\chi(\tau) = -\ln C(\tau) - \tau\Gamma_1/2$. We then calculate $S(\omega) = 4\chi/\tau$ at $\omega = \pi N/\tau$ using the single-sided convention and assuming that $S(\omega)$ varies slowly across the passband of the CPMG filter function, and apply a finite-pulse correction~\cite{Bylander2011Noise}. The error on $S$, $\sigma_S$, includes projection noise, the fit errors, and the spread of $\Gamma_1$ across all measurements. We keep points with a pulse spacing $\tau/N$ of at least ten $\pi$-pulse lengths, points with $S/\sigma_S > 3$, and points where the fitted coherence is above $e^{-2.5} \approx 8\%$. We evaluate $S/\sigma_S$ on the fitted decay rather than on each measured point, ensuring that the cut does not bias $S$.

\subsubsection{Repeated Ramsey}
\label{sec:noise-rrq}

We use the repeated Ramsey sequence~\cite{yan2012spectroscopy}, in which each shot consists of a $\pi/2$ pulse along $X$, free evolution for time $\tau_0$, and a final $\pi/2$ pulse, followed by readout and measurement-based active reset. We cycle the axis of the final $\pi/2$ pulse through $+X$, $-X$, $+Y$, and $-Y$ from shot to shot~\cite{sank2012flux}, so that each measurement frame contains 4 shots. Phase cycling makes the estimate of $S(\omega)$ independent of the working point $\theta_0 = 2\pi\Delta\tau_0$, which is set by the qubit drive detuning $\Delta$ and changes with every frequency jump. 

Each shot returns a bit $z^{\pm q} \in \{0, 1\}$, with $q=X, Y$, and mean $\langle z^{\pm X}\rangle = (1 \pm V\cos\theta)/2$ or $\langle z^{\pm Y}\rangle = (1 \pm V\sin\theta)/2$, where $V$ is the readout visibility and $\theta = \theta_0 + \delta\theta$. The zero-mean phase fluctuation $\delta\theta = 2 \pi \delta f \tau_0$ is set by the fluctuation $\delta f$ of the qubit frequency during free evolution. We correlate the $+q$ shots with the $-q$ shots of all frames; because these shots are distinct, their projection noise is independent and drops out of the covariance. The sum of the $X$ and $Y$ covariances at time lag $t$ depends on the phase through $-(V^2/4)\langle\cos[\delta\theta(t' + t) - \delta\theta(t')]\rangle$, which is independent of $\theta_0$. When $\langle[\delta\theta(t'+t)-\delta\theta(t')]^2\rangle \ll 1$, that is, when the phase changes little over $t$, the time-dependent part of the summed covariance is $-(V^2/4)\,R_\theta(t)$, where $R_\theta$ is the autocorrelation of $\delta\theta$.

We estimate $S(\omega)$ as

\begin{equation}
\label{eq:rrq_estimator}
  \hat S(\omega) = -\frac{4}{\hat V^2\,\tau_0^2\,\mathrm{sinc}^2(\omega\tau_0/2)}\;\mathrm{Re}\Big\langle e^{-i\omega\Delta t_s}\big[\hat C_X(\omega) + \hat C_Y(\omega)\big]\Big\rangle,
\end{equation}

\noindent where $\hat C_q$ is the single-sided cross-periodogram between the $+q$ and $-q$ shots, $\langle \cdot \rangle$ averages over equal segments of a measurement run, which we call traces, $\tau_0^2\,\mathrm{sinc}^2(\omega\tau_0/2)$ is the free-evolution filter function, and $e^{-i\omega\Delta t_s}$ undoes the delay $\Delta t_s$ between the $+q$ and $-q$ shots within a frame. The real part carries the signal and the imaginary part, which contains only estimator noise, averages to zero. We estimate the visibility from products of adjacent frames,

\begin{equation}
\label{eq:vis_estimator}
    \hat V^2 = \frac{1}{N-1}\sum_n \big(I_n I_{n+1} + Q_n Q_{n+1}\big), \qquad I_n = z_n^{+X} - z_n^{-X}, \quad Q_n = z_n^{+Y} - z_n^{-Y},
\end{equation}

\noindent where $n$ labels frames and $N$ is the number of frames in a trace. The expectation of $\hat{V}^2$ is $V^2\langle\cos(\delta\theta_n - \delta\theta_{n+1})\rangle$, which approaches $V^2$ when $|\delta\theta_n - \delta\theta_{n+1}| \ll 1$.

The low-frequency spectrum of qubit 5 in Fig.~3a of the main text is reconstructed from one $3.6~\mathrm{h}$ measurement run with $\tau_0=40~\mathrm{\mu s}$. With active reset, frames repeat at a median rate of about $2.4~\mathrm{kHz}$. The mean frame rate, $2.2~\mathrm{kHz}$, is lower because it includes pauses in acquisition. We split the run into $M = 10$ traces of equal length. The analysis rests on three assumptions: (i) the phase changes little over the time scales probed, $\langle[\delta\theta(t'+t)-\delta\theta(t')]^2\rangle \ll 1$ for $t \approx 1/(2\pi f)$; (ii) the qubit frequency does not jump within a frame, so that its four shots share the same $\theta_0$; and (iii) noise above the Nyquist frequency $f_N = 1/(2\Delta t_f) \approx 1.1~\mathrm{kHz}$, where $\Delta t_f$ is the mean frame period, is either negligible or uncorrelated between shots. Photon shot noise, with correlation time $1/\kappa \approx 0.77~\mu\mathrm{s}$, is uncorrelated between shots, and like projection noise, it drops out of the covariance~\cite{yan2012spectroscopy}. Repeated Ramsey is therefore insensitive to the Lorentzian and white terms of $S(\omega)$, which we characterize instead with CPMG and spin locking.

Because the frequency jumps in $\delta f(t)$ (Section Time-domain analysis) violate assumption (i) and are non-Gaussian (Section Frequency-domain analysis), we remove them before applying Eq.~\eqref{eq:rrq_estimator}. For each frame, we combine the $+X$ and $+Y$ shots into the phasor $z^+ = (2z^{+X} - 1) + i(2z^{+Y} - 1)$, and the $-X$ and $-Y$ shots into $z^-$, and multiply both by $e^{-i\varphi_n}$, where $\varphi_n$ is the phase of the level detected in frame $n$. Frames next to a jump, where the level is uncertain, are excluded and replaced by the mean of up to $10$ neighboring frames on either side. The resulting jump-removed trajectory $r(t)$ satisfies assumption (i) over the whole reported spectrum: its mean-square phase change stays below $0.5~\mathrm{rad}^2$ for intervals up to $112~\mathrm{s}$, that is for $f > 0.0014~\mathrm{Hz}$. For $\delta f(t)$, the same holds only for $f > 0.34~\mathrm{Hz}$. The jump-removed trajectory is also nearly Gaussian. First, its changes over $1/\Gamma = 1.36~\mathrm{s}$, the mean time between parity switches, follow a Gaussian distribution for $|\Delta r| \lesssim 0.7~\mathrm{kHz}$ (Extended Data Fig.~\ref{fig:si-jumps}b). Shoulders above about $1.5~\mathrm{kHz}$ contain $2\%$ of the changes and come from jumps smaller than the step detection threshold. Lowering the detection threshold leaves this central part unchanged and reduces the weight of the shoulders by about 30 times. Second, slow changes in $r(t)$ dephase the qubit nearly as Gaussian noise would. We take the changes $\Delta f$ of the frequency over an interval $1/\Gamma = 1.36~\mathrm{s}$, the mean time between parity switches, and compute the Ramsey decay they cause at $\tau = T_{2R}^{\mathrm{avg}} \approx 380~\mu\mathrm{s}$, $-\ln\langle\cos(2\pi\tau\Delta f)\rangle$. A Gaussian distribution of $\Delta f$ with the same variance overestimates this decay by a factor of $2.2$ for $r(t)$, against $58$ for $\delta f(t)$. Across $\tau = 100~\mu\mathrm{s}$--$1~\mathrm{ms}$ and intervals of $0.5$--$5~\mathrm{s}$, the factor ranges from $1.1$ to $5$ for $r(t)$ and from $6$ to $200$ for $\delta f(t)$ (Extended Data Fig.~\ref{fig:si-jumps}c).

We compute $\hat S(\omega)$ from the jump-removed shots with Eq.~\eqref{eq:rrq_estimator} for each trace and average it over logarithmically spaced frequency bands. The error on each band is the standard deviation of its value across the $M$ traces divided by $\sqrt{M}$, and includes the estimator noise. In principle, the lowest and highest accessible frequencies are set by the total acquisition time and the repetition rate, respectively. In practice, the usable range is narrower. At low frequency, the jump removal sets the limit: each rotation carries the error of its estimated jump size, and these errors accumulate in $r(t)$ as a random walk, which adds a spurious term to $S$ that falls as $1/f^2$. We keep bands where $S$ exceeds three times this term, down to $0.06~\mathrm{Hz}$. At high frequency, estimator noise sets the limit: we keep frequencies up to where $S$ falls below twice its error, at $596~\mathrm{Hz}$, which is below $0.75 f_N \approx 830~\mathrm{Hz}$, above which residual aliasing biases the estimate. After averaging over logarithmically spaced frequency bands, the highest band lies at $559~\mathrm{Hz}$.

\subsubsection{Joint fit}
\label{sec:noise-joint}

We perform a weighted least-squares fit of the spectra from all three measurements jointly to Eq.~(1) of the main text. We weight each point by $1/\sigma^2$, where $\sigma$ is each point's error as described in Section Spin locking and Section Repeated Ramsey. CPMG points from the same trace share a $T_1$ measurement and a fitted decay, which makes their errors correlated, so we minimize $\chi^2 = r^TC^{-1}r$, where $r$ is the vector of residuals and $C$ is their covariance matrix. The fit has $\chi^2_{\mathrm{red}} = 1.99$, and we scale the parameter errors by $\sqrt{\chi^2_{\mathrm{red}}}$ to account for scatter beyond the stated errors.

Repeated Ramsey is insensitive to photon shot noise and to the white noise floor (Section Repeated Ramsey), yet above approximately $90~\mathrm{Hz}$ its spectrum lies close to $S_\mathrm{L} + S_\infty$. We therefore use the joint fit to obtain a single model across the full frequency range, and verify that it does not bias the fit parameters by comparing it with two separate fits (Table~\ref{tab:si-fits}): (1) a fit of the repeated Ramsey spectrum to $A(\omega/\omega_0)^{-\alpha} + W_\mathrm{RR}$, where $W_\mathrm{RR}$ is a free white noise floor, and (2) a separate fit of the CPMG and spin locking spectra to the Lorentzian and white noise terms. The separate fits return the joint-fit parameters within errors. We find that the repeated Ramsey spectrum requires the white noise floor: it is not described by the power law alone ($\chi^2_\mathrm{red} = 4.2$, against 1 with $W_\mathrm{RR}$), and $W_\mathrm{RR} = (2720 \pm 250)~\mathrm{s^{-1}}$ lies $1.3\sigma$ above $S_\mathrm{L} + S_\infty = (2370 \pm 100)~\mathrm{s^{-1}}$. $W_\mathrm{RR}$ cannot arise from photon shot noise or from the noise that sets $S_\infty$, since repeated Ramsey is insensitive to both. Nor can it arise from frequency noise of the qubit, since such noise would also raise the CPMG spectrum where the repeated Ramsey and CPMG spectra overlap. Instead, $W_\mathrm{RR}$ may arise from residual correlations between consecutive shots, which add a frequency-independent term to the spectrum.  Such correlations would not be removed by the measurement sequence or the jump removal, and could arise from memory in the readout or reset, or from frequency excursions too brief to be detected as jumps.

Above about $1~\mathrm{MHz}$ the spin-locking spectrum is flat, and we describe it with the white term $S_\infty$. Narrow features rise above this baseline at a few frequencies, most of them between $1.9$ and $3.4~\mathrm{MHz}$. We do not resolve them further and include them in the fit. They raise $S_\infty$ by about $20\%$: excluding points more than $3\sigma$ above the baseline gives $S_\infty = (383 \pm 24)~\mathrm{s^{-1}}$, against $(473 \pm 31)~\mathrm{s^{-1}}$ in the joint fit.

\subsection{Time-domain analysis}
\label{sec:noise-time}

We reconstruct the qubit frequency trajectory $\delta f(t)$ from the repeated Ramsey measurements described in Section Repeated Ramsey (Section Frequency trajectory), detect discrete jumps and levels observed in $\delta f(t)$ (Section Jump detection and level segmentation) and assign them to charge-parity branches (Section Parity switching rate). We then use the measured trajectory to predict the decay envelope of a conventional Ramsey decay measurement, treating the qubit frequency as quasistatic during free evolution. The envelope is modeled using the distribution of qubit frequencies sampled over the acquisition time of one Ramsey decay trace, combined with the decay due to energy relaxation and photon shot noise (Section Ramsey envelope model). Finally, we compare the strength of four noise processes observed in $\delta f(t)$ between two qubits with different sensitivity to offset-charge noise (Section Noise strength).

\subsubsection{Frequency trajectory}
\label{sec:noise-time-trajectory}

To reconstruct $\delta f(t)$, we group $N_b$ consecutive frames of the repeated Ramsey sequence (Section Repeated Ramsey) into a bin and compute the phase of each bin as $\varphi = \arg\left[(\bar p^{+X} - \bar p^{-X}) + i(\bar p^{+Y} - \bar p^{-Y})\right]$, where $\bar p^{\pm q}$ is the fraction of $\pm q$ shots in the bin with readout outcome 1. Since $\bar p^{+X} - \bar p^{-X}$ and $\bar p^{+Y} - \bar p^{-Y}$ estimate $V\cos\theta$ and $V\sin\theta$ respectively, $\varphi$ is independent of the readout visibility $V$. The frequency of each bin, defined modulo $1/\tau_0$, is $\varphi/(2\pi\tau_0)$. Projection noise of the shots results in each bin carrying an estimator noise $\sigma_e = 1/\big(2\pi\tau_0\sqrt{2N_b\hat V^{2}}\big)$, where $\hat{V}$ is the visibility estimated from Eq.~\eqref{eq:vis_estimator}. In each measurement run, we choose the smallest $N_b$ for which $\sigma_e \le 1~\mathrm{kHz}$. We also use $\sigma_e$ in the Ramsey envelope model to remove the contribution of estimator noise from the measured frequency fluctuations (Section Ramsey envelope model).

\subsubsection{Jump detection and level segmentation}
\label{sec:noise-time-step}

The frequency trajectory $\delta f(t)$ consists of stretches in which the qubit frequency dwells at a nearly constant value, separated by abrupt jumps. To locate the jumps, we must distinguish them from two other sources of variation: the bin-to-bin scatter caused by estimator noise and slow drift of the frequency over time. We do this in two stages and use the same settings for all measurement runs. The first stage is deliberately permissive and marks every position where a jump may have occurred. The second stage keeps only those positions where the evidence for a jump is statistically significant.

In the first stage, we move along the trajectory one bin at a time. At each position between two adjacent bins, we average the previous 7 bins and the next 7 bins, and compare the two averages. We average the phasors of the bins, $Z = (\bar p^{+X} - \bar p^{-X}) + i(\bar p^{+Y} - \bar p^{-Y})$. For jumps much smaller than $1/\tau_0$, comparing phasors is equivalent to comparing frequencies. Without a jump, the difference between the two averages fluctuates with a standard deviation $\sqrt{2/7}\,\sigma_{\rm bin}$, where $\sigma_{\rm bin}$ is the standard deviation of a single bin. We mark a position as a candidate jump when the difference exceeds $3\sqrt{2/7}\,\sigma_{\rm bin}$. As a single jump raises the difference at every position within 7 bins of it, to avoid marking the same jump several times, we keep only the position where the difference is largest within $\pm 7$ bins.

The first stage compares only 7 bins on either side, so it also marks some positions that are not jumps, for example where noise happens to produce a large difference over a short stretch. In the second stage, we therefore test each candidate using all the bins between it and its neighboring candidates. We call the stretch of bins between two consecutive candidates an interval. If a candidate is a real jump, the mean phases $\varphi_a$ and $\varphi_b$ of the intervals on either side, which contain $n_a$ and $n_b$ bins, differ by more than their combined uncertainty. This combined uncertainty has two terms. The first is bin-to-bin noise, which averages down as the intervals become longer. On its own, it would make any slow drift of the frequency within a long interval appear significant. We therefore compute a second term to capture the drift of an interval's mean frequency beyond bin-to-bin noise. We keep a candidate if the difference between $\varphi_a$ and $\varphi_b$ exceeds $\sqrt{\ln N}$ times their combined uncertainty, where $N$ is the number of bins in the measurement run. We rank the candidates by their significance, the ratio of the phase difference to its combined uncertainty, and remove the least significant candidate first, repeating until every remaining candidate passes. In the run shown in Fig.~3 of the main text, 7099 of 9903 candidates pass.

The jumps that pass divide $\delta f(t)$ into intervals over which the qubit frequency stays approximately constant. We call each of these intervals a level. We assign each level the frequency of the mean phasor of its bins, leaving out the bin next to each jump, because that bin may contain shots from both levels. The levels are the horizontal lines in Fig.~3b of the main text.

\subsubsection{Parity switching rate}
\label{sec:noise-time-switching}

Next, we identify the charge parity of the detected frequency levels. Charge parity refers to whether an even or odd number of electrons has tunneled across the Josephson junction, and it flips each time a quasiparticle tunnels. Even and odd charge parity give two qubit frequencies, $f_\pm = \bar{f} \pm (\epsilon_{01}/2)\cos(2\pi n_g)$, where $\bar{f}$ is the common-mode frequency and $n_g$ the offset charge. The two frequencies are separated by the parity splitting $\epsilon_{01}|\cos(2\pi n_g)|$~\cite{riste2013millisecond}. The levels of one parity form a branch, and each parity switch moves $\delta f(t)$ to the other branch. All other jumps preserve parity: common-mode jumps shift $\bar{f}$ and move both branches together, while differential jumps change $n_g$, moving the two branches in opposite directions and changing the splitting.

To assign levels to branches, we classify each jump as a parity switch or a jump within a branch. Using the jump size for this classification is unreliable because the splitting changes with every differential jump and common-mode jumps can be of similar size. The splitting is, however, stable over many seconds, whereas parity switches occur about once per second, so the qubit typically alternates between the same two levels several times before either level changes. We identify such stretches, which we call episodes, as at least three consecutive jumps back and forth between two levels, with each return jump landing on the previously visited level within its uncertainty, and classify every jump within an episode as a parity switch. Not all parity switching events occur inside episodes, so outside episodes, we use the most recent branch information to classify jumps. A jump is a parity switch if it lands on the last level of the other branch, or if its size matches the last splitting, provided that level or splitting was observed within the preceding 60~s. A jump smaller than the level uncertainty is a jump within the branch. Any other jump is undecided, and we treat it as within the branch and exclude the level that follows it from the envelope model (Section Ramsey envelope model). In the run shown in Fig.~3 of the main text, 466 of 7099 jumps are undecided.

\begin{figure}[!htbp]
\centering
\includegraphics[width=0.8\textwidth]{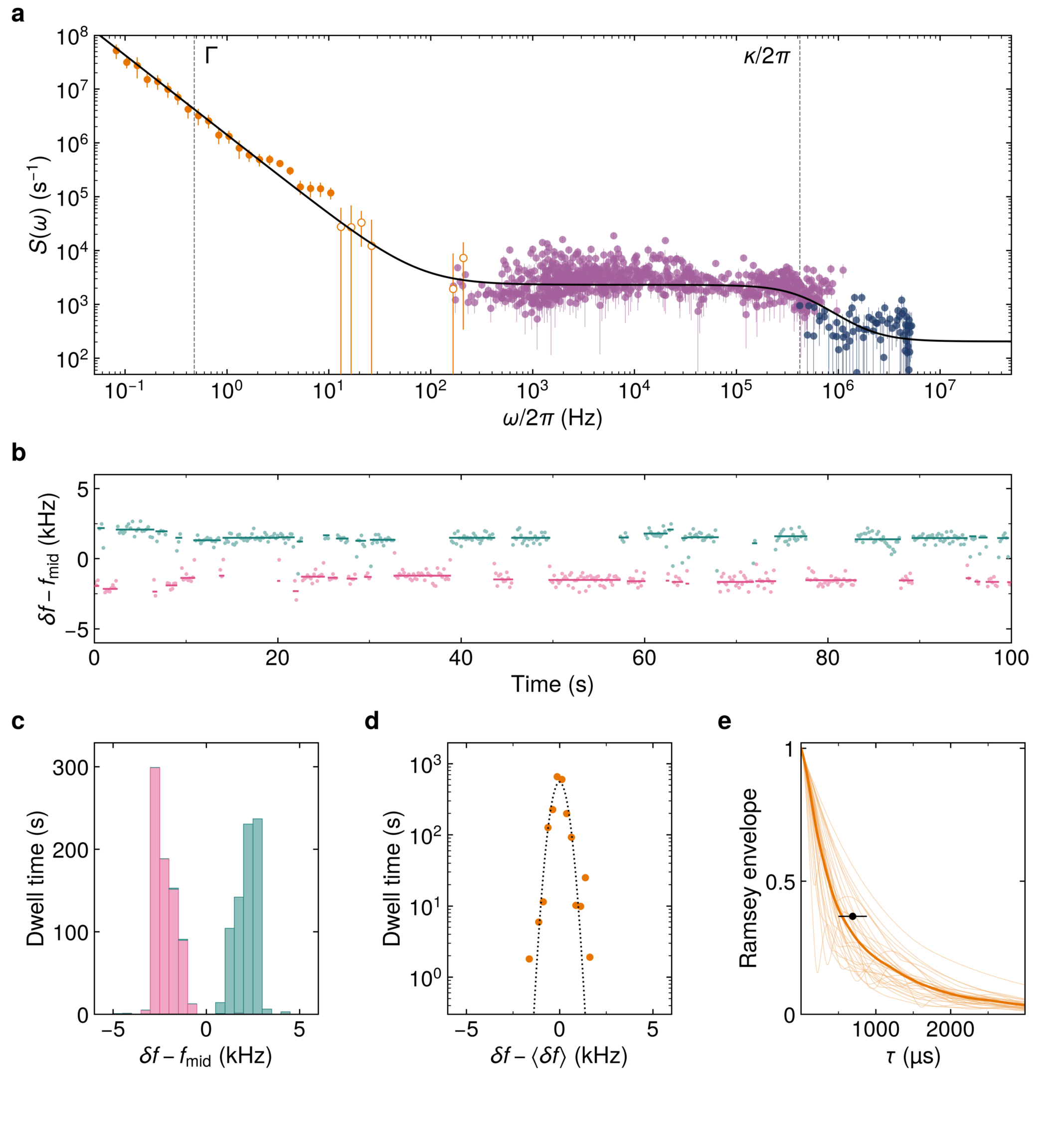}
\caption{\textbf{Frequency Noise Characterization of Qubit 2.} Companion to Fig.~3 of the main text, with the same analysis and colors. (a) Single-sided frequency noise power spectral density $S(\omega)$ extracted from repeated Ramsey (orange), CPMG (purple), and spin locking (blue) measurements across $0.08~\mathrm{Hz}$--$5~\mathrm{MHz}$, with the joint fit (black) to Eq.~(1) of the main text: $\alpha = 1.48 \pm 0.06$, $A = (1.41 \pm 0.14)\times10^{6}~\mathrm{s^{-1}}$, $S_L = (2100 \pm 100)~\mathrm{s^{-1}}$, $\gamma/2\pi = (500 \pm 50)~\mathrm{kHz}$, $S_\infty = (200 \pm 60)~\mathrm{s^{-1}}$, $\chi^2_\mathrm{red} = 2.9$. Open circles mark repeated Ramsey bands where $S$ is less than twice its error. Above about $10~\mathrm{Hz}$, the repeated Ramsey signal is weak, but these bands are consistent with the CPMG level. Dashed lines indicate the parity switching rate $\Gamma = 0.48~\mathrm{s^{-1}}$ (Section Parity switching rate) and the readout resonator linewidth $\kappa/2\pi = 420~\mathrm{kHz}$. (b)--(e) Time-domain analysis of the qubit frequency trajectory $\delta f(t)$ (Section Time-domain analysis). (b) A 100 s time slice of $\delta f(t)$ relative to $f_\mathrm{mid}$, the midpoint of the two charge parity branches (teal and pink). Each point represents a $173~\mathrm{ms}$ average, and the lines represent the detected levels. (c) Distribution of level frequencies over $38~\mathrm{min}$ of continuous measurement, weighted by dwell time and colored by branch as in (b). Less than $0.4\%$ of the dwell time of each branch falls on the opposite side of $f_\mathrm{mid}$. (d) Offset of each level from $\langle\delta f\rangle$, the mean of the closely spaced levels in the same branch, weighted by dwell time over the same run. The distribution has a Gaussian core with heavy tails, with a kurtosis of 5.7, against 3 for a Gaussian with the same root-mean-square width (black dotted line). (e) Ramsey envelopes predicted from the measured trajectory for 30 windows across seven measurement runs (light orange), and their mean (orange). The predicted $T_{2R} = (637 \pm 209)~\mathrm{\mu s}$ agrees with the measured $T_{2R}^{\mathrm{avg}} = (690 \pm 190)~\mathrm{\mu s}$ (black marker with error bars).}
\label{fig:si-qubit2}
\end{figure}

\begin{figure}[!htbp]
\centering
\includegraphics[width=0.8\textwidth]{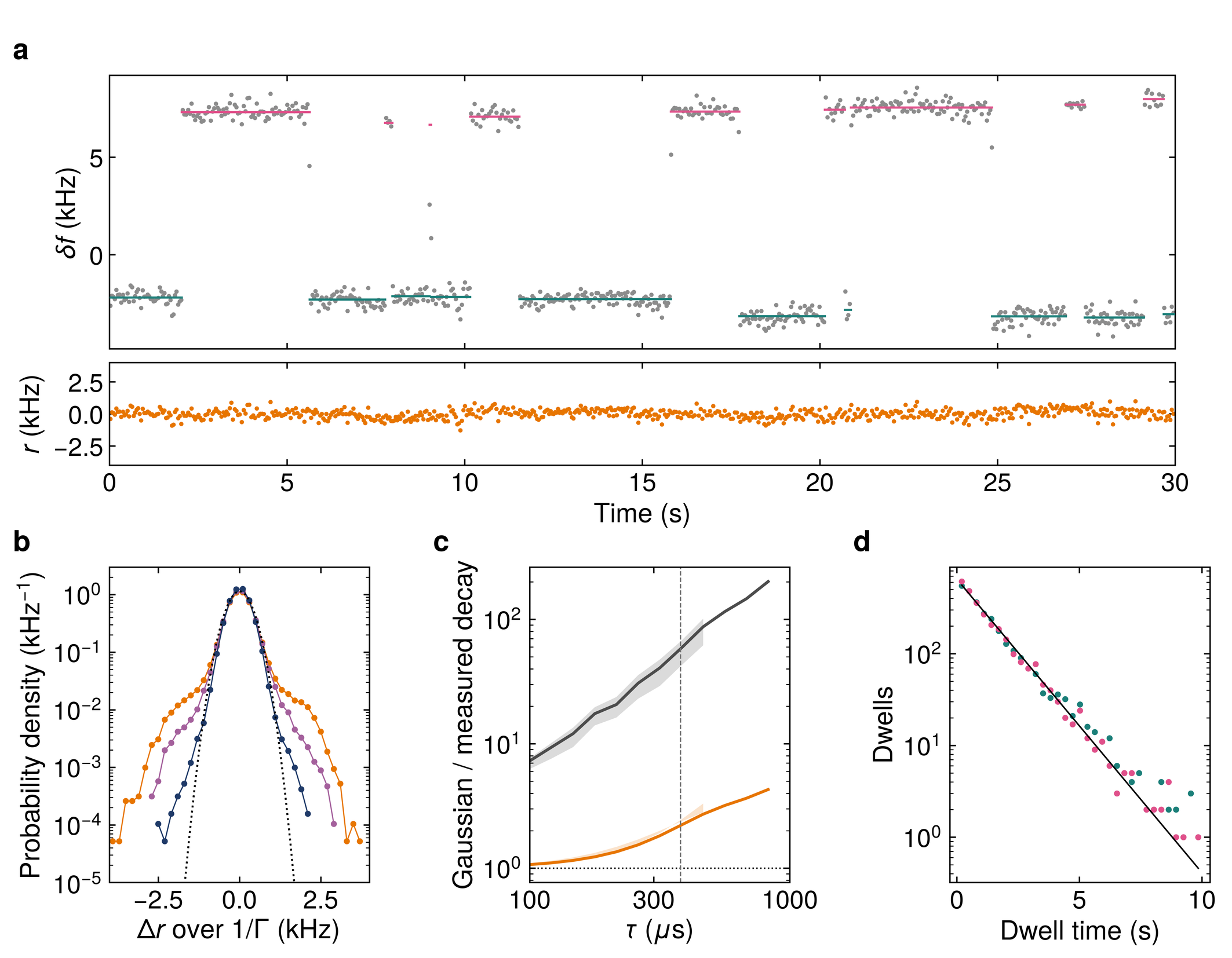}
\caption{\textbf{Jump Removal and Parity Switching, Qubit 5.} Data from the run in Fig.~3 of the main text. \textbf{a}, $30$-s excerpt of $\delta f(t)$ (grey, averages of $10$ bins) with the detected levels colored by parity branch (top), and the jump-removed trajectory $r(t)$ over the same interval (orange, bottom). \textbf{b}, Distribution of the changes $\Delta r$ of $r(t)$ over $1/\Gamma = 1.36~\mathrm{s}$, for first-stage step-detection thresholds of $3$ (orange, the setting used in this work), $2.5$ (purple) and $2$ (blue) standard deviations. Black dotted line: Gaussian with the width of the central part of the distribution, $|\Delta r| \lesssim 0.7~\mathrm{kHz}$ (root-mean-square width $0.35~\mathrm{kHz}$). This central part is the same for all three thresholds, while the shoulders above about $1.5~\mathrm{kHz}$ shrink as the threshold is lowered, showing that they come from small jumps missed by the step detection. We keep the highest threshold because lower thresholds add many spurious jumps. \textbf{c}, Ramsey decay predicted from a Gaussian distribution of frequency changes with the same variance as the measured changes, after removing estimator noise, divided by the decay computed from the measured changes, against free-evolution time $\tau$, for $\delta f(t)$ (grey) and $r(t)$ (orange). Lines: changes over $1/\Gamma = 1.36~\mathrm{s}$; shading: changes over $0.5$--$5~\mathrm{s}$. The ratio is $1$ for Gaussian noise (dotted); dashed line, $T_{2R}^\mathrm{avg}$. \textbf{d}, Dwell times in each parity branch (teal, pink) between $0.05$ and $10~\mathrm{s}$, with the exponential distribution at $\Gamma = 0.74~\mathrm{s^{-1}}$ (black).}
\label{fig:si-jumps}
\end{figure}

We estimate the parity switching rate $\Gamma$ from the dwell times $d$, the times the qubit spends in one branch between consecutive parity switches. We exclude dwell times that contain an undecided jump. We also exclude dwell times shorter than $t_\mathrm{min} = 0.05$~s, which are undercounted because a level must span several bins to be detected, and dwell times longer than 10~s, which we attribute to parity switches missed when the splitting, taken modulo $1/\tau_0$, is too small to produce a detectable jump. The remaining dwell times are exponentially distributed (Extended Data Fig.~\ref{fig:si-qubit2}d), with maximum-likelihood rate $\Gamma = 1/\langle d - t_\mathrm{min} \rangle = 0.74 \pm 0.01~\mathrm{s^{-1}}$ for the run in Fig.~3 of the main text. The excluded short and long dwell times cover 0.02\% and 9\% of this run, and raising the upper cut to 20~s or removing it changes $\Gamma$ to $0.70$ or $0.65~\mathrm{s^{-1}}$, respectively.

\subsubsection{Ramsey envelope model}
\label{sec:noise-time-envelope}

Having detected jumps, segmented $\delta f(t)$ into discrete frequency levels, and assigned the levels to charge parity branches, we now use $\delta f(t)$ to predict the decay envelope of a conventional Ramsey decay measurement and compare the predicted $T_{2R}$ with the measured $T_{2R}^{\mathrm{avg}}$. A conventional Ramsey measurement averages many repetitions over an acquisition window lasting several minutes, during which the qubit visits many frequencies. To predict the Ramsey envelope, we distinguish two frequency regimes, separated by the highest frequency resolved in $\delta f(t)$, $f_b = 1/(2t_b)$, where $t_b$ is the bin duration. We treat the noise below $f_b$ as quasistatic, that is, constant during each free evolution $\tau$ of a Ramsey sequence. This treatment is justified because neither the jumps between levels nor the variation within levels observed in $\delta f(t)$ changes appreciably during each free evolution. Jumps occur at about $0.8~\mathrm{s}^{-1}$, mostly consisting of parity switches, and fall inside a given free evolution period with a probability of about $3 \times 10^{-4}$ at $\tau \approx T_{2R}$. The variation within levels is concentrated at low frequencies, with three quarters of its power between about 0.05 and 1 Hz (Fig.~3a of the main text), so treating it as constant during a free evolution introduces a relative error of about $2 \times 10^{-4}$ in the dephasing it causes. Noise above $f_b$ is not resolved in $\delta f(t)$; instead we capture it with the measured CPMG spectrum, which is flat at the photon-shot-noise plateau $S_L$ (Section CPMG). We include $S_L$, together with energy relaxation, as white-noise terms in the envelope model below.

We compute the envelope of the Ramsey signal as 

\begin{equation}
\label{eqn:ramsey-envelope}
\ln E(\tau) = -\frac{\tau}{2T_1^{\rm avg}} - \frac{S_L\tau}{4} + \ln C(\tau).
\end{equation}

The first and second terms describe the decay of the envelope due to energy relaxation and photon shot noise, respectively. The part of this white noise below $f_b$ is already contained in $\delta f(t)$, so in the calculation we apply the second term only above $f_b$, which avoids counting it twice. The last term, $C(\tau)$, describes the quasistatic noise contained in $\delta f(t)$, and is the average of $e^{2\pi i f\tau}$ over the frequencies $f$ visited during the acquisition window, weighted by the dwell time at each frequency. We evaluate $C(\tau)$ as

\begin{equation}
\label{eqn:ramsey-coherence-model}
C(\tau) = \frac{\sum_l W_l\, c_l(\tau)}{\sum_l W_l}, \qquad c_l(\tau) = \Big|\sum_{i\in l} \frac{w_i}{W_l}\, e^{2\pi i x_i \tau}\, g_i(\tau)\Big|.
\end{equation}

We construct $C(\tau)$ to match how we fit a measured Ramsey decay trace. In the measured trace, well-separated frequencies produce beats, which we fit with one cosine each, while closely spaced frequencies spread in phase as $\tau$ grows and produce the common decay envelope that defines $T_{2R}$. We therefore group the levels of each branch visited in the acquisition window into lines $l$, so that the spread between lines corresponds to beats and the spread within a line to decay. After sorting the levels by frequency, we start a new line wherever the gap between consecutive levels exceeds $1/(2T_{2R}^{\mathrm{avg}})$. We allow at most $8$ lines per window, merging the closest lines within a branch if needed. Taking the magnitude for each line removes the beats, so $C(\tau)$ describes the common envelope. In $C(\tau)$, $w_i$ is the dwell time of level $i$ within the window, $W_l$ the summed dwell time of the levels in line $l$, $x_i$ the frequency of level $i$ relative to the time-weighted mean frequency of its line, and $g_i(\tau)$ describes the variation within level $i$:

\begin{equation}
\label{eqn:ramsey-line-variation}
g_i(\tau) = \frac{n_{c,i}}{n_i}\, e^{-2\pi^2 s_i^2\tau^2} + \frac{1}{n_i}\sum_{k} e^{2\pi i d_k\tau}.
\end{equation}

$g_i(\tau)$ divides the $n_i$ bins of level $i$ into two groups, each weighted by its share of the bins. We first identify excursions, bins that deviate by more than $4\sigma_e$ from the mean of all bins in the level. Excursions make up $0.1\%$ of the bins in the measurement run shown in Fig.~3 of the main text. We treat each excursion bin, like the levels, as quasistatic, so it contributes its own phasor $e^{2\pi i d_k\tau}$ (second term in Eq.~\eqref{eqn:ramsey-line-variation}) where $d_k$ is its frequency offset from the level frequency. The level frequency is the mean of the remaining $n_{c,i}$ bins, and we describe their scatter about it as Gaussian drift with variance $s_i^2$, which gives the Gaussian factor $e^{-2\pi^2 s_i^2 \tau^2}$ (first term in Eq.~\eqref{eqn:ramsey-line-variation}).

The measured frequencies include estimator noise, which adds to every spread that enters $C(\tau)$. It adds variance $\sigma_e^2$ to each bin, and so $\sigma_e^2/n_{c,i}$ to each level frequency. We remove it from each quantity separately. The drift variance $s_i^2$ is the variance of the non-excursion bins about the level frequency minus $\sigma_e^2$. Each excursion offset is reduced in quadrature, $|d_k| \to \sqrt{d_k^2 - \sigma_e^2}$. The offsets $x_i$ in each line are scaled by $\sqrt{1 - m_l/v_l}$, where $v_l$ is the time-weighted variance of the offsets and $m_l$ the time-weighted mean of $\sigma_e^2/n_{c,i}$. We exclude levels whose bins do not share a common phase, which indicates a missed jump, and levels that follow an undecided jump (Section Parity switching rate).

Because slow noise accumulates over the acquisition, the predicted envelope depends on its duration. Halving or doubling the window for qubit 5 changes the predicted $T_{2R}$ to $521$ or $248~\mu\mathrm{s}$. We therefore divide each run into windows equal to the median acquisition time of a measured Ramsey decay trace ($547~\mathrm{s}$ for qubit 5, $247~\mathrm{s}$ for qubit 2), evaluate $E(\tau)$ at the measured values of $\tau$, and fit it with $\exp[-(\tau/T_2)^\beta]$, $\beta \in [1, 2]$, consistent with the fitting procedure for the measured traces. Over 93 windows from seven runs for qubit 5 and 30 windows from seven runs for qubit 2, the predicted $T_{2R}$ is $379 \pm 151~\mu\mathrm{s}$ and $637 \pm 209~\mu\mathrm{s}$, against the measured $380 \pm 150~\mu\mathrm{s}$ and $690 \pm 190~\mu\mathrm{s}$, respectively.

\subsubsection{Noise strength}
\label{sec:noise-time-strength}

To compare qubits 5 and 2, we compute the decay that each of four processes would cause on its own in the envelope model of Section Ramsey envelope model: (1) white noise from energy relaxation and photon shot noise, (2) differential and (3) common-mode jumps (Section Parity switching rate), and (4) Gaussian drift within levels. We define the strength of process $k$ as $1/T_{2,k}$, where $T_{2,k}$ is the $1/e$ time of its envelope. We use the $1/e$ time because the envelopes of the two jump processes are not well described by stretched exponentials.

To separate the two kinds of jumps, we pair each level with an adjacent level in the opposite branch within $2~\mathrm{s}$, or else with the nearest such pair within $5~\mathrm{s}$. Each pair gives the common-mode frequency $\bar{f}(t)$ and the splitting $u(t)$. Within each line, we then split the offset of level $i$ as
\begin{equation}
  x_i = \left[\bar{f}(t_i) - \langle \bar{f}\rangle_l\right] + \frac{p_i}{2}\left[u(t_i) - \langle u\rangle_l\right] + r_i,
\end{equation}
where $p_i = \pm 1$ labels the branch, $\langle\cdot\rangle_l$ is the time-weighted mean over the line, and the remainder $r_i$ carries unpaired levels. To isolate a process, we keep only its term in the envelope and set the others to zero. Because slow noise accumulates with acquisition time, we use $247~\mathrm{s}$ windows and a common line resolution of $0.72~\mathrm{kHz}$ for both qubits, evaluate each envelope up to $\tau = 10~\mathrm{ms}$, and report the median strength over windows (Table~2 of the main text).

The Gaussian-drift envelope levels off above $1/e$ in most windows, because appreciable drift occurs in only part of each window, so we quote only an upper bound on its rate, $1/(10~\mathrm{ms}) = 100~\mathrm{s^{-1}}$. We characterize its size instead by the root-mean-square drift $\sigma$, from the short-$\tau$ decay $-\ln E = 2\pi^2\sigma^2\tau^2$: $\sigma = 0.29~\mathrm{kHz}$ for qubit 5 and $0.35~\mathrm{kHz}$ for qubit 2.\\

\FloatBarrier \begin{table}[!htbp]
\centering
\caption{\textbf{Joint and separate fits of the qubit 5 spectrum.} The joint fit combines the repeated Ramsey, CPMG and spin locking spectra. In the separate fits, the repeated Ramsey spectrum is fitted separately to $A(\omega/\omega_0)^{-\alpha} + W_\mathrm{RR}$, and the CPMG and spin locking spectra are fitted separately to the Lorentzian and white noise terms. Errors are scaled by $\sqrt{\chi^2_\mathrm{red}}$ for fits with $\chi^2_\mathrm{red} > 1$. Dashes mark parameters that are not included in the fit.}
\label{tab:si-fits}
\begin{tabular}{c|c|c|c}
\hline\hline
Parameter & Joint fit & Repeated Ramsey & CPMG and spin locking \\
\hline
$\alpha$ & $1.470 \pm 0.029$ & $1.470 \pm 0.022$ & -- \\
$A$ at $1~\mathrm{Hz}$ ($10^5~\mathrm{s^{-1}}$) & $7.11 \pm 0.27$ & $7.10 \pm 0.20$ & -- \\
$S_L$ ($\mathrm{s^{-1}}$) & $1900 \pm 93$ & -- & $1922 \pm 96$ \\
$\gamma/2\pi$ (kHz) & $213 \pm 18$ & -- & $211 \pm 18$ \\
$S_\infty$ ($\mathrm{s^{-1}}$) & $473 \pm 31$ & -- & $474 \pm 32$ \\
$W_\mathrm{RR}$ ($\mathrm{s^{-1}}$) & -- & $2720 \pm 250$ & -- \\
$\chi^2$ / points & $2193/1105$ & $39.7/41$ & $2152/1064$ \\
\hline\hline
\end{tabular}
\end{table} \FloatBarrier

\FloatBarrier
\section{Gate Calibration}

\begin{figure}[!htbp]
   \centering
  \includegraphics[width=0.85\textwidth]{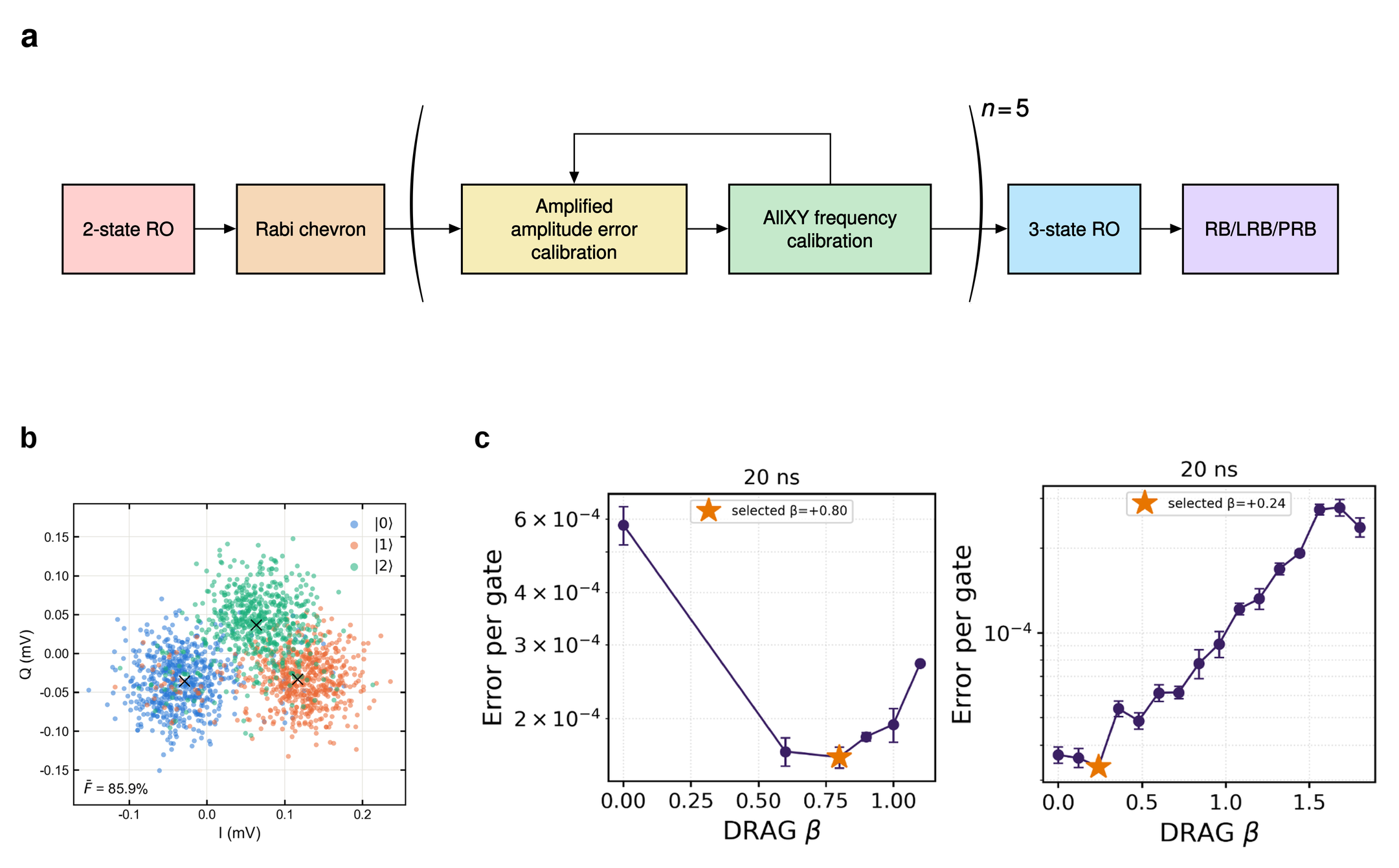}
  \caption{\textbf{Gate Calibration Details}: (a) Automated single qubit gate tune-up procedure.
  (b) Multi-state discrimination for single-shot readout. For all benchmarking experiments presented, three-state readout fidelity exceeding 0.75 was achieved.
  (c) A representative DRAG coefficient sweep at pulse length of 20~ns for the $E_C/h =90$~MHz (left) and $E_C/h=175$~MHz device (right), respectively. For the lower anharmonicity device, an optimum is found in total and leakage infidelity around the theoretically predicted $\beta=1$. For the higher anharmonicity device, increasing the DRAG coefficient corresponds with an increase in total infidelity, which benchmarking experiments reveal to be added coherent error.
}
   \label{1Qcal}
\end{figure}

In this section, we describe the full tune-up procedure for calibration of our single-qubit gate primitives. As demonstrated in Extended Data Fig.~\ref{1Qcal}a, the experiment begins with a two-state readout and Rabi chevron, from which an initial pulse frequency and amplitude are chosen. Then, we perform coupled optimization across pulse amplitude and frequency. The procedure iterates between an amplified amplitude-error experiment sampling from $N = \{11, 51, 81\}$ amplification steps, and an AllXY frequency calibration sampling from $\{5~\mathrm{MHz}, 1~\mathrm{MHz}\}$ frequency spans in order to converge on successively more precise pulse parameters. This protocol is inspired by that used in Ref.~\cite{Hyyppa2024}. Once the pulse parameters have converged to an optimum, a three-state readout is performed (Extended Data Fig.~\ref{1Qcal}b). We note that in some devices our readout fidelity varies noticeably in time, which we attribute to drifting offset-charge-generated measurement-induced state transitions (MIST). As a result, we require a threshold of three-state readout fidelity exceeding $65\%$ in order to proceed with the suite of randomized benchmarking experiments. First, standard randomized benchmarking is performed (100 circuits, 100 averages per circuit), followed by leakage randomized benchmarking (20 circuits, 25 averages per circuit), followed by purity randomized benchmarking (100 circuits, 100 averages per circuit). Each individual experiment is performed 3 - 6 times with the calibrated pulse in order to gather statistics. This entire protocol is stepped through for each DRAG parameter $\beta$ at each pulse length. The best $\beta$ for each pulse length is then compiled into the sweeps shown in Fig.~4 of the main text.

We observe qualitatively different $\beta$-dependence for the sweeps shown in Extended Data Fig.~\ref{1Qcal}c. For the $E_C/h = 90$~MHz qubit (left), we see a moderate reduction in leakage error and a corresponding reduction in total gate error for fast (20~ns) gates, with an optimal $\beta = 0.8$, close to the theoretically predicted optimum of $\beta = 1.0$. For the $E_C/h = 175$~MHz qubit at the same gate length (right), we see little to no improvement in leakage error with $\beta$, as well as a dramatic increase in total error rate as $\beta$ increases. The optimal $\beta$ for this dataset is approximately $\beta = 0.0$, so the leakage line that yields the fairest comparison to the data is the single-quadrature, DRAG-free case. We suspect both observations may be symptomatic of significant distortions in the control chain, which can create cross-quadrature artifacts that diminish the DRAG cancellation efficacy and increase total coherent error in a way that the autocalibration algorithm is currently unable to correct for. Predistortion of the complex pulse envelope is not performed in this work.

\section{Gate Benchmarking}

We use the gate set $\{I, \pm X_{\pi/2}, \pm Y_{\pi/2}\}$ as the single-qubit Clifford gate generators, similar to Ref.~\cite{Li2023Error}. The identity is performed by a wait operation with identical duration. The set of Clifford gates and their physical implementations are listed in the Table~\ref{tab:clifford_decomposition}: in total, there is one identity operation, six $\pi/2$ rotations, nine $\pi$ rotations, and eight $\pm 2\pi/3$ rotations, giving 24 total operations. The total number of physical gates involved in the Clifford construction is $52 + 1 = 53$. This yields an average gate number per Clifford of $2.2083$; this is the correct normalization factor for all (physical) gate error rates reported in this manuscript.

\FloatBarrier \begin{table}[!htbp]
\centering
\caption{Clifford Gate Decomposition, Adapted from \cite{Li2023Error}}
\label{tab:clifford_decomposition}
\begin{tabular}{ccl}
\toprule
Rotation angle & Axis direction $(x,y,z)$ & Decomposition \\
\midrule
--- & --- & $I$ \\

$\pi/2$    & $(1,0,0)$   & $X_{\pi/2}$ \\
$\pi/2$    & $(-1,0,0)$  & $X_{-\pi/2}$ \\
$\pi/2$    & $(0,1,0)$   & $Y_{\pi/2}$ \\
$\pi/2$    & $(0,-1,0)$  & $Y_{-\pi/2}$ \\
$\pi/2$    & $(0,0,1)$   & $X_{-\pi/2}, Y_{\pi/2}, X_{\pi/2}$ \\
$\pi/2$    & $(0,0,-1)$  & $X_{-\pi/2}, Y_{-\pi/2}, X_{\pi/2}$ \\

$2\pi/3$   & $(1,1,1)$   & $Y_{\pi/2}, X_{\pi/2}$ \\
$2\pi/3$   & $(-1,1,1)$  & $Y_{\pi/2}, X_{-\pi/2}$ \\
$2\pi/3$   & $(1,-1,1)$  & $Y_{-\pi/2}, X_{\pi/2}$ \\
$2\pi/3$   & $(-1,-1,1)$ & $Y_{-\pi/2}, X_{-\pi/2}$ \\
$-2\pi/3$  & $(1,1,1)$   & $X_{-\pi/2}, Y_{-\pi/2}$ \\
$-2\pi/3$  & $(-1,1,1)$  & $X_{\pi/2}, Y_{-\pi/2}$ \\
$-2\pi/3$  & $(1,-1,1)$  & $X_{-\pi/2}, Y_{\pi/2}$ \\
$-2\pi/3$  & $(-1,-1,1)$ & $X_{\pi/2}, Y_{\pi/2}$ \\

$\pi$      & $(1,0,1)$   & $X_{\pi/2}, X_{\pi/2}, Y_{-\pi/2}$ \\
$\pi$      & $(-1,0,1)$  & $X_{\pi/2}, X_{\pi/2}, Y_{\pi/2}$ \\
$\pi$      & $(0,1,1)$   & $Y_{\pi/2}, Y_{\pi/2}, X_{\pi/2}$ \\
$\pi$      & $(0,-1,1)$  & $Y_{\pi/2}, Y_{\pi/2}, X_{-\pi/2}$ \\

$\pi$      & $(1,1,0)$   & $X_{\pi/2}, Y_{\pi/2}, X_{\pi/2}$ \\
$\pi$      & $(1,-1,0)$  & $X_{-\pi/2}, Y_{\pi/2}, X_{-\pi/2}$ \\
$\pi$      & $(1,0,0)$   & $X_{\pi/2}, X_{\pi/2}$ \\
$\pi$      & $(0,1,0)$   & $Y_{\pi/2}, Y_{\pi/2}$ \\
$\pi$      & $(0,0,1)$   & $Y_{\pi/2}, Y_{\pi/2}, X_{\pi/2}, X_{\pi/2}$ \\

\end{tabular}
\end{table} \FloatBarrier

\section{Gate Simulations}

The theory curves introduced in the main text are produced by numerics intended to give a theoretical lower bound for leakage and incoherent (decoherence) errors in our system. Simulations are performed in the eigenbasis of the static transmon Hamiltonian, truncated to $n=5$ levels. The driven transmon Hamiltonian is given by
\begin{equation}
    H = 4E_{C}(\hat{n} - n_g)^2 - E_{J} \cos\hat{\phi}
        + \epsilon(t)\cos(\omega_d t)\,\hat{n},
\end{equation}
where $\epsilon(t)$ is the time-dependent pulse envelope modulated by the drive carrier frequency $\omega_d$. We use a raised-cosine (Hann) envelope given by
\begin{equation}
    \epsilon(t) = \frac{A}{2}\left(1 - \cos\!\left(\frac{2\pi t}{t_g}\right)\right).
\end{equation}
The propagator $U$ of the resulting Hamiltonian is numerically integrated (in units where $\hbar = 1$),
\begin{equation}
    \dot{U}(t) = -iH(t)\,U(t), \qquad U(0) = I,
\end{equation}
and truncated to recover the propagator in the computational subspace,
\begin{equation}
    U_{c} \equiv U\big|_{2\times 2}.
\end{equation}
When first-order DRAG is simulated, a second quadrature drive term is
introduced,
\begin{equation}
    I(t) = \epsilon(t), \qquad
    Q_{\rm DRAG}(t) = \frac{\beta}{|\alpha|}\,\dot{\epsilon}(t),
\end{equation}
where $\alpha$ is the qubit anharmonicity. Numerical sweeps are performed over amplitude scaling and frequency detuning for a given DRAG parameter $\beta$ to recover the optimal pulse parameters. A preliminary and trailing virtual-$Z$ are allowed to optimize the ideal pulse, since frame rotations are free in the hardware implementation. Once chosen, the leakage is given by
\begin{equation} \label{eq:leakage}
    L_{1} = 1 - \frac{1}{2}\,\mathrm{Tr}\!\left(U_c U_c^\dagger\right),
\end{equation}
and the average gate fidelity accounting for leakage, compared to the ideal $X_{\pi/2}$ unitary $U_{tgt}$ is given by \cite{Pederson2007}
\begin{equation}
    F_{\rm avg}^{\rm leakage}
    = \frac{\mathrm{Tr}\!\left(U_c U_c^\dagger\right)
      + \left|\mathrm{Tr}\!\left(U_{\rm tgt}^\dagger U_c\right)\right|^2}{6},
    \qquad
    R_{\rm leakage} = 1 - F_{\rm avg}^{\rm leakage}.
\end{equation}
The coherence limit is calculated using the analytical result for Markovian relaxation and dephasing channels. In the short-gate-time limit, the coherence limit from transverse and longitudinal decay is given by \cite{Pederson2007}
\begin{equation} \label{eq:coherence_limit}
    R_{\rm coherence} = 1 - F_{\rm avg}^{\rm coherence}
        \approx \frac{t_g}{3}\left(\Gamma_1 + \Gamma_\phi\right).
\end{equation}

\section{Gate Infidelity vs. Anharmonicity}
\begin{figure}[!htbp]
   \centering
  \includegraphics[width=0.85\textwidth]{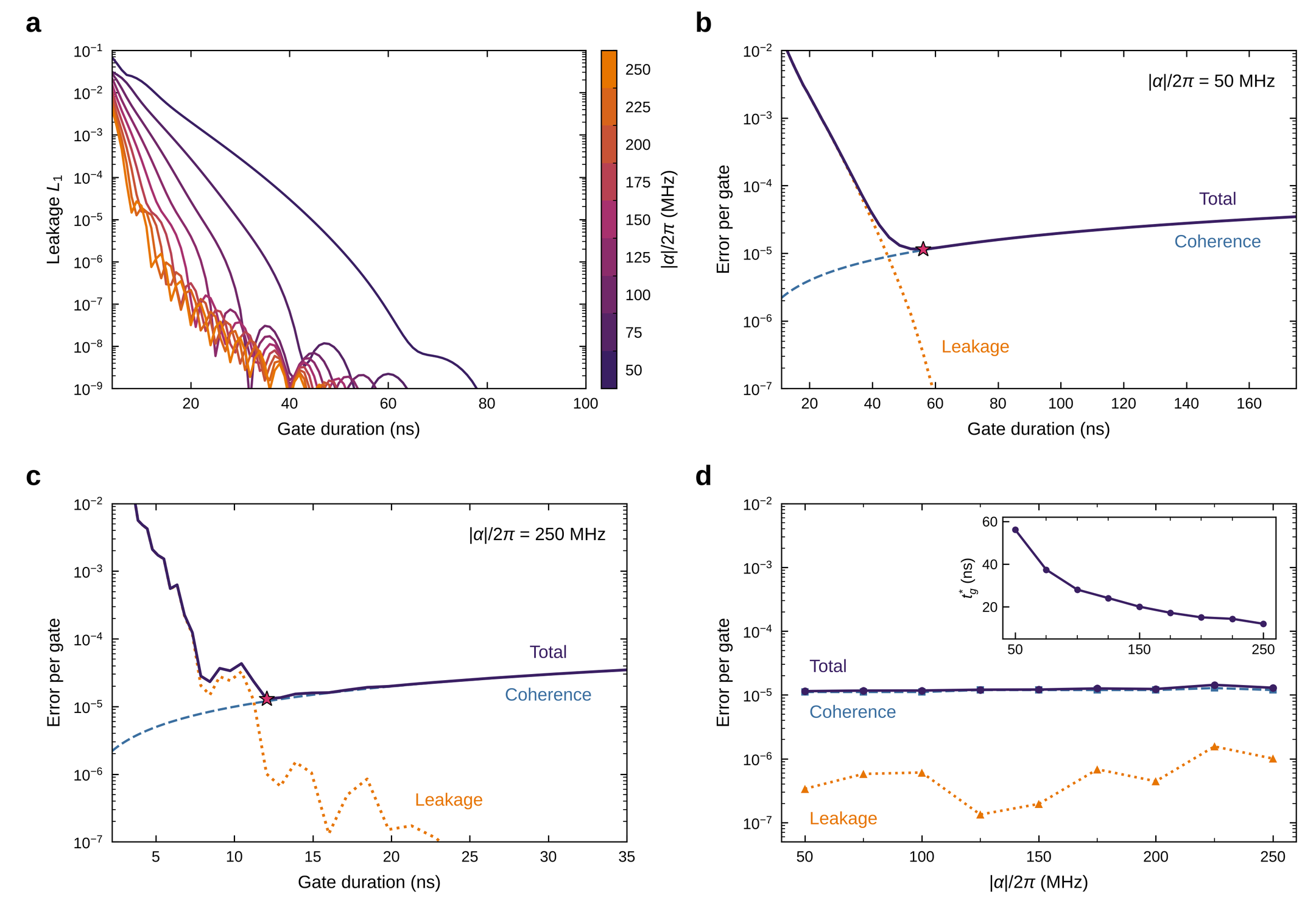}
  \caption{\textbf{Gate Error Simulations with Various Device Anharmonicities}: (a) Simulated leakage error $L_{1}$ with the DRAG parameter $\beta = 1$ as a function of gate duration for a $X_{\pi/2}$ gate with a raised-cosine pulse. Gate duration is sampled every 1~ns from 4 to 100~ns.
  (b),(c) $X_{\pi/2}$ error budgeting demonstrating the trade-off between leakage and coherence error for fixed device parameters $Q\approx 2\times10^7$, $E_{J}/E_{C} = 40$, and $T_{2E}/T_{1} = 1$ at selected device anharmonicities (b) $|\alpha|/(2\pi) = 50$~MHz and (c) $|\alpha|/(2\pi) = 250$~MHz.
  (d) Calculated leakage, coherence, and total error at optimized gate duration $t_{g}^{*}$ as a function of device anharmonicity $|\alpha|/(2\pi)$, sampled every 25~MHz from 50~MHz to 250~MHz. The optimized gate duration $t_{g}^{*}$ for each device anharmonicity is presented in the inset. 
}
   \label{errorvsalpha}
\end{figure}

We perform $X_{\pi/2}$ gate simulations with a raised-cosine pulse envelope and first-order DRAG for device anharmonicities $|\alpha|/2\pi$ sampled between 50 and 250~MHz. Using the simulation model reported above, we first calculate the leakage error $L_{1}$ (Eq.~\ref{eq:leakage}) with the DRAG parameter $\beta = 1$ as a function of pulse length (Extended Data Fig.~\ref{errorvsalpha}a). As $|\alpha|$ is reduced, the leakage at any given pulse length increases; equivalently, as $|\alpha|$ decreases, the pulse length required to reach a given absolute leakage error grows as $1/|\alpha|$. For example, the leakage drops below $10^{-5}$ at a gate length of approximately 10~ns for $|\alpha|/2\pi = 250$~MHz but only at about 50~ns for $|\alpha|/2\pi = 50$~MHz. Simply put, this suggests a design principle which maximizes $|\alpha|$, or equivalently, $E_{C}$.

However, we also consider the effect of qubit parameter space on the coherence limit, which forces an opposite consideration. For a fixed quality factor, $T_{1}$ increases as $f_{01}$ decreases, and at fixed $E_{J}/E_{C}$ the qubit $T_{1}$ is proportional to $1/E_{C}$. A reduced qubit anharmonicity thus lowers the coherence error limit (Eq.~\ref{eq:coherence_limit}) at each pulse length. We then fix the $Q$, $E_{J}/E_{C}$, and $T_{2E}/T_{1}$ for a transmon and calculate the theory curves describing the coherence limit and the total error as the sum of $L_{1}$ and $R_{\text{coherence}}$ with $|\alpha|/2\pi=50-250$ MHz. Two examples of this simulation are illustrated in Extended Data Fig.~\ref{errorvsalpha}b-c. The total gate error for each anharmonicity is minimized at an optimal pulse length $t_{g}^{*}$. We extract and present $t_{g}^{*}$ and the optimized gate errors for each $\alpha$ in Extended Data Fig.~\ref{errorvsalpha}d. As $|\alpha|$ decreases, $t_{g}^{*}$ increases to compensate for an increased leakage error. However, the minimum total gate error remains around $1.1\times10^{-5}$ for all simulated $\alpha$ and is  almost entirely determined by the coherence limit. We explain this by the following estimate: the leakage becomes negligible at $t_{g} \sim c_{p}/(|\alpha|/2\pi)$, where $c_{p} \approx 3$ is a constant set by the pulse shape, and the coherence limit at that pulse length is
\begin{equation}
R_{\min} \sim \frac{2\pi c_{p}}{3Q}\left(\frac{1}{2}+\frac{T_{1}}{T_{2}}\right)
\frac{f_{01}}{|\alpha|/2\pi},
\end{equation}
This expression depends on the ratio $f_{01}/(|\alpha|/2\pi) \approx \sqrt{8E_{J}/E_{C}}-1$ but not on $|\alpha|$ alone. For different pulse shapes utilizing more advanced leakage suppression, this constant can in principle be reduced. Therefore, to decrease the minimum total error, we conclude that one must either attempt to increase the $Q$-factor or reasonably reduce $E_{J}/E_{C}$ before the effects of charge dispersion begin to dominate.

\section{Fridge Wiring and Setup}
\begin{figure}[!htbp]
   \centering
  \includegraphics[width=0.85\textwidth]{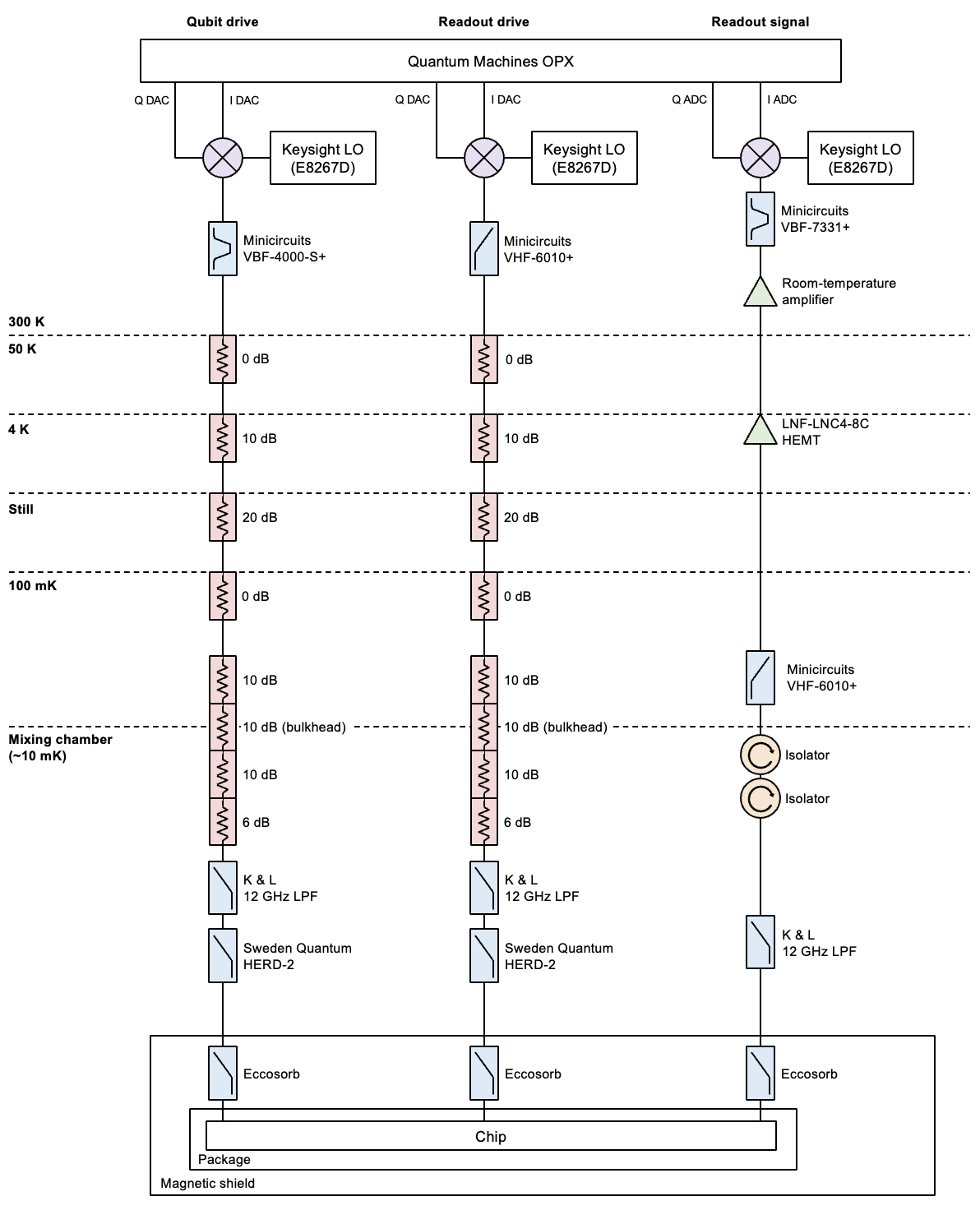}
  \caption{\textbf{Fridge Diagram} Wiring setup on the input line for the qubit drive, input line for the readout drive, and the output line for the readout signal. 66~dB of manual attenuation is present on each line, which corresponds to 80~dB of attenuation at the device. Filter configurations are optimized for each line as well as shielding for the device.}
  \label{fig:fridge_diagram}
\end{figure}

Resonator and qubit measurements were conducted in BlueFors XLD400 and LD400 fridges with the wiring and packaging shown in Extended Data Fig.~\ref{fig:fridge_diagram}. Devices were wire bonded into QCage.24 packages and mounted inside magnetic shielding (QDevil QCan or QMC-CRYOBRD-02SiC) on the mixing chamber flange. The input line for the resonator measurements, the qubit chip feedline, and the qubit drive lines have identical attenuations of 66~dB. Eccosorb filters and High-Energy Radiation Drain (HERD-2) filters are placed on each line to reduce high-frequency noise.

Vector network analyzers (PNA-X N5241A or Streamline P5008A) were used for resonator quality factor measurements, and a Quantum Machines Operator X (OPX) was used for the qubit time domain measurements. The room temperature wiring used to up-convert and down-convert the OPX signal is included in Extended Data Fig.~\ref{fig:fridge_diagram}.

\end{document}